\documentclass[10pt]{article}
\usepackage{amssymb,amsfonts,amsmath,graphicx,bbm,mathrsfs}

\usepackage{graphicx,xcolor}
\usepackage{epsfig}
\usepackage{bbm}
\usepackage{amsmath, amssymb}
\usepackage{cite}
\usepackage{float}
\usepackage{braket}
\usepackage{resizegather}
\usepackage{multirow}
\usepackage{tikz}
\usepackage{tensor}
\usepackage{longtable}
\usepackage{algorithm2e}
\usepackage{nicematrix}
\usepackage{dynkin-diagrams}
\usepackage[margin=2.5cm]{geometry}
\usepackage{subcaption}
\numberwithin{equation}{section}

\usepackage{hyperref}

\usepackage{color}

\renewcommand{\d}{{\rm d}}
\newcommand{\dd}{\text{d}}

\newcommand{\ind}{\mathop{{\rm ind}}}

\newcommand{\IP}{\mathbb{P}}

\newcommand{\IZ}{\mathbb{Z}}
\newcommand{\cO}{{\cal O}}
\newcommand{\cN}{{\cal N}}

\newcommand{\cA}{{\cal A}}
\newcommand{\cB}{{\cal B}}
\newcommand{\cC}{{\cal C}}
\newcommand{\cL}{{\cal L}}
\newcommand{\cK}{{\cal K}}
\newcommand{\cV}{{\cal V}}

\newcommand{\al}{\alpha}
\newcommand{\be}{\beta}
\newcommand{\rf}{{({\rm ref})}}

\newcommand{\nn}{\nonumber}
\newcommand{\cP}{\mathcal{P}}
\newcommand{\caH}{\mathcal{H}}

\def\cjn1{{\cA, \cC^*\otimes \wedge^j \cN^*}}
\def\bjn1{{\cA, \cB^*\otimes \wedge^j \cN^*}}
\def\vjn1{{\cA, \cV^*\otimes \wedge^j \cN^*}}
\def\cjn2{{\cA, \cC\otimes \wedge^j \cN^*}}
\def\bjn2{{\cA, \cB\otimes \wedge^j \cN^*}}
\def\vjn2{{\cA, \cV\otimes \wedge^j \cN^*}}

\newcommand{\cicy}[2]{\begin{matrix} #1\end{matrix}\!\left[\begin{matrix}#2 \end{matrix}\right]}

\begin{document}
\begin{flushright}
$ $\\
\end{flushright}
\vspace{3mm}
\begin{center}
{
\Large{\bf A Numerical Framework for Computing Physical Yukawa Couplings in Heterotic Calabi--Yau Compactifications}\\[12pt]
\vspace{5mm}
\normalsize
{\bf{Andrei Constantin}$^{a,}$\footnote{a.constantin@bham.ac.uk}},
{\bf{Kit Fraser-Taliente}$^{b,}$\footnote{cristofero.fraser-taliente@physics.ox.ac.uk}}, 
{\bf{Thomas R. Harvey}$^{c,d,}$\footnote{trharvey@mit.edu}},\\ 
{\bf{Andre Lukas}$^{b,}$\footnote{lukas@physics.ox.ac.uk}}, 
{\bf{and Burt Ovrut}$^{e,} $\footnote{ovrut@physics.upenn.edu}}, 
\\[2ex]
{\it 
{}$^a$School of Mathematics, University of Birmingham, Watson Building, Edgbaston,\\ Birmingham B15 2TT, UK
\\
{}$^b$Rudolf Peierls Centre for Theoretical Physics, University of Oxford, Parks Road, \\Oxford OX1 3PU, UK
\\
{}$^c$The NSF AI Institute for Artificial Intelligence and Fundamental Interactions, \\ MIT, 77 Massachusetts Avenue, Cambridge, MA 02139, USA
\\
{}$^d$Center for Theoretical Physics, MIT, 77 Massachusetts Avenue, \\ Cambridge, MA 02139, USA
\\
{}$^e$Department of Physics, University of Pennsylvania, Philadelphia, PA 19104, USA
}
}
\end{center}
\vspace{0.5cm}

\begin{abstract}\noindent
We develop a comprehensive numerical framework for computing physical Yukawa couplings in heterotic Calabi--Yau compactifications with general holomorphic vector bundles. Physical Yukawa couplings require, in addition to the holomorphic superpotential couplings, the matter-field K\"ahler metrics and hence detailed knowledge of the Ricci-flat Calabi--Yau metric, Hermitian Yang--Mills bundle metrics and harmonic bundle-valued forms. We compute these quantities numerically using neural-network representations to solve the corresponding partial differential equations.
This work provides a systematic development and substantial extension of the proof-of-principle calculation presented in Ref.~\cite{Constantin:2024yxh}. We independently reconstruct and revalidate the complete computational pipeline, give the detailed dimensional-reduction and canonical-normalisation formulae for the matter fields entering physical Yukawa couplings, and introduce a geometrically intrinsic treatment of complex-structure dependence based on the Weil--Petersson metric. Applying the framework to a heterotic line-bundle model on the tetra-quadric Calabi--Yau threefold, we compute the physical up-type Yukawa couplings over extended regions of complex-structure moduli space. We find that, while matter-field normalisation produces significant moduli dependence, the resulting hierarchy between the non-zero up-type Yukawa couplings remains mild throughout the regions explored. Although the example is not phenomenologically realistic, these results demonstrate that physical Yukawa couplings can be computed and systematically studied as functions of moduli in broad classes of non-standard embedding heterotic compactifications.

\end{abstract}

\thispagestyle{empty}
\setcounter{page}{0}
\setcounter{footnote}{0}
\setcounter{tocdepth}{2}
\newpage

\setcounter{tocdepth}{3}
\tableofcontents

\newpage
\section{Introduction}
The spectrum of quarks and leptons exhibits a striking structure, including family replication, large hierarchies between fermion masses and very different patterns of quark and lepton mixing. In the standard model, supplemented by an appropriate mechanism for neutrino masses, these features are encoded in the Yukawa couplings and, in the neutrino sector, possibly additional mass parameters. They therefore enter as free parameters rather than predictions. Understanding the origin of the flavour parameters remains one of the central open problems in particle physics. 

String compactifications provide a framework in which Yukawa couplings can, in principle, be computed from first principles. This possibility is particularly concrete in geometric compactifications, where the low-energy spectrum and couplings are related to topological, algebro-geometric and differential-geometric data of the compactification. The first step, obtaining the correct particle spectrum, is by now well understood in many classes of models. 
Family replication has a natural geometric origin, and three-generation heterotic compactifications have been constructed in a variety of geometrical settings~\cite{Greene:1986threegen,Kachru:1995threegen,Donagi:2000StandardModel,Braun:2005ux,Braun:2005nv,Bouchard:2005StandardModel,Braun:2009Quintic,Braun:2009CandelasDavies,Anderson:2009mh}.
In particular, large classes of heterotic line-bundle models on smooth Calabi--Yau (CY) threefolds have been constructed with the exact MSSM multiplet content, up to standard-model singlets~\cite{Anderson:2011ns,Anderson:2012yf,Anderson:2013xka,Constantin:2018xkj}. Computing their physical Yukawa couplings is a natural next step.

This computation is considerably more difficult than determining the particle spectrum. In four-dimensional $N=1$ supergravity, the physical Yukawa couplings depend both on the holomorphic Yukawa couplings appearing in the superpotential and on the matter-field K\"ahler metrics required for canonical normalisation. For a generic heterotic CY compactification their calculation requires three geometric ingredients: the Ricci-flat CY metric, the Hermitian Yang--Mills connection on the internal gauge bundle and the harmonic bundle-valued forms associated with the low-energy matter fields. None of these quantities is known analytically for a generic compact CY threefold with a non-trivial gauge bundle. The holomorphic Yukawa couplings are considerably more tractable, since they are independent of the space and bundle metrics and can be computed using non-harmonic representatives or purely algebraic methods~\cite{Blesneag:2015pvz,Blesneag:2016yag,Braun:2006me, Bouchard:2006dn,Anderson:2010vdj, Anderson:2010tc}. The matter-field K\"ahler metrics, by contrast, require the full differential-geometric information.

An important special case is the standard embedding, in which the internal gauge bundle is identified with the tangent bundle of the CY manifold. In this setting, the matter-field K\"ahler metrics are related to the moduli-space metrics, allowing physical Yukawa couplings to be determined from special-geometric data, including the Weil--Petersson metric and, in suitable cases, period calculations~\cite{Strominger:1985ks,Candelas:1987se,Dixon:1989fj,Candelas:1990pi}. More recently, physical Yukawa couplings have been computed numerically in a number of standard-embedding models~\cite{Butbaia:2024tje,Berglund:2024uqv}. No corresponding general analytic method is known for computing canonically normalised physical Yukawa couplings in compactifications with general holomorphic vector bundles beyond the standard embedding.

In Ref.~\cite{Constantin:2024yxh} we demonstrated that this obstacle can be overcome numerically. By approximating the required geometric quantities with neural networks, we carried out a proof-of-principle computation of physical Yukawa couplings in a heterotic CY compactification with non-standard embedding. The purpose of the present paper is to turn that initial calculation into a more systematic and transferable computational framework and to substantially extend the analysis. We independently reconstruct and revalidate the complete computational pipeline, provide the detailed dimensional-reduction and canonical-normalisation formulae, and correct several minor errors in the previous calculation. We also employ globally defined, projective neural-network representations in which the relevant transformation properties are incorporated directly into the network architecture.
A further aim of the present work is to study the dependence of physical Yukawa couplings on complex-structure moduli in a geometrically meaningful way. Polynomial coefficients provide convenient coordinates for describing families of CY hypersurfaces, but they do not by themselves define an intrinsic notion of distance on moduli space. We therefore make use of the Weil--Petersson metric to characterise motion in complex-structure moduli space and to compare the resulting physical Yukawa couplings. Applying this framework to the tetra-quadric model studied in Ref.~\cite{Constantin:2024yxh}, we compute the physical up-type Yukawa couplings over extended regions of complex-structure moduli space. In this example the holomorphic Yukawa couplings can also be determined analytically, providing a non-trivial check of the numerical calculation. Although the physical Yukawa couplings show appreciable moduli dependence through the matter-field normalisation, the hierarchy between the two non-zero up-type couplings remains mild throughout the regions explored. 

Our work builds on substantial recent progress in the numerical study of CY geometry. Numerical Ricci-flat metrics have been approached using Donaldson's balanced-metric programme~\cite{donaldson2005numerical, Braun:2007sn,Douglas:2006rr}, functional minimisation methods~\cite{Headrick:2009jz}, and, more recently, neural-network techniques~\cite{Ashmore:2019wzb,Anderson:2020hux,Jejjala:2020wcc, Douglas:2020hpv,Larfors:2021pbb,Larfors:2022nep,Ashmore:2021ohf, Gerdes:2022nzr,Fraser-Taliente:2024etl, Berglund:2026hdh,Jejjala:2026bbl}. Here we combine such methods for the CY metric with analogous numerical constructions for Hermitian Yang--Mills bundle metrics and harmonic bundle-valued forms, thereby providing all ingredients required for the computation of physical Yukawa couplings. A similar numerical pipeline has recently been used to compute axion–matter couplings in the same class of models~\cite{Benabou:2026lcu}.

The model studied here should not be regarded as a realistic flavour model. Rather, our objective is to establish a controlled computational framework that can be applied systematically to the large classes of heterotic compactifications with realistic particle spectra already known. Physical couplings in string compactifications are functions of moduli, and a complete phenomenological prediction will ultimately require combining the present calculation with a mechanism for moduli stabilisation~\cite{Anderson:2009nt, Anderson:2010mh, Anderson:2011cza, Anderson:2011ty, Anderson:2011ed, Deffayet:2024hug, Buchbinder:2026pcs}. In this work we instead regard the moduli as parameters and study how the physical Yukawa couplings vary over the corresponding moduli space.

\vspace{4pt}
\noindent{\bfseries Outline of methodology.}
We would now like to summarise our method and the main results for heterotic line bundle models. Recall that for a heterotic $E_8\times E_8$ compactification on a CY three-fold $X$ with a fixed K\"ahler class we require knowledge of the Ricci-flat CY metric $g$ with associated K\"ahler form $J$ in the given class, the HYM bundle metrics $H$ on the line bundles relevant to the matter fields, and certain harmonic bundle-valued forms $\nu$ which are in one-to-one correspondence with the low-energy matter fields. Given these quantities, the holomorphic Yukawa couplings and the matter field K\"ahler metric can be computed from the known formulae~\eqref{Wred} and \eqref{Kline}, which then lead to the physical Yukawa couplings~\eqref{Yukphys}. 

To compute the metrics and bundle-valued forms we start with the following decomposition
\begin{equation}\label{JHnu}
J=J^\rf+dd^c\phi\;,\qquad
H=e^\beta H^\rf\;,\qquad \nu=\nu^\rf+\bar{\partial}\sigma\; ,
\end{equation}
where the quantities with superscript $\rf$ are reference quantities which, as we will show, can be constructed explicitly, at least for certain classes of CY manifolds. These reference quantities represent the correct cohomology classes but are typically not the correct Ricci-flat, HYM or harmonic representatives within these classes. This is where the functions $\phi$ and $\beta$ on the CY manifold and the line bundle section $\sigma$ come~in. Let $\Omega$ denote the nowhere-vanishing holomorphic $(3,0)$-form on the CY manifold. For the classes of manifolds considered here, $\Omega$ can be constructed explicitly from the defining equations of the CY manifold. Provided that $\phi$ satisfies the Monge--Amp\`ere equation and $\beta$ and $\sigma$ satisfy certain Poisson equations, namely,
\begin{equation} \label{JHnueqs}
(J^\rf+dd^c\phi)^3=i\kappa\,\Omega\wedge\bar{\Omega}\;,\qquad
\Delta\beta=\rho_H\;,\qquad
\Delta_L\sigma=\rho_\nu~,
\end{equation}
they lead to the Ricci-flat CY metric, HYM bundle metrics and harmonic forms when inserted into Eqs.~\eqref{JHnu}. The constant $\kappa$ in the Monge--Amp\`ere equation is fixed by integrating both sides over $X$, thus both $\Omega$ and $\kappa$ are known explicitly before solving for the correction $\phi$. Our method involves representing $\phi$, $\beta$ and~$\sigma$ by neural networks and solving Eqs.~\eqref{JHnueqs} by training these neural networks with loss functions which measure how well the corresponding equations are satisfied. The details of this approach are described in Sections~\ref{sec:metric}, \ref{sec:bundlemetric} and \ref{sec:forms}, respectively. With $\phi$, $\beta$ and $\sigma$ available numerically in the form of successfully trained neural networks, we can insert them into Eqs.~\eqref{JHnu} and compute the holomorphic Yukawa couplings and matter field K\"ahler metrics by evaluating Eqs.~\eqref{Wred} and \eqref{Kline} via Monte-Carlo integration.

\vspace{4pt}
\noindent
{\bfseries Plan of the paper.} 
In Section~\ref{sec:background} we review in detail the required background for heterotic CY compactifications, with particular emphasis on heterotic line bundle models. We also review the structure of the four-dimensional $N=1$ effective theory, including relevant numerical factors, and the general formulae for the holomorphic Yukawa couplings, matter-field K\"ahler metrics and physical Yukawa couplings. Section~\ref{sec:CICYs} specialises the general discussion to complete-intersection CY threefolds in products of projective spaces and to line bundle models thereon, introducing the geometric ingredients and reference quantities required for the numerical calculation. In Section~\ref{sec:YukNN} we describe the numerical framework, including neural-network methods for computing Ricci-flat metrics, HYM bundle metrics and harmonic bundle-valued forms, together with the Monte-Carlo techniques used to evaluate the relevant integrals. In Section~\ref{sec:model1} we apply this framework to the tetra-quadric line bundle model previously studied in Ref.~\cite{Constantin:2024yxh}. We reconstruct and revalidate the complete calculation and study the resulting physical up-type Yukawa couplings as functions of the complex-structure moduli, including their behaviour with respect to the Weil--Petersson geometry of moduli space. We conclude in Section~\ref{sec:conclusion}.

\section{Heterotic Calabi--Yau models: generalities}\label{sec:background}
To set the notation and conventions, we begin by reviewing heterotic CY compactifications. Most accounts of string compactification deal either with the algebraic side of model building, which is sufficient to  determine the low-energy particle spectrum, or with the differential geometry aspects which are important for a detailed dimensional reduction and a computation of low-energy coupling constants. Given what we aim to achieve in this paper, namely the computation of coupling constants in models with a correct particle spectrum, we require a review of both aspects and the relation between them.

\subsection{Topological and algebro-geometric aspects}\label{sec:hetCY}
The construction of realistic models from the $10$-dimensional $E_8\times E_8$ heterotic string proceeds in two steps.
First, an \emph{upstairs model} is constructed, leading to a four-dimensional GUT. This model is then quotiented by a finite symmetry and a discrete Wilson line is added to break the GUT group to the standard model gauge group; the result is referred to as the \emph{downstairs model}.

In Ref.~\cite{Anderson:2014hia} it was shown that this two-step construction is necessary due to the fact that direct breaking of~$E_8$ to the standard model group requires a large number of spectrum constraints which, taken together with gauge coupling unification lead to an empty set of models. We now discuss the details of the two steps. 

\subsubsection{Upstairs construction} A compactification of the $E_8\times E_8$ heterotic string to a four-dimensional theory with $N=1$ supersymmetry is characterised by four pieces of data $(X,V,\tilde{V},C)$, where $X$ is a (typically simply-connected) CY three-fold, $V\rightarrow X$ and $\tilde{V}\rightarrow X$ are vector bundles over $X$ with structure groups in $E_8$ and $C$ is a curve homology class in~$X$. This data is subject to a number of constraints. 

First, for the bundles to preserve supersymmetry, the gauge connections on $V$ and $\tilde V$ must satisfy the Hermitian Yang-Mills equations~\eqref{HYM} at zero slope, where the slope of a bundle $V$ is defined as
\begin{equation} 
\mu(V)  = \frac{1}{\mathrm{rk}(V)} \int_X c_1(V)\wedge J\wedge J~,
\end{equation}
$J$ denoting the K\"ahler form on $X$. By the Donaldon-Uhlenbeck-Yau theorem, this is possible if and only if both $V$ and $\tilde V$ are holomorphic, have vanishing slopes and are polystable. Choosing $c_1(V)=c_1(\tilde{V})=0$ takes care of the vanishing slope conditions. For $V$, imposing $c_1(V)=0$ is also desirable for group theoretic reasons: in order to realise one of the standard GUTs with symmetry $E_6$, $SO(10)$ or $SU(5)$, the structure group of $V$ must be of special type, more precisely a maximal rank subgroup of $SU(3)$, $SU(4)$ or $SU(5)$, respectively. Moreover, it guarantees the existence of a spin structure on $V$. 

Checking polystability, on the other hand, is a much harder problem and amounts to the following. A~bundle $V$ is called polystable if it can be decomposed into a direct sum of stable holomorphic bundles, $V=\bigoplus_{a=1}^f U_a$, all with the same slope $\mu(U_a)=\mu(V)$. Further, a bundle $U$ is stable if for all coherent analytic sub-sheaves $F\subset U$ with $0<{\rm rk}(F)<{\rm rk}(U)$, the slopes satisfy $\mu(F)<\mu(U)$. The challenge in proving stability is to analyse all the sub-sheaves. One exception is the case ${\rm rk}(U)=1$, when $U$ is automatically stable as in this case there are no proper non-trivial sub-sheaves, the only condition that remains to be checked being the slope-zero condition. It follows that a sum of line bundles 
\begin{equation}
V = \bigoplus_{a=1}^{{\rm rk}(V)} L_a
\end{equation}
is polystable and satisfies the slope-zero condition iff all line bundle slopes vanish simultaneously for the given K\"ahler class $J$, a condition that can be easily checked. 
While checking polystability is hard, in general, slope stability and the vanishing of the slope have a few implications that are easier to check. Firstly, we note that for slope (poly)stable bundles on CY threefolds, there is a positivity condition on the second Chern class which follows from the Bogomolov bound~\cite{huybrechts2010geometry}. For $SU(n)$ bundles, this takes the simple form $\int_{X} c_2(V) \wedge J \geq 0 $, where $J$ is any K\"ahler class for which $V$ is polystable. Secondly, if $V=\bigoplus_{a=1}^f U_a$ is polystable, stability and the vanishing of the slope of each $U_a$ implies that $h^0(X, U_a) = h^3(X, U_a) = 0$.

Furthermore, the model may contain space-time filling five-branes, wrapping a curve with class~$C$. In order for the five-branes to preserve supersymmetry, the class $C$ needs to be effective, that is, it needs to be in the Mori cone $\mathcal{M}_X$ of~$X$. For the model to be anomaly-free, the anomaly cancellation condition
\begin{equation}\label{anomaly1}
    c_2(TX)-c_2(V)-c_2(\tilde{V})=C\; 
\end{equation}
needs to be satisfied.
For practical constructions of phenomenological models, all standard model particles reside in the `observable' sector associated to the first $E_8$-factor and the bundle $V$. The other sectors, associated to the second $E_8$ with bundle $\tilde{V}$ and the five-branes are hidden, in the sense that their only couplings with the observable sector are gravitational. These hidden sectors are usually not of immediate interest (unless one wants to construct string models of dark matter) and will not be constructed explicitly. However, we still need to ensure the existence of choices for $\tilde V$ and $C$ that satisfy the anomaly cancellation condition~\eqref{anomaly1}. A sufficient condition is
\begin{equation}\label{anomaly2}
    c_2(TX)-c_2(V)\in\mathcal{M}_X~,
\end{equation}
in which case Eq.~\eqref{anomaly1} can be satisfied by choosing $\tilde{V}$ to be trivial and wrapping five-branes on effective curves with class $C=c_2(TX)-c_2(V)$. In general, there are other viable choices with a non-trivial hidden bundle.

\subsubsection{Upstairs particle content} 
For the low-energy particle content, we focus on the  gravitational and the observable sectors and leave out the hidden sector(s). The four-dimensional effective action is an $N=1$ supergravity theory coupled to super Yang-Mills theory. Its gravitational sector consists of the gravity multiplet, $h^{1,1}(X)$ chiral multiplets which represent the (complexified) K\"ahler moduli of $X$ and $h^{2,1}(X)$ chiral multiplets corresponding to the complex structure moduli of the CY three-fold.

The observable four-dimensional gauge group is given by the commutant of the structure group~$G$ of the bundle $V$ within $E_8$ and the theory contains the corresponding vector multiplets. Phenomenologically, the most promising structure groups are maximal-rank subgroups of $SU(4)$ and $SU(5)$, leading to low-energy gauge groups $SO(10)\times J$ and $SU(5)\times J$, respectively, where $J$ is the commutant of $G$ within $SU(4)$ or~$SU(5)$. The $J$-symmetry, if present, is Abelian and isomorphic to $U(1)^{f-1}$, where $f$ is the number of factors in the decomposition $V=\bigoplus_{a=1}^f U_a$. It is usually Green-Schwarz anomalous, the corresponding gauge bosons being super-heavy. This means, at low energy, $J$ appears to be a global symmetry. 

For concreteness, we will focus on the case where $G$ is a maximal-rank subgroup of $SU(5)$. If $G=SU(5)$, then the low-energy gauge group is precisely $SU(5)$ and the factor $J$ is trivial. At the other extreme, if $G=S(U(1)^5)\subset SU(5)$, as in the case of the line bundle models discussed in more detail in the following section, the low-energy gauge group is $SU(5)\times S(U(1)^5)$. The other possibilities, i.e.~$J\cong U(1)$, $J\cong U(1)^2$, and $J\cong U(1)^3$ correspond to partially split bundles. In all cases, the possible $SU(5)$ matter multiplets can be read off from the decomposition of the $E_8$ adjoint
\begin{equation}
    {\bf 248}_{E_8}\rightarrow\left[({\bf 1},{\bf 24})\oplus ({\bf 24},{\bf 1})\oplus ({\bf 5},{\bf 10})\oplus(\bar{\bf 5},\overline{\bf 10})\oplus({\bf 10},\bar{\bf 5})\oplus(\overline{\bf 10},{\bf 5})\right]_{SU(5)\times SU(5)}
\end{equation}
under the maximal subgroup $SU(5)\times SU(5)\subset E_8$. Here, the first entry in each pair on the right-hand side corresponds to the internal $SU(5)$, while the second entry indicates the representation~$R$ under the low-energy $G_{\rm GUT}=SU(5)$ gauge group.

\begin{table}[!h]
\begin{center}
\def\arraystretch{1.4}
    \begin{tabular}{|c||c|c|c|c|c|}\hline
    $R$&${\bf 1}$&${\bf 10}$&$\overline{\bf 10}$&$\bar{\bf 5}$&${\bf 5}$\\\hline
$~H^1(X, \mathcal V_R)~$&$H^1(X,V\otimes V^*)$&$H^1(X,V)$&$H^1(X,V^*)$&$H^1(X,\Lambda^2V)$&$H^1(X,\Lambda^2 V^*)$\\\hline\hline
    $R_{\mathbf q}$&${\bf 1}_{a,b},~{\bf 1}_{\bf 0}$&${\bf 10}_a$&$\overline{\bf 10}_a$&$\bar{\bf 5}_{a,b},~\bar{\bf 5}_{2a}$&${\bf 5}_{a,b},~{\bf 5}_{2a}$\\\hline
    $\mathbf q$&$\mathbf  e_a-\mathbf e_b,~{\bf 0}$&$\mathbf e_a$&$-\mathbf e_a$&$\mathbf e_a+\mathbf e_b,~2\mathbf e_a$&$-\mathbf e_a-\mathbf e_b,~-2\mathbf e_a$\\\hline
$H^1(X,U_{R_{\mathbf q}})$&$H^1(X,U_a\otimes U_b^*),$&$H^1(X,U_a)$&$H^1(X,U_a^*)$&$H^1(X,U_a\otimes U_b),$&$H^1(X,U_a^*\otimes U_b^*),$\\
&$H^1(X,U_a\otimes U_a^*)$&&&$H^1(X,\wedge^2 U_a)$&$H^1(X,\wedge^2 U_a^*)$\\\hline
    \end{tabular}
    \captionsetup{width=.95\linewidth}
    \caption{\itshape Multiplets and associated cohomology groups for $SU(5)$ GUTs derived from heterotic compactifications with split bundles $V=\bigoplus_{a=1}^f U_a$. Here $R$ denotes the $SU(5)$ multiplets and $\mathcal V_R$ the associated bundles. $R_{\mathbf q}$ denotes $SU(5)\times S(U(1)^f)$ multiplets and $\mathcal U_{R_{\mathbf q}}$ the associated bundles. The integral vector $\mathbf q$ corresponds to the $S(U(1)^f)$ charge and the vectors $\{\mathbf e_a\}$ are the standard basis vectors in $f$ dimensions.}\label{tab:SU5coh}
    \end{center}
\end{table}

Each such representation $R$ is associated with a specific vector bundle $\mathcal V_R\rightarrow X$. The $R$-multiplets can be identified with the bundle cohomology group $H^1(X,\mathcal  V_R)$, and their number, $n_R$, is given by the dimension of this cohomology, that is, $n_R=h^1(X,\mathcal  V_R)$. The details of this correspondence are given in Table~\ref{tab:SU5coh}. Moreover, in the case of split bundles, each $R$-multiplet receives an $S(U(1)^f)$ charge denoted by a charge vector $\mathbf{q}=(q_1,\ldots,q_f)$, with the understanding that two such vectors $\mathbf{q}$ and $\mathbf{\tilde q}$ correspond to the same charge if they differ by an integer multiple of $(1,\ldots, 1)$. The information about these charges is included in Table~\ref{tab:SU5coh}.

 We note that, as a result of poly-stability and the slope-zero condition, $h^0(X,\mathcal V_R)=h^3(X,\mathcal V_R)=0$ for all $R\in\{{\bf 10},\overline{\bf 10},\bar{\bf 5},{\bf 5}\}$, so that the chiral asymmetry can be expressed in terms of the bundle index, $\eta(V)$, as
\begin{align}
    n_{\bf 10}-n_{\overline{\bf 10}}&=h^1(X,V)-h^1(X,V^*)=-\chi(V)\\
    n_{\bar{\bf 5}}-n_{\bf 5}&=h^1(X,\Lambda^2 V)-h^1(X,\Lambda^2 V^*)=-\chi(\Lambda^2 V)=-\chi(V)\; ,
\end{align}
where the last relation follows from the fact that for a vector bundle $V$ with structure group $SU(5)$ or a maximal-rank subgroup thereof, $\chi(\wedge^2 V)=\chi(V)$.

At this stage, we have arrived at $SU(5)$ GUT models. Below, we discuss how to break to the standard model group by dividing by a discrete symmetry $\Gamma$ and including a discrete Wilson line. But already at the GUT stage we can formulate conditions for this Wilson line breaking to lead to a (MS)SM spectrum. Namely, we should require that
\begin{equation}\label{upstairscond}
    \chi(V)\stackrel{!}{=}-3|\Gamma|\;,\qquad h^1(X,V^*)\stackrel{!}{=}0\;,\qquad h^1(X,\Lambda^2 V^*)=n_H\stackrel{!}{>}0\;,
\end{equation}
where $|\Gamma|$ is the order of the symmetry group $\Gamma$ and $n_H$ is the (upstairs) number of Higgs pairs. Quotienting $X$ by $\Gamma$ divides the index by $|\Gamma|$ so the above conditions guarantee three chiral families, the absence of vector-like families and some number $\leq n_H$ of Higgs pairs. The $SU(5)$ singlets associated to the cohomology group $H^1(X,V\otimes V^*)$ are interpreted as bundle moduli. There is no immediate phenomenological constraint on their number, $n_{\bf 1}=h^1(X,V\otimes V^*)$.

\subsubsection{Downstairs construction} 
Starting with an upstairs $SU(5)$ GUT model, as described above, we can construct downstairs models with the standard model gauge group $G_{\rm SM}=SU_c(3)\times SU_W(2)\times U_Y(1)$, by adding two further ingredients. First, we require a freely-acting finite symmetry $\Gamma$ of the CY manifold $X$, so that the quotient 
\begin{equation}
\hat{X}=X/\Gamma
\end{equation}
is a (smooth) CY three-fold with a non-trivial fundamental group, which, provided $X$ was simply connected, is isomorphic to $\Gamma$.  In addition, we need the bundle $V$ to descend to a bundle $\hat{V}\rightarrow\hat{X}$ over the quotient CY, which means that $V$ needs to allow for a $\Gamma$-equivariant structure, i.e.~there must exist a group action of $\Gamma$ on $V$  which commutes with the projection $V\rightarrow X$. This equivariant structure also leads to induced equivariant structures on all the bundles in Table~\ref{tab:SU5coh} constructed from~$V$. We also want to check that the sufficient anomaly cancellation condition~\eqref{anomaly2} is still satisfied downstairs, that is, we need to require that
\begin{equation}\label{anomaly3}
    c_2(T\hat{X})-c_2(\hat{V})\in\mathcal{M}_{\hat{X}}\; .
\end{equation}
For split bundles $V=\bigoplus_{a=1}^f U_a$, we will focus on the situation where each constituent bundle $U_a$ has an equivariant structure
on its own. There is an obvious ambiguity in choosing such equivariant structures which consists of an overall phase for each $U_a$, encoded in $\Gamma$-representations or characters $\chi_a^\ast$.

The second ingredient is a discrete Wilson line, that is a flat, rank one bundle $\mathcal{W}\rightarrow\hat{X}$ whose structure group is embedded by a choice of representation in the hypercharge subgroup $U(1)_Y\subset SU(5)$ in order to break $SU(5)$ down to the standard model. It follows that the complete downstairs bundle is $\hat{V}\oplus\mathcal{W}$. Note that, since the Wilson line field strength vanishes, it does not contribute to the classical equations of motion, nor to the conditions for unbroken supersymmetry. 

More concretely, any discrete Wilson line that breaks $SU(5)$ down to the standard model is necessarily Abelian and can be specified by two one-dimensional $\Gamma$-representations, $W_2$ and $W_3$ with $W_2\neq W_3$, as follows. 
While in general $\Gamma$ can be non-Abelian, all its one-dimensional representations are representations of the abelianisation $\Gamma/[\Gamma,\Gamma]$, where the commutator subgroup $[\Gamma,\Gamma]$ is generated by all elements of the form $ghg^{-1}h^{-1}$ for $g,h\in \Gamma$. Hence, it suffices to focus on the Abelian case
\begin{equation} 
 \Gamma=\bigotimes_r\mathbb{Z}_{m_r}\; ,
\end{equation}
recalling that any discrete Abelian group is isomorphic to a direct sum of cyclic groups. When $\Gamma$ has a single $\mathbb Z_m$-factor, its embedding into $U(1)_Y\subset SU(5)$ is specified by the representation $W=W_2\oplus W_2\oplus W_3\oplus W_3\oplus W_3$ where
\begin{equation}\label{Wrep}
g~\stackrel{W_2}{\longmapsto}~ \exp\frac{2\pi i p g}{m}~,\qquad g~\stackrel{W_3}{\longmapsto} ~\exp\frac{2\pi i q g}{m}~,
\end{equation}
with $2p+3q=0 ~{\rm mod}~ m$ and $g,p,q\in \{0,\ldots,m-1\}$. If $p=q$, the matrix $W(g)$ is, for every $g$, a multiple of the identity and commutes with the entire $SU(5)$, so this case needs to be excluded. It is straightforward to show that unless $m=5$, distinct solutions for $p$ and $q$ can be found and hence $SU(5)$ can be broken down to the standard model group. When $\Gamma$ has several $\mathbb Z_m$-factors, the required representation is obtained by multiplying together the corresponding roots of unity. A~single factor different from $\mathbb Z_5$ is sufficient to implement the breaking.

\subsubsection{Downstairs particle content} 
The particle content of the downstairs theory can be be described in terms of the upstairs cohomology as follows. Since $TX$, $V$ and all bundles $\mathcal V_R$ constructed from $V$ possess $\Gamma$-equivariant structures, their cohomologies become $\Gamma$-representations. The downstairs particle content is then obtained by focusing on specific $\Gamma$-representations within those cohomologies. In particular, the surviving gravitational moduli are precisely those which correspond to the $\Gamma$-invariant parts of $H^{1,1}(X)$ and $H^{2,1}(X)$, and  their numbers are counted by $h^{1,1}(\hat X)$ and $h^{2,1}(\hat X)$, respectively.

To discuss the matter fields, it is useful to treat the general case of a split bundle $V=\bigoplus_a U_a$. First of all, we note that under the breaking $G_{\rm GUT}\rightarrow G_{\rm SM}$ each $SU(5)$ multiplet $R$ branches into standard model multiplets $r_i$, that is, 
\begin{equation}
R\rightarrow\bigoplus_i r_i~.
\end{equation}
Due to the presence of the Wilson line, each of these standard model multiplets acquires a $\Gamma$-representation~$W_{r_i}$ on top of the $\Gamma$-representation dictated by the choice of equivariant structure. The relevant cohomology for a multiplet $r$ is then the invariant subspace of $H^1(X, \mathcal V_R)$ and the number of multiples is given by the dimension of this subspace, as detailed in Table~\ref{tab:smcoh}.

\begin{table}[ht]
\begin{center}
\def\arraystretch{1.4}
\begin{tabular}{|l|l|c|c|}\hline
 $SU(5){\times}J$ repr.& $~~~~r$ &name&cohomology\\\hline\hline
 $~~~~~{\bf 10}_{{\bf e}_a}$&$({\bf 3},{\bf 2})_1$&$Q_a$&$H^1_{\chi_a\otimes W_3\otimes W_2}(X,U_a)$\\
 &$(\bar{\bf 3},{\bf 1})_{-4}$&$U_a$&$H^1_{\chi_a\otimes W_3\otimes W_3}(X,U_a)$\\
 &$({\bf 1},{\bf 1})_6$&$E_a$&$H^1_{\chi_a\otimes W_2\otimes W_2}(X,U_a)$\\\hline
 $~~~~~\bar{\bf 5}_{{\bf e}_a+{\bf e}_b}$&$(\bar{\bf 3},{\bf 1})_2$&$~D_{a,b},\, T_{a,b}~$&~$H^1_{\chi_a\otimes \chi_b\otimes W_3^\ast}(X,U_a\otimes U_b)~$\\
 &$({\bf 1},{\bf 2})_{-3}$&$\mathcal L_{a,b},\, \mathcal H^d_{a,b}$&$H^1_{\chi_a\otimes\chi_b\otimes W_2^\ast}(X,U_a\otimes U_b)$\\\hline
 $~~~~~\bar{\bf 5}_{2{\bf e}_a}$&$(\bar{\bf 3},{\bf 1})_2$&$D_a,\,T_a$&$H^1_{\chi_a\otimes \chi_a\otimes W_3^*}(X,\wedge^2U_a)$\\
 &$({\bf 1},{\bf 2})_{-3}$&$\mathcal L_{a},\, \mathcal H^d_{a}$&$H^1_{\chi_a\otimes\chi_a\otimes W_2^*}(X,\wedge^2 U_a)$\\\hline
 $~~~~~{\bf 5}_{-{\bf e}_a-{\bf e}_b}$&$({\bf 3},{\bf 1})_{-2}$&$\tilde{T}_{a,b}$&$H^1_{\chi_a^*\otimes \chi_b^*\otimes W_3}(X,U_a\otimes U_b)$\\
 &$({\bf 1},{\bf 2})_3$&$\mathcal{H}^u_{a,b}$&$H^1_{\chi_a^*\otimes\chi_b^*\otimes W_2}(X,U_a\otimes U_b)$\\\hline 
$~~~~~{\bf 5}_{-2{\bf e}_a}$&$({\bf 3},{\bf 1})_{-2}$&$\tilde{T}_{a}$&$H^1_{\chi_a^*\otimes \chi_a^*\otimes W_3}(X,\wedge^2U_a)$\\
 &$({\bf 1},{\bf 2})_3$&$\mathcal{H}^u_{a}$&$H^1_{\chi_a^*\otimes\chi_a^*\otimes W_2}(X,\wedge^2U_a)$\\\hline
 $~~~~~{\bf 1}_{{\bf e}_a-{\bf e}_b}$&$({\bf 1},{\bf 1})_0$&$\mathcal S_{a,b}$&$H^1_{\chi_a\otimes \chi_b^*}(X, U_a\otimes U_b^*)$\\\hline
\end{tabular}
\captionsetup{width=.95\linewidth}
\caption{\itshape Multiplets and associated cohomologies for heterotic CY compactifications with visible sector bundle $V=\bigoplus_{a=1}^f U_a$, leading to $SU(5)\times S(U(1)^f)\rightarrow G_{\rm SM}\times S(U(1)^f)$ models, where the extra $U(1)$ symmetries are typically Greeen-Schwarz anomalous and the associated gauge bosons ultra heavy. Here, $r$ denotes the $G_{\rm SM}$ representation, the Wilson line is described by two $\Gamma$-representations $W_2$ and $W_3$ and $\chi_a^*$ are the characters of $U_a$. Mirror particles are denoted by a tilde and $T$, $\tilde{T}$ denote Higgs triplets.}\label{tab:smcoh}
\end{center}
\end{table}

In practice, once the upstairs conditions~\eqref{upstairscond} are satified, most of the downstairs cohomologies will come out as desired and need not be checked. However, we have to ensure the absence of Higgs triplets and the presence of Higgs doublets by requiring that
\begin{equation}\label{downstairscond}
    n_{\tilde{T}}\stackrel{!}{=}0\;,\qquad n_{H^u}\stackrel{!}{=}\hat{n}_H\; ,
\end{equation}
where $\hat{n}_H$ is the desired number of Higgs doublet pairs, preferably $\hat{n}_H=1$. As such, the presence of discrete Wilson lines can provide a natural solution to the doublet triplet splitting problem, apart from breaking $SU(5)$ to $G_{\rm SM}$.

In summary, if we impose on a consistent heterotic CY compactification the upstairs and downstairs spectrum conditions~\eqref{upstairscond} and \eqref{downstairscond}, then the associated four-dimensional theory has an MSSM particle content. By now, many such models are known, some based on non-Abelian vector bundles~\cite{Anderson:2009mh,Constantin:2021for,Abel:2021rrj,Abel:2021ddu, Harvey:2024lwl} and many more based on Abelian vector bundles~\cite{Anderson:2013xka,Constantin:2018xkj, Larfors:2020ugo, Abel:2023zwg, Yip:2026jhw}. The case of Abelian bundles, that is, line bundle models, will be discussed below and the explicit examples we consider later will be taken from this class.

\subsection{Differential-geometric aspects}\label{sec:hetCY_diffgeo}
It is remarkable how much progress can be made towards building realistic models of particle physics in string theory without explicitly knowing the Ricci-flat compactification metric and the HYM connection on the holomorphic vector bundle. This is largely due to Yau's existence theorem~\cite{Yau:1978} for Ricci-flat K\"ahler metrics (which establishes the precise topological condition, namely the vanishing of the first Chern class of the holomorphic tangent bundle, under which such a metric exists on a given closed K\"ahler manifold) and the Donaldson-Uhlenbeck-Yau correspondence~\cite{Donaldson1985, Uhlenbeck1986} for holomorphic vector bundles  (which establishes that on a compact K\"ahler manifold such a bundle admits an irreducible HYM metric if and only if it is slope stable). These powerful theorems allow the construction of supersymmetric compactifications relying on purely topological and algebro-geometric reasoning as described in the previous section. However, in order to push the analysis beyond particle spectrum considerations, one needs a reliable hold of these quantities, even if only numerically. In this section we discuss the necessary differential geometric background and relate it in the following section to the relevant aspects of dimensional reduction in heterotic compactifications. We focus mostly on the `upstairs' manifold $X$, as computations on the quotient $\hat X=X/\Gamma$ can usually be expressed in terms of quantities on $X$. 

\subsubsection{The Calabi--Yau metric}\label{review:CYmetric}
Introducing local complex coordinates $z^\al$ on $X$, with $\al,\be,\ldots=1,2,3$, we can write any hermitian metric as
\begin{equation}
 g=g_{\al\bar{\be}}dz^\al \otimes d\bar{z}^{\bar{\be}}+g_{\bar{\alpha}\beta}d\bar{z}^{\bar{\alpha}}\otimes dz^\beta\; 
\end{equation}
with associated K\"ahler form
\begin{equation}
J=i g_{\alpha \bar\beta} dz^\al\wedge d\bar{z}^{\bar{\be}}~.
\end{equation}
The notation is such that $\bar{z}^{\bar{\alpha}} = \overline{z^\alpha}$ and so $\bar\al,\bar\be,\ldots=1,2,3$.
Yau's theorem states that, for every class $[J]$ in the K\"ahler cone $\mathcal{K}_X$ of $X$, there exists a unique K\"ahler form $J^{\rm (CY)}$ with $[J^{\rm (CY)}]=[J]$ whose associated metric $g^{\rm (CY)}$ is Ricci-flat. Introducing a basis $\{J_i\} $ of $H^{1,1}(X)$, a generic K\"ahler form $J$ can be written as
\begin{equation}
    J=t^iJ_i\; ,
\end{equation}    
where $t^i$ are the K\"ahler moduli which, together with the axions $\chi^i$ in the expansion $B=\chi^iJ_i$ of the NS two-form, make up the bosonic part of the four-dimensional chiral multiplets $T^i=t^i+i\chi^i$. 

Fixing the K\"ahler class $[J]$, the volume of $X$ can be computed with any closed $(1,1)$ form $J$ in that class
\begin{equation}
 V=\int_X\sqrt{g}=\frac{1}{3!}\int_XJ\wedge J\wedge J=\frac{\kappa_T}{3!}\;,\qquad \kappa_T=d_{ijk}t^it^jt^k\;,\qquad
 d_{ijk}=\int_XJ_i\wedge J_j\wedge J_k\; ,
\end{equation} 
where $d_{ijk}$ are the triple-intersection numbers of $X$ with respect to the basis $\{J_i\}$. If $X$ admits a freely acting discrete symmetry $\Gamma$, the volume of $\hat X = X/\Gamma$ is related to $V$ by 
\begin{equation}
\hat V = \frac{V}{|\Gamma|}~.
\end{equation}
Moreover, denoting by $\hat{J}$ the K\"ahler form on~$\hat{X}$ which descends from $J$ and by~$\hat{g}$ the associated K\"ahler metric, the downstairs volume $\hat{V}$ can be written as
\begin{equation}\label{Vhat}
\hat{V}=\int_{\hat{X}}\sqrt{\hat{g}}=\frac{1}{3!}\int_{\hat{X}}\hat{J}\wedge\hat{J}\wedge\hat{J}=\frac{\hat{\kappa}_T}{3!}\quad\Rightarrow\quad
\hat{\kappa}_T=\frac{\kappa_T}{|\Gamma|}~.
\end{equation}

Apart from the K\"ahler moduli $T^i$, the gravitational moduli fields include the four-dimensional dilaton chiral multiplet $S=s+i\sigma$, where $s$ is the dilaton field and $\sigma$ the associated dilatonic axion, as well as the complex structure moduli $Z^A$, which can be expressed in geometrical terms as follows. 

Let $\Omega$ denote the holomorphic $(3,0)$-form on $X$, which is unique up to a constant. Following Ref.~\cite{Candelas:1990pi}, we consider homogeneous coordinates $\mathcal Z^A$, with $A = 0,1,\ldots,h^{2,1}(X)$, on the complex structure moduli space of $X$. The corresponding affine coordinates on the patch with $\mathcal Z^0 \neq 0$ are denoted by $Z^a = \mathcal Z^a/\mathcal Z^0$, with $a = 1,\ldots, h^{2,1}(X)$. The geometry of the moduli space is encoded in a holomorphic, homogeneous function of degree 2 in the coordinates $\mathcal Z^A$, called pre-potential and denoted by $\mathcal F(\mathcal Z)$. Introducing
a standard symplectic basis $(\alpha_A,\beta^B)$ on $H^3(X)$ and a dual basis of three-cycles denoted by $(\mathcal A^A,\mathcal B_B)$ such that
\begin{equation}
\int_X \alpha_a\wedge \alpha_B = \int_X \beta^A\wedge \beta^B = 0~,\qquad \int_X \alpha_A\wedge \beta^B = \int_{\mathcal A^B} = \delta_A^B=-\int_{\mathcal B_A} \beta^B~,
\end{equation}
the complex structure moduli $\mathcal Z^A$ and the derivatives $\mathcal{F}_A=\partial \mathcal{F}/\partial \mathcal Z^A$ of the pre-potential $\mathcal{F}$ can be computed in terms of period integrals of $\Omega$,
\begin{equation}
    \mathcal Z^A=\int_{\alpha^A}\Omega\;,\qquad \mathcal{F}_B=\int_{\beta_B}\Omega\; ,
\end{equation}
%
In analogy with the K\"ahler sector, we can introduce the real quantity $\kappa_Z$ defined as
\begin{equation}
\kappa_Z=i\int_X\Omega\wedge\bar{\Omega}=i\left(\bar{\mathcal  Z}^A\mathcal{F}_A-\mathcal Z^A\bar{\mathcal{F}}_A\right)\; .
\end{equation}
Denoting the downstairs $(3,0)$-form by $\hat{\Omega}$, the corresponding quantity $\hat{\kappa}_Z$ on $\hat X$ is given by
\begin{equation}\label{kappahat}
\hat{\kappa}_Z=i\int_{\hat{X}}\hat{\Omega}\wedge\bar{\hat{\Omega}}=\frac{\kappa_Z}{|\Gamma|}~.
\end{equation}

For a given CY manifold, the holomorphic $(3,0)$-form $\Omega$, as well as some reference K\"ahler form $J^{\rm (ref)}$ in the given K\"ahler class can usually be written down explicitly. However, the K\"ahler form $J^{\rm (CY)}$ associated with the unique Ricci-flat metric in the specified K\"ahler class is not easily found and analytic expressions for (compact) CY three-folds are not known. To obtain $J^{\rm (CY)}$ one has to solve, for a given $\Omega$, the non-linear Monge-Amp\`ere equation
\begin{equation}\label{MAeq}
    J^{\rm (CY)}\wedge J^{\rm (CY)}\wedge J^{\rm (CY)}=ik\,\Omega\wedge\bar{\Omega}\;,\qquad k=\frac{\kappa_T}{\kappa_Z}\;,\qquad J^{\rm (CY)} = J^{\rm (ref)} + \partial \bar\partial \phi~,
\end{equation}
where $\phi$ is a (globally defined) real function on $X$. Solving for $\phi$ is precisely one of the tasks we will tackle numerically with the help of neural network techniques.

\subsubsection{The bundle metric}\label{sec:bundleMetric}

 The Donaldon-Uhlenbeck-Yau theorem guarantees that a holomorphic polystable vector bundle on a compact K\"ahler manifold with vanishing slope admits a HYM connection. 
 This connection, $\nabla$, can be locally expressed in terms of the gauge field $A$ as $\nabla=d+A$. The defining property of the HYM connection is that its associated field strength $F=dA+A\wedge A$ satisfies
\begin{equation}\label{HYM}  F_{\al\be}=F_{\bar{\al}\bar{\be}}=0\;,\qquad g^{\al\bar{\be}}F_{\al\bar{\be}}=0\; .
\end{equation}
Satisfying these equations can impose further restrictions on the moduli space~\cite{Anderson:2011cza, Anderson:2014xha, delaOssa:2014cia}. The first two equations~\eqref{HYM}, which imply that $F$ has to be a $(1,1)$ form can restrict the naive complex structure moduli space $H^{2,1}(X)\oplus H^1(X,V\otimes V^*)$ (see Refs.~\cite{Anderson:2010mh, Anderson:2011ty} for a presentation of the associated mathematical and field theoretic formalisms), while the third equation~\eqref{HYM} can restrict the naive K\"ahler moduli space~$H^{1,1}(X)$~\cite{Sharpe:1998zu, Lukas:1999nh, Blumenhagen:2005ga, Anderson:2009sw, Anderson:2009nt}. This will be analysed in more detail for the case of line bundle models but is not essential for the present discussion. 

The HYM connection can be expressed in terms of a Hermitian bundle metric $H$ on $V$ by writing
\begin{equation}
 A=\bar{H}^{-1}\partial\bar{H}~,\qquad F=\bar{\partial}(\bar{H}^{-1}\partial\bar{H})~.
 \end{equation}
 Then, the field strength is a $(1,1)$-form and the first two equations~\eqref{HYM} are automatically satisfied, while the third equation
\begin{equation}
 g^{\al\bar{\be}}F_{\al\bar{\be}}=0\; ,
\end{equation}
known as the HYM equation, can be seen as an equation for the bundle metric $H$. This equation is non-linear and difficult to solve, let alone the fact that it involves the Ricci-flat metric $g$. In the following sections we will describe how this can be achieved numerically using neural network techniques. Once $H$ is known, it can be used to construct bundle metrics on all the associated bundles $\mathcal V_R$ relevant for our models, as listed in Table~\ref{tab:SU5coh}. We will denote these associated bundle metrics on $\mathcal V_R$ by $H_R$ with gauge fields $A_R=\bar{H}_{R}^{-1}\partial\bar{H}_R$ and field strengths $F_R=\bar{\partial}\left(\bar{H}_{R}^{-1}\partial\bar{H}_R\right)$.

\subsubsection{Harmonic forms}
Recall that the upstairs matter fields in $G_{\rm GUT}$-multiplets $R$ are represented by the cohomology groups $H^1(X,\mathcal V_R)$, as in Table~\ref{tab:SU5coh}. A downstairs multiplet $r\subset R$ can be identified with the $\Gamma$-invariant subspace of $H^1(X,\mathcal V_R)$, as detailed in Table~\ref{tab:smcoh}. In practice, we work with the upstairs forms by selecting for each downstairs form $\hat{\nu}^r_I$ the corresponding upstairs form $\nu^r_I\in H^1(X,\mathcal V_R)$ with the correct $\Gamma$-transformation, as in Table~\ref{tab:smcoh}, from which it descends. 

To discuss the harmonic equation for these forms, we choose a specific multiplet $R$ and simplify the notation by writing $\mathcal V=\mathcal V_R$, $H=H_R$, $A=A_R$ and $\nu=\nu^r$. If we introduce a holomorphic trivialisation $(s_i)$, with $i=1,\ldots,\, {\rm rk}({\mathcal V})$, for ${\mathcal V}$, we can write $\nu=\nu^is_i$, where the $\nu^i$ are regular $(0,1)$-forms. Then the derivative $\bar{\partial}_{\mathcal V}$ and the Hodge star $\bar{\star}_{\mathcal V}$ can be defined by
\begin{equation}\label{Hodgestardef}
\bar{\partial}_{\mathcal V}\nu=\bar{\partial}\nu^is_i\;,\qquad
 \bar{\star}_{\mathcal V}\nu=H_{ji}(\star\bar{\nu}^i)s_\star^j
\end{equation} 
where $(s^j_\star)$ is a trivialisation of ${\mathcal V}^*$, dual to $(s_i)$, and $\star$ is the ordinary Hodge star on differential forms. With these definitions, we can introduce the adjoint $\bar{\partial}^\dagger_{\mathcal V}=-\bar{\star}_{\mathcal V}\circ\bar{\partial}_{\mathcal V}\circ \bar{\star}_{\mathcal V}$ and the Laplacian $\Delta_{\mathcal V}=\bar{\partial}^\dagger_{\mathcal V}\bar{\partial}_{\mathcal V}+\bar{\partial}_{\mathcal V}\bar{\partial}_{\mathcal V}^\dagger$. Then the harmonic equation for $\nu$ can be written as
\begin{equation}\label{harm1}
\Delta_{\mathcal V}\nu=0\qquad\Leftrightarrow\qquad \bar{\partial}_{\mathcal V}\nu=0\;,\quad \bar{\partial}_{\mathcal V}^\dagger\nu=0\; .
\end{equation}
If we describe $\nu$ locally, relative to the trivialisation $(s_i)$, by a vector $\boldsymbol{\nu}=(\nu^i)_{i=1,\ldots ,{\rm rk}({\mathcal V})}$ of $(0,1)$-forms, then the harmonic equations on the right of Eq.~\eqref{harm1} can, equivalently, be written as
\begin{equation}\label{harm2}
\bar{\partial}\boldsymbol{\nu}=0\;,\qquad
(\partial+A)\star\boldsymbol{\nu}=0\;\Leftrightarrow\;
\partial(\bar{H}\star\boldsymbol{\nu})=0\;\Leftrightarrow\; J^{\rm (CY)}\!\wedge J^{\rm (CY)}\!\wedge\partial(\bar{H}\boldsymbol{\nu})=0\; .
\end{equation}
Note, these are complicated equations which involve both the Ricci-flat CY metric (via the Hodge star) and the HYM connection $A$. We will explain later how they can be solved with machine learning methods.

\subsection{The 4d effective field theory}
Having described how to obtain the low-energy particle content of a compactification and how to compute the associated objects in differential geometry we are now ready to relate these quantities to the four-dimensional effective theory.

\subsubsection{General structure of effective theory}
The low-energy theory derived from CY compactifications with holomorphic poly-stable vector bundles and space-time filling five-branes wrapping effective curves corresponds to a four-dimensional $N=1$ supergravity theory. For suitable choices of bundles, the gauge group is $G_{\rm SM}$ times a number of $U(1)$ factors, where $G_{\rm SM}=SU_c(3)\times SU_W(2)\times U_Y(1)$ and the extra $U(1)$ factors are typically Green-Schwarz anomalous~\cite{Anderson:2012yf} with associated super-heavy gauge bosons. Consequently, the supergravity contains, in addition to the gravity multiplet, vector multiplets associated to the standard model group $G_{\rm SM}$ as well as chiral multiplets, while the additional $U(1)$'s appear as global selection rules~\footnote{In special cases, some of the $U(1)$ symmetries are anomaly-free with massless gauge bosons. Such $U(1)$ symmetries need to be spontaneously broken for a phenomenologically viable theory and this can be accomplished by deforming the bundle away from the locus where the $U(1)$ symmetries in question arise.}.

The chiral multiplets relevant for our discussion split into two subsets: the geometric moduli originating from the 10-dimensional gravity sector and matter fields originating from the 10-dimensional $E_8$ gauge multiplet. We denote the geometric moduli by $\mathcal{M}=(S,T^i,Z^a)$, with the dilaton multiplet $S$, the K\"ahler moduli $T^i$, where $i=1,\ldots,h^{1,1}(\hat X)$, and the complex-structure moduli $Z^a$, where $a=1,\ldots,h^{2,1}(\hat X)$. When useful, the complex-structure sector may equivalently be described in terms of the homogeneous coordinates $\mathcal Z^A$, $A=0,\ldots,h^{2,1}(\hat X)$, introduced above. Additional chiral multiplets, such as five-brane position moduli, as well as hidden-sector fields not relevant for the Yukawa couplings considered here, will be suppressed in the following. The matter fields are denoted by $C_r^I=(c_r^I,\psi_r^I)$, with bosonic and fermionic components $c_r^I$ and $\psi_r^I$, respectively, a label $r$ which indicates the $G_{\rm SM}$ representation of the multiplet and a family index $I$, which may run over families with different extra $U(1)$ charges. 

As usual, the supergravity is specified by the K\"ahler potential $K$, the superpotential $W$ and the gauge kinetic function $f$. The K\"ahler potential has the structure
\begin{equation}
\begin{aligned}
K ~&=~ K_{\rm mod}(\mathcal{M},\bar{\mathcal M})+K_{\rm matter}(\mathcal{M},\bar{\mathcal M},C,\bar{C})\\[4pt]
&=-\ln(S+\bar{S})-\ln(\hat{\kappa}_T)-\ln(\hat{\kappa}_Z) + \sum_{r,I,J}K_{IJ}^r(\mathcal{M},\bar{\mathcal M})\,C^I_r\bar{C}^J_r\; ,
\end{aligned}
\end{equation}
where $K_{IJ}^r$ is the matter field K\"ahler metric for multiplets with $G_{\rm SM}$ representation $r$ and $\hat{\kappa}_T$, $\hat{\kappa}_Z$ have been introduced in Eqs.~\eqref{Vhat} and \eqref{kappahat}, respectively. It is useful to write the matter field K\"ahler metrics as
\begin{equation}\label{Krescale}
K_{IJ}^r=\frac{1}{\hat{V}^{1/3}}\mathcal{K}_{IJ}^r\; ,  
\end{equation}
since, as we will see, the re-scaled metrics $\mathcal{K}_{IJ}^r$ turn out to be independent of the overall volume $\hat{V}$. 

The superpotential has the form
\begin{equation}\label{W}
 W=W_{\rm mod}(\mathcal{M})+W_{\rm matter}(\mathcal{M},C)\; ,
 \end{equation}
where $W_{\rm mod}$ is the moduli superpotential and 
\begin{equation}
 W_{\rm matter}=\sum_{r,s,t}\sum_{I,J,K}\Lambda_{IJK}^{rst}(\mathcal M)C^I_rC^J_{s}C^K_{t}~.   
\end{equation}
The holomorphic Yukawka couplings $\Lambda_{IJK}^{rst}$ are non-zero only if the tensor product $r\otimes s\otimes t$ of $G_{\rm SM}$ representations $r$, $s$, $t$ contains a singlet. In this case, the cubic $C_r^IC_s^JC_t^K$ in Eq.~\eqref{W} is understood to represent this $G_{\rm SM}$ singlet. Moreover, the additional $U(1)$ symmetries further constrain both the matter field K\"ahler metrics $\mathcal{K}_{IJ}^r$ and the holomorphic Yukawa couplings $\Lambda_{IJK}^{rst}$. This will be discussed more explicitly for the example models considered later on.

The gauge kinetic function is universal for the three factors of the standard model gauge group and, in the absence of five-brane corrections, is given by
\begin{equation}
    f=S+\beta_iT^i\;,\qquad  \beta_i =\frac{1}{|\Gamma|} \left(c_{2i}(V)-\frac{1}{2}c_{2i}(TX)\right)\;,
\end{equation}
where the second expression is written in terms of the upstairs bundle and Calabi--Yau data. In the presence of five-branes, additional contributions depending on the five-brane position moduli appear in the gauge kinetic function. Equivalently, in terms of downstairs quantities, one may write 
\begin{equation}
\beta_i=c_{2i}(\hat V)-\frac{1}{2}c_{2i}(T\hat X)
\end{equation}
in terms of downstairs quantities. With $S=s+i\sigma$ and $T^i=t^i+i\chi^i$, the gauge coupling at the compactification scale is therefore determined by
\begin{equation}
    \frac{1}{g_{\rm GUT}^2} ={\rm Re}\,f =s+\beta_it^i\;,\qquad \alpha_{\rm GUT} = \frac{g_{\rm GUT}^2}{4\pi} = \frac{1}{4\pi\left(s+\beta_it^i\right)}\;.
\end{equation}

\subsubsection{Physical Yukawa couplings}
From the supergravity component action~\cite{Wess:1992cp}, we are mainly interested in the matter field kinetic terms and Yukawa interactions, which (choosing Minkowsi space-time, dropping gauge interactions and higher-order matter field terms) read
\begin{equation}\label{Lcomp}
    \mathcal{L}=-\frac{1}{\hat{V}^{1/3}}\sum_{r,I,J}\mathcal{K}_{IJ}^r\left[\partial_\mu c_r^I\partial^\mu \bar{c}_r^J+i\bar{\psi}_r^J\bar{\sigma}^\mu\partial_\mu\psi_r^I\right]-\sqrt{\frac{3}{s \hat{V}\hat{\kappa}_Z}}\sum_{r,s,t}\sum_{I,J,K}\left[\Lambda_{IJK}^{rst}c_r^I\psi_s^J\psi_t^K+\cdots\right]
\end{equation}
and the dots stand for terms with $r,s,t$ cyclically permuted. 

The physical Yukawa couplings, $\lambda_{IJK}^{rst}$ which appear in the standard model are defined relative to canonically normalised kinetic terms for all fields involved. Hence, to relate holomorphic and physical Yukawa couplings we need to canonically normalise the kinetic terms in the Lagrangian~\eqref{Lcomp}. To do this, we introduce the field re-definitions
\begin{equation}\label{Kdiag}
    c_r^I=\hat{V}^{1/6}{P_K^r}^I\tilde{c}_r^K\;,\qquad
    \psi_r^I=\hat{V}^{1/6}{P_K^r}^I\tilde{\psi}_r^K\;, \qquad {P^r_K}^I\mathcal{K}^r_{IJ}\bar{P}^{r\, J}_L=\delta_{KL}\; ,
\end{equation}
where $P^r$ are general linear matrices which transform the K\"ahler metrics $\mathcal{K}^r$ into unit matrices, as in the third Eq.~\eqref{Kdiag}. Then, the new fields $\tilde{c}_r^I$ and $\tilde{\psi}_r^I$ are canonically normalised and their physical Yukawa couplings are given by
\begin{equation}\label{Yukphys}
     \lambda_{IJK}^{rst}=\sum_{L,M,N}\sqrt{\frac{3}{s\hat{\kappa}_Z}}{P^r_I}^L{P^s_J}^M{P^t_K}^N\Lambda_{LMN}^{rst}\; .
\end{equation}
An interesting feature of this formula is that the dependence on the overall compactification volume $\hat{V}$ has dropped out. Since the physical Yukawa couplings involve both the holomorphic Yukawa couplings and the matter field K\"ahler metrics, a string calculation will have to determine both types of quantities. Next we present the general formulae to do this.

\subsubsection{Holomorphic Yukawa couplings from string theory} \label{sec:holyuk}
Suppose we are interested in the holomorphic Yukawa couplings $\Lambda_{IJK}^{rst}$ between $G_{\rm SM}$ multiplets $r$, $s$, $t$ such that $r\otimes s\otimes t$ contains a standard model singlet. For now, we consider heterotic models with general bundles and specialise to line bundle models later on. 
From Table~\ref{tab:smcoh}, each matter field $C^I_r$ with $G_{\rm SM}$ representation $r$ is associated to a downstairs harmonic $(0,1)$-form $\hat{\nu}_I^r$ which descends from an upstairs harmonic form $\nu_I^r\in H^1(X,\mathcal V_R)$. A careful dimensional reduction of the 10-dimensional supergravity to four dimensions, as summarised in Appendix~\ref{app:reduction}, shows that the holomorphic Yukawa couplings are given by
\begin{equation}\label{Wred}    \Lambda_{IJK}^{rst}=\int_{\hat{X}}\hat{\nu}_I^r\wedge\hat{\nu}_J^s\wedge\hat{\nu}_K^t\wedge\hat{\Omega}=\frac{1}{|\Gamma|}\int_X\nu_I^r\wedge \nu_J^s\wedge\nu_K^t\wedge\Omega\; ,
\end{equation}
where the integral on the right is written in terms of upstairs quantities. The standard model representations $r$, $s$, $t$ arise from the branching of the GUT multiplets $R$, $S$, $T$ with associated bundles $\mathcal V_R$, $\mathcal V_S$, $\mathcal V_T$. The tensor product $\mathcal V_R\otimes \mathcal V_S\otimes \mathcal V_T$ must contain a trivial line bundle and the (suppressed) bundle indices in Eq.~\eqref{Wred} are contracted so that $\nu_I^r\wedge \nu_J^s\wedge\nu_K^t$ is a section of this trivial line bundle. 

The holomorphic Yukawa couplings are invariant under a change of representative $\nu_I^r\mapsto \nu_I^r+\bar{\partial}_{\mathcal V_R}\sigma_I^r$. This follows by integration by parts in Eq.~\eqref{Wred}, using
$\bar{\partial}\Omega=0$ and the fact that the remaining bundle-valued forms are $\bar{\partial}$-closed. Hence the integral depends only on the corresponding Dolbeault cohomology classes and can be evaluated using any representatives of these classes. In particular, the harmonic representatives are not required. Since the Ricci-flat Calabi--Yau metric and the HYM bundle metric enter only in selecting harmonic representatives, the holomorphic Yukawa couplings are independent of these metrics.

At the level of the classical dimensional reduction considered here, this also implies independence from the K\"ahler moduli: varying the K\"ahler moduli changes the Ricci-flat and HYM metrics but leaves the complex structure of $X$, the holomorphic structure of the bundle and the relevant Dolbeault cohomology classes unchanged. By contrast, variations of the complex structure or bundle moduli change the holomorphic data entering Eq.~\eqref{Wred}, through $\Omega$ and the relevant $\bar{\partial}$-operators, respectively. The holomorphic Yukawa couplings can therefore depend holomorphically on the complex-structure and bundle moduli.

For models with split bundles $V=\bigoplus_{a=1}^f U_a$, each $(0,1)$-form $\nu_I^r$ in Eq.~\eqref{Wred} has associated $S(U(1)^f)$ charge $\mathbf q(r,I)$. 
Of course, the Yukawa couplings can be non-zero only if they are $S(U(1)^f)$-invariant, that is, if $\mathbf q(r,I)+ \mathbf 
 q(s,J)+ \mathbf q(t,K)\sim 0$. 

\subsubsection{Matter field K\"ahler metrics from string theory}\label{sec:mattermetric}
The second ingredient we require is a formula for the matter field K\"ahler metrics. Starting with the case of a general vector bundle, we consider matter fields $C_r^I$ with standard model representation $r$ and associated upstairs and downstairs harmonic $(0,1)$-forms $\nu_I^r\in H^1(X,\mathcal V_R)$ and $\hat{\nu}_I^r$. Then, the matter field K\"ahler metric~$K_{IJ}^r$ can be computed from the formula (see Appendix~\ref{app:reduction})
\begin{equation}\label{K1}
 K_{IJ}^r=\frac{1}{2\hat{V}}\int_{\hat{X}}\hat{\nu}^r_I\wedge(\bar{\star}_{\hat{\mathcal V}_R}\hat{\nu}^r_J)=\frac{1}{2V}\int_X\nu^r_I\wedge(\bar{\star}_{\mathcal V_R}\nu^r_J)\; ,
\end{equation}
where the second integral is written in terms of upstairs quantities. Using the definition~\eqref{Hodgestardef} of the Hodge star on the bundle $\mathcal V_R$, this can also be written as
\begin{equation}\label{K2}
    K_{IJ}^r=\frac{1}{2V}\int_X\nu_I^{r,i}\wedge (H_{R,ij}\star\bar{\nu}_J^{r,j})=\frac{i}{4V}\int_XJ\wedge J\wedge \nu_I^{r,i}\wedge(H_{R,ij}\bar{\nu}_J^{r,j})~,
\end{equation}
where $H_R$ is the bundle metric on $\mathcal V_R$, $i,j,\cdots$ are bundle indices and the star is now the ordinary Hodge star on $X$. The second equality follows from the formula 
\begin{equation}
\star\bar{\nu}=\frac{i}{2}J\wedge J\wedge\bar{\nu}
\end{equation}
for the Hodge dual of a $(1,0)$-form $\bar{\nu}$ on a CY manifold, where $J=J^{\rm (CY)}$ is the K\"ahler form associated with the Ricci flat metric.

Some remarks are in order. First, note from the second integral in Eq.~\eqref{K2} and the fact that the K\"ahler form $J$ scales with $V^{1/3}$ that the overall scaling of the K\"ahler metric $K^r_{IJ}$ is with $1/V^{1/3}$. This motivates the definition of the re-scaled K\"ahler metrics $\mathcal{K}^r_{IJ}$ in Eq.~\eqref{Krescale} and shows that they are indeed invariant under an overall scaling $t^i\mapsto \ell t^i$ of the K\"ahler moduli. Secondly, unlike for the holomorphic Yukawa couplings, the integrals in Eqs.~\eqref{K1} and \eqref{K2} are not invariant under a change $\nu^r_I\mapsto \nu^r_I+\bar{\partial}\sigma_I^r$ of representative. This means that we do require the harmonic representatives $\nu_I^r$, and hence the Ricci-flat CY metric and the HYM bundle metrics, in order to calculate the matter field K\"ahler metrics. Neither of these quantities can be written down in analytic form and this is the main reason why computing the physical Yukawa couplings is hard and why efficient numerical methods are needed.

Specialising to line bundle models, we consider matter multiplets $C_r^I$ with $G_{\rm SM}$ representation $r$ and $S(U(1)^5)$ charge $\mathbf q(r,I)$. Their associated upstairs and downstairs harmonic $(0,1)$-forms are denoted by 
\begin{equation}
\nu_I^r\in H^1(X,L_{\mathbf q(r,I)})\quad\text{ and }\quad \hat{\nu}_I^r\in H^1_{\chi_{L_{\mathbf q(r,I)}}\otimes W_r}(\hat X,\hat L_{\mathbf q(r,I)})~,    
\end{equation}
respectively. Then the formula for the matter field K\"ahler metric simplifies to
\begin{equation}\label{Kline}
    K^r_{IJ}=\frac{1}{2\hat{V}}\int_{\hat{X}}\hat{\nu}_I^r\wedge(\bar{\star}_{\hat L_{\mathbf q(r,I)}}\hat{\nu}_J^r)=\frac{1}  {2V}\int_{X}\nu_I^r\wedge(\bar{\star}_{L_{\mathbf q(r,I)}}\nu_J^r)=\frac{1}{2V}\int_X J\wedge J\wedge \nu_I^r\wedge (H_{\mathbf q(r,I)}\bar{\nu}_J^r)\; .
\end{equation}
Note that an entry $K_{IJ}^r$ is allowed by the $U(1)$ symmetries and can be non-zero only if $\mathbf q(r,I)=\mathbf q(r,J)$. In particular, all diagonal entries are allowed but, depending on the $U(1)$ charges, some off-diagonal terms may be non-zero as well. In the example models studied later on we will see that non-diagonal K\"ahler metrics do indeed arise.

\subsubsection{Standard model Yukawa couplings}
So far, we have written down generic equations expressed in terms of arbitrary standard model multiplets $r$. To set the notation, it is useful to be more specific and write out specific formulae for the various standard model Yukawa couplings. We use the standard names for the (chiral) multiplets in the MSSM, as in Table~\ref{tab:smcoh}, to label the multiplets $r$, so we use labels $r=Q,U,D,\mathcal{L},E,\mathcal S$ to specialise the general equations above. 

The detailed matter field K\"ahler potential has the form
\begin{equation}
\begin{aligned}
    K_{\rm matter}&=K^Q_{IJ}Q^I\bar{Q}^J+K^U_{IJ}U^I\bar{U}^J+K^D_{IJ}D^I\bar{D}^J+K^L_{IJ}\mathcal{L}^I\bar{\mathcal L}^J+K^E_{IJ}E^I\bar{E}^J\\
&\qquad\qquad+K^S_{IJ}\mathcal S^I\bar{\mathcal S}^J+K^{\caH^u}\caH^u\bar{\caH}^u+K^{\caH^d}\caH^d\bar{\caH}^d
\end{aligned}
\end{equation}
and the matter field superpotential is given by
\begin{equation}\label{W2}
 W_{\rm matter}=Y^U_{IJ}\caH^uQ^IU^J+Y^D_{IJ}\caH^dQ^ID^J+Y^L_{IJ}\caH^d\mathcal{L}^IE^J+Y^S_{IJ}\caH^u\mathcal{L}^I \mathcal S^J+\cdots
\end{equation}
where the dots denote potential R-parity violating terms which will not be considered here. Note that the bundle moduli $\mathcal S^I$ are $G_{\rm SM}$ singlets and are, hence, candidates for right-handed neutrinos, as indicated by the last term in the superpotential~\eqref{W2}.

Let us focus on the quark sector for line bundle models and write down more explicit formulae for the above couplings. With the  correspondence between field, bundle metric and and harmonic $(0,1)$-forms as in Table~\ref{tab:quarks}, the general formula~\eqref{Wred} for the holomorphic Yukawa couplings can be specialised to the up- and down-quark sectors:
\begin{equation}
 Y^U_{IJ}=\frac{2}{|\Gamma|}\int_X\nu^{\caH^u}\wedge \nu^Q_I\wedge\nu^U_J\wedge\Omega\;,\qquad
 Y^D_{IJ}=\frac{2}{|\Gamma|}\int_X\nu^{\caH^d}\wedge \nu^Q_I\wedge\nu^D_J\wedge\Omega\; .
\end{equation}
where the extra factor of $2$ is from picking the ordering of the $\nu^Q_I$ and $\nu^{U/D}_J$.

\bgroup
\begin{table}[!h]
\begin{center}
\def\arraystretch{1.4}
    \begin{tabular}{|c|c|c|c|c|}\hline
    field $C_r^I$&charge type&bundle metric $H_{\mathbf q(r,I)}$&form $\nu_I^r$&cohomology $H^1(X,L_{\mathbf q(r,I})$\\\hline\hline
    $Q^I$&$\mathbf e_{a}$&$H_{\mathbf e_{a}}$&$\nu^Q_I$&$H^1(X,L_{{a}})$\\\hline
    $U^I$&$\mathbf e_{a}$&$H_{\mathbf e_{a}}$&$\nu^U_I$&$H^1(X,L_{a})$\\\hline
    $D^I$&$\mathbf e_{a}+\mathbf e_{b}$&$H_{\mathbf e_{a}+\mathbf e_{b}}$&$\nu^D_I$&$H^1(X,L_{a}\otimes L_{b})$\\\hline
    $\mathcal H^d$&$\mathbf e_{a}+\mathbf e_{b}$&$H_{\mathbf e_{a}+\mathbf e_{b}}$&$\nu^{\caH^d}$&$H^1(X,L_{a}\otimes L_{b})$\\\hline
    $\mathcal H^u$&$-\mathbf e_{a}-\mathbf e_{b}$&$H_{-\mathbf e_{a}-\mathbf e_{b}}$&$\nu^{\caH^u}$&$H^1(X,L_{a}^*\otimes L_{b}^*)$\\\hline
    \end{tabular}
    \captionsetup{width=.85\linewidth}
    \caption{\itshape Correspondence between matter fields, bundle metrics and harmonic forms for the quark sector of line bundle models. Note that the indices $a,b=1,\ldots, 5$ labelling the $S(U(1)^5)$ charges depend on the type of field as well as on the family $I$.}\label{tab:quarks}
    \end{center}
\end{table}
\egroup

From $S(U(1)^5)$ invariance, only entries $Y^U_{IJ}$ with $\mathbf q(H^u)+\mathbf q(Q,I)+\mathbf q(U,J)\sim 0$ and entries $Y^D_{IJ}$ with $\mathbf q(\mathcal H^d)+\mathbf q(Q,I)+\mathbf q(D,J)\sim 0$ can be non-zero. More specifically, if the $SU(1)^5)$ charge of the up-Higgs is $\mathbf q(\mathcal H^u)=-\mathbf e_a-\mathbf e_b$ then only entries in $Y^U_{IJ}$ with $\mathbf q(Q,I)=\mathbf e_a$ and $\mathbf q(U,J)=\mathbf e_b$ (or $\mathbf q(Q,I)=\mathbf e_b$ and $\mathbf q(U,J)=\mathbf e_a$) can be non-zero. For the down-quark sector, if $\mathbf q(\mathcal H^d)=\mathbf e_a+\mathbf e_b$, $\mathbf q(Q,I)=\mathbf e_c$ and $\mathbf q(D,J)=\mathbf e_d+\mathbf e_f$, then the entry $Y^D_{IJ}$ can be non-zero only if $\mathbf e_a+\mathbf e_b+\mathbf e_c+\mathbf e_d+\mathbf e_f=(1,1,1,1,1)\sim 0$.

Specialising Eq.~\eqref{Kline}, the matter field K\"ahler metrics in the quark sector become
\begin{align}
        K^{\mathcal{H}}&=\frac{1}{2V}\int_XJ\wedge J\wedge \nu^{\mathcal{H}}\wedge (H_{\mathbf q(\mathcal{H})}\bar{\nu}^{\mathcal{H}})\;,\quad \mathcal{H}=\caH^u,\caH^d\\
        K^C_{IJ}&=\frac{1}{2V}\int_X J\wedge J\wedge\nu^C_I\wedge(H_{\mathbf q(C,I)}\hat{\nu}^C_J)\;,\quad C=Q,U,D~.
\end{align}
As mentioned before, entries $K^C_{IJ}$ can be non-zero only if $\mathbf q(C,I)=\mathbf q(C,J)$ which allows for all diagonal terms and, depending on the charge pattern, for some off-diagonal terms. For example, if $\mathbf q(Q,1)=\mathbf q(Q,2)=\mathbf e_a$ and $\mathbf q(Q,3)=\mathbf e_b$ (for $a\neq b$) then the K\"ahler metric has the structure
\begin{equation}
    K^Q=\left(\begin{array}{ccc}\star&\star&0\\
    \star&\star&0\\0&0&\star\end{array}\right)\; .
\end{equation}
In summary, we have now set up all relevant quantities which arise in the compactification and we have explained how they relate to the effective theory. First, we require the Ricci-flat metric $g$ on the CY manifold~$X$. Further (and focusing on the line bundle case), for each low-energy multiplet $C^I_r$ with $G_{\rm SM}$ representation $r$ and $S(U(1)^5)$ charge $\mathbf q(r,I)$ we have an associated line bundle $L_{\mathbf q(r,I)}$ on which we need to compute the HYM bundle metric $H_{\mathbf q(r,I)}$. We also require the $L_{\mathbf q(r,I)}$-valued harmonic $(0,1)$-forms $\nu_I^r$ associated to each matter multiplet $C^I_r$. Given these quantities, we can calculate the holomorphic Yukawa couplings from Eq.~\eqref{Wred} and the matter field K\"ahler metrics from Eq.~\eqref{Kline}. The physical Yukawa couplings are then obtained by canonically normalising the matters fields, using Eq.~\eqref{Yukphys}.

\subsection{Line bundle models on CICY threefolds}\label{sec:CICYs}
While the general setting discussed in the previous section can in principle be applied to any smooth non-simply connected CY threefold $\hat X$ and any holomorphic poly-stable vector bundle~$\hat V$ thereon, in practice the number of choices is fairly limited. In order to achieve the level of detailed knowledge of the topology and geometry required for the calculation of particle spectra and Yukawa couplings, one needs to settle down on manifolds and bundles that can be presented in a very explicit form. 

One of the best choices in this respect is to take $\hat X$ from the class of smooth quotients by freely acting discrete groups of complete intersection CY threefolds in products of projective spaces (CICY threefolds). Several hundreds of such manifolds are known~\cite{Braun:2010vc}, many of which enjoy the useful property that the cover CICY threefold inherits its Picard group and K\"ahler cone directly from the ambient product of projective spaces~\cite{Anderson:2017aux}. Here we focus on examples taken from this class. Another viable choice corresponds to the $16$ non-simply connected CY threefolds from the Kreuzer-Skarke list of hypersurfaces in toric Fano varieties and the small number of known smooth discrete quotients of simply connected manifolds from this list~\cite{Braun:2017juz}. While such manifolds support phenomenologically viable models~\cite{He:2013ofa}, in the interest of brevity we defer a presentation of the associated details for a future analysis. In particular, it would be very much worthwhile to expand the list of known smooth discrete quotients of CY hypersurfaces in toric varieties. Other constructions such as generalised CICYs (gCICYs)~\cite{Anderson:2015iia} and Gorenstein CY threefolds (GoCYs)~\cite{Coughlan:2016gocy,Schenck:2020gocy} may eventually turn out to be equally useful and provide a source of non-simply connected threefolds, however, at present the methods of analysis for such manifolds are more limited (however, see Ref.~\cite{Larfors:2020weh} for initial work in this direction).

For $\hat V$, the most attractive choice is that of a fully split bundle or, rather, a bundle which descends through quotienting from a sum of line bundles. At every level of the analysis -- stability checks, cohomology computations, the numerical determination of hermitian Yang-Mills connections and of bundle-valued harmonic forms -- direct sums of line bundles are by far the most tractable class of bundles. Several millions of line bundle models on CICYs that are successful at the particle spectrum level have already been identified~\cite{Anderson:2013xka, Constantin:2018xkj}. Moreover, as demonstrated in Ref.~\cite{Abel:2023zwg}, the successful application of heuristic discrete optimisation techniques such as genetic algorithms and reinforcement learning means that many more models can now be produced on demand, at a rate of thousands of models per day using moderate computational resources. Here, we focus on line bundle sums on smooth CICYs and discrete quotients thereof. Further down the line and deferred for the moment to a future analysis of hermitian Yang-Mills connections, are non-abelian bundles realised through the monad or extension constructions. A fair number of successful models from this class are known~\cite{Anderson:2009mh, Constantin:2021for, Abel:2021rrj, Abel:2021ddu}, including non-abelian deformations of line bundle models. Such deformations are known to have the potential to improve the phenomenological properties of line bundle sums, as shown in Refs.~\cite{Buchbinder:2013dna, Buchbinder:2014qda, Buchbinder:2014sya} where non-abelian deformations of the model discussed in Section~\ref{sec:model1} were studied. From a computational point of view, adapting the methods discussed below to non-abelian bundles seems feasible.

\subsubsection{CICY Manifolds}
A complete intersection manifold $X\subset\mathcal A$ corresponds to a sub-manifold of a product of projective spaces $ \mathcal A = \IP^{n_1}\times \IP^{n_2}\times\ldots\times \IP^{n_m}$  constructed by intersecting transversally hypersurfaces defined by the vanishing loci of $r$ holomorphic polynomials $p_1,p_2,\ldots p_r$ that are homogeneous in the homogeneous coordinates of the projective space(s). By construction, complete intersections are projective algebraic varieties. 

Every polynomial constraint $p_i=0$ has codimension one. The required transversality condition is that the differentials of the defining polynomials are linearly independent at every point of their common zero locus, that is, $\dd p_1\wedge\cdots\wedge\dd p_r$ is nowhere vanishing there. This ensures that the common zero locus is a smooth submanifold of codimension $r$.
In this case, many of the topological and analytic invariants of the algebraic variety can be determined from the multi-degrees of the defining polynomials. , which are typically collected as columns of a configuration matrix
\begin{equation}\label{eq:config_matrix}
\cicy{\IP^{n_1} \\ \vdots \\ \IP^{n_m}}{d_{1,1}& d_{1,p}& \ldots & d_{1,r}\\ \vdots & \vdots & &\vdots \\d_{m,1}& d_{m,2}& \ldots & d_{m,r}}~.
\end{equation}
Configuration matrices should be thought of as deformation families parametrised by the coefficients of the defining polynomials. Apart from smooth manifolds (complete intersections), these families typically also include singular manifolds. 

The most basic invariant of a complete intersection $X$ belonging to the deformation family~\eqref{eq:config_matrix} is its dimension as a complex manifold given by  ${\rm dim}(X)=\sum_{i=1}^m n_i -r$. The canonical bundle of the variety can also be determined from the configuration matrix as follows: $(i)$ when $\sum_{j=1}^r d_{i,j}<n_i+1$ for all~$i$, $X$ is Fano; $(ii)$ when  $\sum_{j=1}^r d_{i,j}\leq n_i+1$ for all $i$, $X$ is semi-Fano; 
$(iii)$ when $\sum_{j=1}^r d_{i,j}=n_i+1$ for all $i$, $X$ is CY; 
$(iv)$ in all other cases, $X$ is of general type. These conditions can be determined using the adjunction formula
\begin{equation}
    K_X=K_{\mathcal A}|_X\otimes\det(N_{X/\mathcal A})\;,
\end{equation}
where $N_{X/\mathcal A}$ is the normal bundle of $X$ in $\mathcal A$. For a complete intersection specified by the configuration matrix~\eqref{eq:config_matrix}, this gives
\begin{equation}
    K_X=\mathcal O_X\left(\sum_{j=1}^r d_{1,j}-n_1-1,\ldots,\sum_{j=1}^r d_{m,j}-n_m-1\right)\;.
\end{equation}
Hence, the Calabi--Yau condition is satisfied when $\sum_{j=1}^r d_{i,j}=n_i+1$ for all $i=1,\ldots,m$.

Having made this distinction, from now on we will only be concerned with complete intersection CY manifolds (CICYs for short) in dimension three. The classification of CICY threefolds in products of projective spaces leads to a list of $7890$ configuration matrices~\cite{Candelas:1987kf,Green:1987cr}.

Other topological invariants that can be inferred from the configuration matrix of CICY threefolds are the pair of non-trivial Hodge numbers $(h^{1,1}(X),h^{2,1}(X))$, the triple intersection numbers and the second Chern class. For simply connected manifolds, these invariants completely specify the diffeomorphism class of the manifold, as shown by Wall's theorem~\cite{WALL1966}.  

Concretely, $X$ inherits from the ambient space a set of $m$ K\"ahler forms $\{J_i\}_{i=1}^m$, one from each projective space, whose classes $[J_i]$ lie in $H^2(X,\mathbb Z)$. When this set of classes forms a basis of $H^2(X,\mathbb Z)$, the embedding $X\subset \mathcal A$ is called favourable.  The total Chern class of $X$ can be computed by adjunction, giving
\begin{equation}
c(X)=c(TX) = \frac{\prod_{i=1}^m (1+[J_i])^{n_i+1}}{\prod_{j=1}^r(1+\sum_{i=1}^m d_{i,j} [J_i])}~,
\end{equation}
the first, second and third Chern classes of $X$ being obtained by expansion. 
The triple intersection numbers
\begin{equation}
d_{ijk}=[J_i]\cdot [J_j]\cdot [J_k] = \int_X J_i\wedge J_j \wedge J_k  
\end{equation}
can be computed from integrals on the ambient space due to the fact the integrand $J_i\wedge J_j \wedge J_k$ is a closed form, 
\begin{equation}
[J_i]\cdot [J_j]\cdot [J_k] = \int_\mathcal A \mu\wedge  J_i^{\mathcal A}\wedge J_j^{\mathcal A} \wedge J_k^{\mathcal A}~,  
\end{equation}
where $[J_i^{\mathcal A}]$ is the K\"ahler class on $\IP^{n_i}$ whose pullback to $X$ is $[J_i]$ and $\mu$ is the top Chern class of the normal bundle of $X$, 
\begin{equation}
\mu = \prod_{j=1}^r\sum_{i=1}^m d_{i,j} [J_i]~.
\end{equation}
Note that this method only gives the triple intersection numbers between divisor classes that descend from divsors on the ambient space. For non-favourable embeddings, $X$ contains new divisor classes and the corresponding intersection numbers need to be computed using alternative methods. However, most of the CICY threefolds in the CICY list~\cite{Candelas:1987kf,Green:1987cr} can be given a favourable embedding as argued in Ref.~\cite{Anderson:2017aux}. 

Finally, since the computation of physical Yukawa couplings requires a choice of K\"ahler structure, it is important to know the K\"ahler cone of $X$. Often, for favourable embeddings the K\"ahler cone of $X$ descends from the K\"ahler cone of $\mathcal A$ (see, for instance, Ref.~\cite{Anderson:2017aux} for a discussion of methods to determine the K\"ahler cone of CICY threefolds), such embeddings being known as \emph{K\"ahler favourable}. Given a K\"ahler favourable embedding, an arbitrary K\"ahler class on $X$ can be specified as 
\begin{equation}
[J] = \sum_{i=1}^m t^i [J_i]~,\qquad t^i\in \mathbb R_{>0}~,
\end{equation}
where $[J_i]$ are the $m$ classes inherited from the ambient space and $m=h^{1,1}(X)$. 

\subsubsection{The holomorphic top-form}
The expression for the holomorphic Yukawa couplings, Eq.~\eqref{Wred} involves the holomorphic top-form $\Omega$ on~$X$, which is unique up to a holomorphic function; $X$ being compact and connected, this holomorphic function can only be a constant. On a CICY threefold such a form can be written down explicitly, as follows. 

The construction uses the adjunction formula and can be expressed in terms of the Poincar\'e residue. Let $x_{i,a}$, with $a=0,\ldots,n_i$, denote the homogeneous coordinates on the $i$-th projective space. For each projective factor, introduce the form
\begin{equation}
    \mu_i=\sum_{a=0}^{n_i}(-1)^a x_{i,a}\,\dd x_{i,0}\wedge\cdots\wedge\widehat{\dd x_{i,a}}\wedge\cdots\wedge\dd x_{i,n_i}\;,
\end{equation}
where the hat indicates omission of the corresponding differential. This form is horizontal with respect to projective rescalings and has homogeneity degree $n_i+1$. Taking the product over all projective factors, we can construct the meromorphic top-form
\begin{equation}
    \widetilde{\Omega}=\frac{\mu_1\wedge\cdots\wedge\mu_m}{p_1\cdots p_r}\;.
\end{equation}
By virtue of the Calabi--Yau condition, the numerator and denominator have the same homogeneity degree in each projective factor. Hence, $\widetilde{\Omega}$ defines a meromorphic form on the ambient space $\mathcal A$, from which the holomorphic three-form on $X$ is obtained by taking successive Poincar\'e residues,
\begin{equation}
    \Omega=\operatorname{Res}_{p_1=\cdots=p_r=0}\widetilde{\Omega}\;.
\end{equation}

The defining equations specify how the complex coordinates on the ambient projective spaces are related to each other within the intersection locus, leaving only three independent complex coordinates. Denoting by $d=n_1+\ldots +n_p$ the dimension of the ambient space $\mathcal A$, one can define affine coordinates $z_M$ on each standard patch of $\mathcal A$. From these, one can choose three coordinates, say, $(z_1,z_2,z_3)$ to parametrize locally the CY threefold, while the remaining $r=d-3$ coordinates can be written in terms of these, $z_i(z_1,z_2,z_3)$ for $4\leq i\leq d$, using the $r$ defining  relations $p_1(z_M)=p_2(z_M)=\ldots= p_r(z_M)=0$. The holomorphic $(3,0)$-form can then be written in terms of the determinant of the $r\times r$ matrix $\partial p_i/\partial z_j$ and is explicitly given by
\begin{align}
\Omega=\frac{dz_1\wedge dz_2 \wedge dz_3}{\det(\partial p_i/\partial z_j)}\,,
\end{align}
where the coordinates $z_j$ in the denominator need to be replaced by the solutions $z_j(z_1,z_2,z_3)$ to the $r$ defining equations. In particular, when the manifold is defined by a single defining equation $p(z_1,z_2,z_3,z_4)=0$, the  holomorphic $(3,0)$-form takes the form
\begin{align}
\Omega=\frac{dz_1\wedge dz_2 \wedge dz_3}{\partial p/\partial z_4}\,,
\end{align}
where $z_4(z_1,z_2,z_3)$ solves the equation $p(z_1,z_2,z_3,z_4)=0$.

For numerical purposes, the construction of local complex coordinates on $X$ involves two choices: the choice of an affine patch in each ambient projective space and the choice of $r$ coordinates to eliminate using the defining equations. To improve numerical stability, we choose the elimination coordinates at each sampled point such that the magnitude of the Jacobian determinant appearing in the denominator of $\Omega$ is large. In the hypersurface case, this amounts to eliminating the coordinate for which the absolute value of the corresponding derivative of the defining polynomial is largest among the available affine coordinates.

The holomorphic $(3,0)$-form also plays a key role in the discussion of the complex structure moduli space, its period integrals serving as natural coordinates on this space, as briefly reviewed in Section~\ref{review:CYmetric}. Of course, the coefficients in the defining polynomials (modulo those that can be eliminated through coordinate reparametrisations or polynomial rescalings) can also serve as coordinates and this is indeed what we are going to do in our example models when studying the dependence of the quark masses on complex structure.

\subsubsection{Reference Metric}
One of the crucial quantities in the computation of physical Yukawa couplings is the Ricci-flat metric on~$X$. More specifically, in every K\"ahler class $[J]$ there exists a unique K\"ahler form whose associated metric is Ricci-flat and we would like to be able to find such metrics for arbitrary choices of the K\"ahler class. The numerical method described in the following section relies, in a first step, on the ability to write down an explicit reference K\"ahler form in the desired K\"ahler class.

CICY manifolds possess a natural K\"ahler structure inherited from the ambient product of complex projective spaces, which can serve as a reference quantity. This canonical K\"ahler form arises by restricting the Fubini-Study metrics on the embedding projective spaces. Explicitly, if $z_1,\ldots,z_n$ are affine coordinates on~$\mathbb{P}^n$,  the Fubini-Study metric on $\mathbb{P}^n$ takes the form
\begin{equation}\label{fubini_study}
    g^{\rm (FS)}_{a\bar{b}}=\frac{1}{2\pi}\partial_a\bar{\partial}_{\bar{b}}\ln(1+|z_1|^2+\ldots+|z_n|^2)\;.
\end{equation}
Note that the K\"ahler potential (written in terms of homogeneous coordinates) is defined as a function of the hermitian product on $\mathbb C^{n+1}$ and must be a homogeneous function of degree $0$ in order to be well-defined on~$\mathbb P^n$, which justifies the presence of the logarithm.  

For a product of projective spaces $ \mathcal A = \IP^{n_1}\times \IP^{n_2}\times\ldots\times \IP^{n_s}$, the Fubini-Study metric is block-diagonal, each block taking the form~\eqref{fubini_study}. Restricting this metric to a CICY sub-space $X$ gives a metric whose Ricci form vanishes only in cohomology,
\begin{equation}
    g_{a\bar{b}}^{({\rm FS})}=\frac{1}{2\pi}\left.\sum_{i=1}^m t^i\partial_a\bar{\partial}_{\bar{b}}\ln(\kappa_i)\right|_X\;,
\end{equation}
where $t^i\in\mathbb{R}_{>0}$ are the K\"ahler parameters (assuming a K\"ahler favourable embedding) and 
\begin{equation}
\kappa_i = 1+|z_{i,1}|^2+\ldots+|z_{i,n_i}|^2~.
\end{equation}
The restriction to $X$ should be understood as the pullback of the Fubini-Study metric from $\mathcal A$ to $X$. 

Equivalently, the reference metric can be constructed using homogeneous coordinates by replacing $\kappa_i$ with $\widetilde{\kappa}_i=\sum_{a=0}^{n_i}|x_{i,a}|^2$. The resulting metric on the space of homogeneous coordinates is
\begin{equation}
    \widetilde{g}^{({\rm FS})}_{M\bar N}=\frac{1}{2\pi}\sum_{i=1}^m t^i\partial_M\bar{\partial}_{\bar N}\ln\widetilde{\kappa}_i\;.
\end{equation}
This is the pullback of the ambient Fubini--Study metric and is degenerate along the directions generated by the Euler vector fields $E_i=\sum_{a=0}^{n_i}x_{i,a}\partial/\partial x_{i,a}$, corresponding to projective rescalings. Pulling this metric back to local coordinates on $X$ gives the reference metric $g^\rf$. Working with homogeneous coordinates in this way facilitates the numerical evaluation of geometric quantities across different coordinate patches.

The computation of physical Yukawa couplings requires the numerical evaluation of integrals over $X$, both for the holomorphic Yukawa couplings~\eqref{Wred} and for the matter field K\"ahler metrics~\eqref{K2}. We evaluate these integrals using Monte Carlo methods, based on point samples generated according to an explicitly known auxiliary measure. The construction of suitable point samples and the associated integration formulae are discussed in Section~\ref{sec:sampling-integrating}.

\subsubsection{Discrete symmetries}
Since breaking $E_8$ directly to the standard model gauge group is not an option~\cite{Anderson:2014hia}, discrete Wilson lines and, therefore, non-simply connected CY threefolds represent an indispensable ingredient of geometric heterotic model building. 

A full classification of freely acting discrete symmetries for the threefolds in the CICY list~\cite{Candelas:1987kf,Green:1987cr} which descend from linear actions on the ambient space $\mathcal A$ has been carried out in Refs.~\cite{Candelas:2008wb, Braun:2009qy} and the corresponding quotients studied in Refs.~\cite{Candelas:2010ve, Candelas:2015amz, Candelas:2016fdy, Constantin:2016xlj}. Note that this classification only takes into account the symmetries realised linearly on the ambient space $\mathcal A$ that either permute projective factors of $\mathcal A$ or act `internally' on the homogeneous coordinates of individual projective factors. Some topological properties of the corresponding quotients such as their Hodge numbers have been obtained in Refs.~\cite{Candelas:2008wb, Candelas:2010ve, Candelas:2015amz, Candelas:2016fdy, Constantin:2016xlj}. More recently, the list of discrete symmetries has been augmented in Ref.~\cite{Gray:2021kax} to include all linearly realised cyclic symmetries of the new favourable embeddings obtained in Ref.~\cite{Anderson:2017aux}. 

Most of the known discrete symmetries on CICY threefolds are abelian (products of cyclic groups). This is convenient, since the discussion of bundle equivariance is more involved for non-abelian symmetries.

\subsection{Line bundle sums}

Holomorphic line bundles are classified by their first Chern class. Given a holomorphic line bundle $L\rightarrow X$ over a CY three-fold $X$ and a basis $\{[J_i]\}$ of $H^{1,1}(X,\mathbb Z)$, the first Chern class of $L$ can be written as $c_1(L)=k^i[J_i]$, where $\mathbf k=(k^1,\ldots ,k^h)^T\in\mathbb{Z}^h$ and $h=h^{1,1}(X)$. As usual, such a line bundle is also denoted by $L=\mathcal{O}_X(\mathbf k)$. 
For a favourable CICY embedding, every line bundle on $X$ can be obtained by restricting a line bundle $\mathcal O_{\mathcal A}(k^1,\ldots,k^m)$ on the ambient product of projective spaces. This  will be useful both for constructing reference bundle metrics and for constructing representative forms of line bundle cohomology classes.

The second Chern character of a line bundle $L=\mathcal{O}_X(\mathbf k)$, required for the computation of anomalies, and the Euler characteristic, required for the computation of the chiral spectrum, are given by
\begin{align}
    \int_X {\rm ch}_2(L)\wedge [J_i]&=\int_X \frac{1}{2}c_1(L)^2\wedge [J_i]=\frac{1}{2}d_{ijl}k^jk^l\\
    {\rm ind}(L)&=\int_X\frac{1}{6}\left(c_1(L)^3+\frac{1}{2}c_1(L)c_2(TX)\right)=\frac{1}{6}\left(d_{ijl}k^ik^jk^l+\frac{1}{2}k^ic_{2,i}(TX)\right)\; .
\end{align}

For line bundle models, the vector bundle $V$ is chosen to be a sum of line bundles $L_a=\mathcal{O}_X(\mathbf k_a)$ 
\begin{equation}\label{lbs}
V=\bigoplus_{a=1}^5L_a\qquad\text{such that}\qquad
c_1(V)=\sum_{a=1}^5k_a^i[J_i]=0\; .
\end{equation}
There is no particularly deep reason for focusing on line bundle models. In fact, line bundles sums are special loci in the moduli spaces of bundles whose structure groups are generically non-abelian. As mentioned before, the main reason to consider line bundle models is technical, line bundles being much easier to handle than non-abelian bundles. For this reason, large classes of line bundle models with the right spectrum are known~\cite{Anderson:2011ns, Anderson:2013xka, Constantin:2018xkj, Abel:2023zwg}. In Section~\ref{sec:model1} we will focus on an example from these databases of line bundle standard models in order to calculate Yukawa couplings. As we will see, this task is considerably simplified by working with line bundles.  

Another important simplification that come with line bundle models is that checking poly-stability translates into a set of algebraic equations corresponding to the vanishing of all line bundle slopes for the given K\"ahler class $[J]$ of $X$, that is the equations
\begin{equation}\label{slopezero}
     \mu(L_a):=\int_X [J]\wedge [J]\wedge c_1(L_a)=d_{ijl}t^it^jk_a^l\stackrel{!}{=}0
\end{equation}
for $a=1,\ldots ,4$ need to have a common solution in the K\"ahler cone of $X$, which implies a restriction of the K\"ahler moduli space. Note that $\mu(L_5)=0$ is automatically satisfied since $c_1(V)=0$ implies a linear dependence of $c_1(L_5)$ on the first Chern classes of the first four line bundles. 
For checking the anomaly cancellation condition~\eqref{anomaly2} the following formula for the second Chern class of the line bundle sum is useful
\begin{equation}
c_{2,i}(TX) =   \int_X c_2(V)\wedge [J_i]=-\frac{1}{2}d_{ijl}\sum_{a=1}^5k_a^jk_a^l\; .
\end{equation}

\subsubsection{The particle spectrum}
Given a rank $5$ line bundle sum $V$, the low-energy gauge group for the corresponding model is given by $SU(5)\times S(U(1)^5)$, where the additional $U(1)$ symmetries are usually Green-Schwarz anomalous and their associated vector bosons super-heavy. 
The matter multiplets and their associated cohomologies are still as listen in Table~\ref{tab:SU5coh}.  The $S(U(1)^5)$ charges are conveniently described by vectors $\mathbf q\in\mathbb{Z}^5$, with the understanding that  $q$ and $q'$ are identified if $q-q'\in(1,1,1,1,1)\,\mathbb{Z}$. Every vector bundle $\mathcal V_R$ in Table~\ref{tab:SU5coh} can be written as a sum of line bundles:
\begin{equation}\label{Vdecomp}
 V=\bigoplus_{a=1}^5L_a\;,\qquad
 \Lambda^2 V=\bigoplus_{a<b}L_a\otimes L_b\;,\qquad
 V\otimes V^*=\bigoplus_{a,b}L_a\otimes L_b^*\; .
\end{equation}

The upstairs conditions to be imposed for a viable downstairs spectrum are still given by Eqs.~\eqref{upstairscond}. For line bundle models, these conditions can be written as
\begin{equation}\label{upstairscondline}
\begin{aligned}
    {\ind}(V)=\sum_{a=1}^5{\rm ind}(L_a)\stackrel{!}{=}-3|\Gamma|~,~~~
    h^1(X,V^*)=\sum_{a=1}^5h^1(X,L_a^*)\stackrel{!}{=}0~,~~~
h^1(X,\Lambda^2V^*)=\sum_{a<b}h^1(X,L_a^*\otimes L_b^*)\stackrel{!}{=}n_H\; .
\end{aligned}
\end{equation}
These conditions need to be checked by computing line bundle cohomology (using, for instance, the dedicated computer packages \cite{cicytoolkit, cicypackage, Anderson:2026eyl}), not a staightforward task but usually much simpler than computing cohomology of non-abelian bundles. 

The downstairs construction proceeds as in the general case, that is, we require a freely-acting (finite, abelian) symmetry $\Gamma$ of $X$, consider the quotient $\hat{X}=X/\Gamma$ and demand that the vector bundle $V$ has a $\Gamma$-equivariant structure so that is descends to a bundle $\hat{V}\rightarrow\hat{X}$ on the quotient. For a line bundle sum $V$, the simplest way to obtain an equivariant structure is to construct an equivariant structure on each constituent line bundle~$L_a$. In this case, each line bundle $L_a$ descends to a line bundle $\hat{L}_a\rightarrow\hat{X}$ on the quotient and $\hat{V}=\bigoplus_a\hat{L}_a$. 
As in the general case, we add to $\hat{V}$ a Wilson line bundle  $\mathcal{W}$ with structure group in the hypercharge direction of $SU(5)$, which can be described by two $\Gamma$-representations $W_2$ and $W_3$. 
The standard model multiplets and their $S(U(1)^5)$ charges are as listed in Table~\ref{tab:smcoh}. 

The upstairs conditions~\eqref{upstairscondline} already guarantee a largery correct downstairs spectrum. In addition, we need to ensure the presence of $\hat{n}_H$ Higgs doublet pairs and the absence of Higgs triplets. The relevant conditions are given in Eqs.~\eqref{downstairscond} and, for the case of line bundle models, they can be written as
\begin{equation}\label{downstairscondline}
\begin{aligned}
    n_{\tilde{T}}&=h^1_{W_3}(X,\Lambda^2 V^*)=\sum_{a<b}h^1_{W_3}(X,L_a^*\otimes L_b^*)\stackrel{!}{=}0\\
    n_{H^u}&=h^1_{W_2}(X,\Lambda^2 V^*)=\sum_{a<b}h^1_{W_2}(X,L_a^*\otimes L_b^*)\stackrel{!}{=}\hat{n}_H\; .
 \end{aligned} 
\end{equation}
In summary, imposing the upstairs conditions~\eqref{upstairscondline} together with the downstairs conditions~\eqref{downstairscondline} on consistent heterotic line bundle models leads to a low-energy theory with the correct MSSM spectrum. 

\subsubsection{Bundle metrics}\label{sec:CICYbundleMetric}
In order to introduce a HYM bundle metric $H$ on a line bundle sum $V=\bigoplus_{a=1}^5 L_a$ we can start with a HYM bundle metric $H_a$ on each $L_a$, with associated gauge field $A_a=\partial\ln(H)$ and field strength $F_a=\bar{\partial}\partial\ln(H)$. In this case, the HYM equation reads
\begin{equation}
g^{\al\bar{\be}}F_{a,\al\bar{\be}}=0
\end{equation}
and solutions exist provided the slope conditions~\eqref{slopezero} are satisfied. We will later solve these HYM equations for line bundles numerically. The HYM bundle metric $H$ on the line bundle sum $V$ is then given by 
\begin{equation}
H={\rm diag}(H_1,\ldots ,H_5)~,    
\end{equation}
with associated gauge field and field strength
$A={\rm diag}(A_1,\ldots ,A_5)$, $F={\rm diag}(F_1,\ldots ,F_5)$.
The HYM bundle metrics $H_a$ on the line bundles $L_a$ induce HYM bundle metrics on all the line bundles in $\wedge^2 V$ and $V\otimes V^*$.
For instance, the line bundles $L_a^*$ and $L_a\otimes L_b$ are equipped with the bundle metrics $H_a^{-1}$ and $H_aH_b$, respectively.

In order to solve the HYM equations numerically, we require explicit reference Hermitian bundle metrics on the relevant line bundles. For favourable CICY embeddings, such metrics can be obtained by restricting the natural Hermitian metrics on the ambient line bundles. More specifically, for a line bundle $L=\mathcal O_X(\mathbf k)$, obtained by restricting $\mathcal O_{\mathcal A}(k^1,\ldots,k^m)$ to $X$, we take the reference bundle metric
\begin{equation}\label{eq:referencebundlemetric}
    H^\rf=\left.\prod_{i=1}^m\kappa_i^{-k^i}\right|_X\;,
\end{equation}
where $\kappa_i$ is defined above in the discussion of the reference Fubini--Study metric. 
The reference metric transforms correctly between local trivialisations of the line bundle but does not, in general, satisfy the HYM equation with respect to the Ricci-flat CY metric. In Section~\ref{sec:bundlemetric}, we explain how to obtain the HYM bundle metric by deforming this reference metric using a neural network.

\subsubsection{Harmonic forms}

Following Tables~\ref{tab:SU5coh} and~\ref{tab:smcoh}, we consider an upstairs multiplet $R$ of $G_{\rm GUT}=SU(5)$ and a downstairs $G_{\rm SM}$ multiplet $r\subset R$. For line bundle models, the bundles associated with these multiplets decompose into line bundles which can be conveniently labelled by their $S(U(1)^5)$ charges. For a charge vector $q=(q_1,\ldots,q_5)$, we introduce the notation
\begin{equation}\label{Hq}
    L_q=\bigotimes_{a=1}^5L_a^{q_a}\;,\qquad H_q=\prod_{a=1}^5H_a^{q_a}\;,
\end{equation}
where $H_q$ is the HYM bundle metric on $L_q$, induced from the HYM bundle metrics $H_a$ on the constituent line bundles $L_a$, as discussed in the previous subsection. Recall that charge vectors differing by an integer multiple of $(1,1,1,1,1)$ are identified. The associated line bundles are isomorphic since $\bigotimes_{a=1}^5L_a\cong\mathcal O_X$, and their bundle metrics agree upon choosing the determinant bundle metric to satisfy $\prod_{a=1}^5H_a=1$ in a compatible trivialisation.

The downstairs harmonic $(0,1)$-forms associated with the matter multiplets are denoted by $\hat{\nu}_I^r$ and descend from upstairs harmonic forms $\nu_I^r$, where $I,J,\ldots$ are family indices. Each such form carries an $S(U(1)^5)$ charge, denoted by $q(r,I)$, and represents a cohomology class
\begin{equation}
    [\nu_I^r]\in H^1(X,L_{q(r,I)})\;.
\end{equation}
The downstairs forms are obtained by imposing the equivariance conditions associated with the Wilson line representation $W_r$, as discussed above. The harmonic forms $\nu_I^r$ are determined by solving Eqs.~\eqref{harm1} or~\eqref{harm2}, with the relevant line bundles $L_{q(r,I)}$ and their HYM bundle metrics $H_{q(r,I)}$.

As a starting point for the numerical calculation of harmonic forms, we require $\bar{\partial}$-closed representative forms in the corresponding line bundle cohomology classes. For line bundles on CICY manifolds, such representatives can often be constructed explicitly from harmonic forms on the ambient product of projective spaces, using the Koszul resolution of the restricted line bundle.
On an individual projective space $\mathbb P^n$, the cohomology groups $H^s(\mathbb P^n,\mathcal O(k))$ can be non-zero only for $s=0$ with $k\geq0$, or for $s=n$ with $k\leq-n-1$. In the former case, representative sections are given by homogeneous polynomials of degree $k$, while in the latter case explicit harmonic representative $(0,n)$-forms can be constructed using the natural Hermitian bundle metric on $\mathcal O(k)$. Taking exterior products of such forms gives representatives for the cohomology of line bundles on the ambient product of projective spaces.
Some of the representative forms on the CICY manifold are obtained directly by restricting these ambient forms to $X$, while others are constructed using the long exact cohomology sequences associated with the Koszul resolution. For further details of these constructions, see Ref.~\cite{Blesneag:2021wdf}. The resulting forms, denoted by $\nu_I^{r,\rf}$, represent the required cohomology classes on $X$ but are not, in general, harmonic with respect to the Ricci-flat CY metric and the HYM bundle metrics. They therefore provide suitable reference forms for the numerical procedure described in Section~\ref{sec:forms}.

\newpage 

\section{Yukawa couplings from neural networks}\label{sec:YukNN}

As explained above, the crucial geometric ingredients required to calculate physical Yukawa couplings are the Ricci-flat CY metric, the HYM bundle metrics and the harmonic bundle-valued $(0,1)$-forms. In general, none of these quantities are known analytically. In this section, we develop a framework for computing them numerically using machine learning methods. We begin by discussing neural networks on manifolds and the methods for point sampling and numerical integration required both for solving the relevant differential equations and for computing the resulting Yukawa couplings.

\subsection{Neural networks and Numerical Integration}
As a warm-up we review some basics of neural networks, how they can be used to solve differential equations, and Monte Carlo integration on manifolds.

\subsubsection{Neural networks and supervised learning}\label{sec:NNs}
We can think of a neural network as a parametrised family of functions $F_\theta:\mathbb{R}^{d_{\rm in}}\rightarrow\mathbb{R}^{d_{\rm out}}$, with parameters $\theta=(\theta_1,\ldots ,\theta_n)$. While this is quite general, in practice neural networks are usually constructed by function composition of relatively simple building blocks. One typical such building block $f_{W,b}:\mathbb{R}^d\rightarrow \mathbb{R}^{\tilde{d}}$, given by
\begin{equation}\label{nnaffine}
 f_{W,b}(x)=\sigma(\hat f_{W,b}(x)) = \sigma(Wx+b)\; ,
\end{equation}
combines an affine transformation with a non-linear activation function. Here, $W$ is a $\tilde{d}\times d$ matrix of so called weights, $b\in\mathbb{R}^{\tilde{d}}$ is the bias vector and  $\sigma:\mathbb{R}\rightarrow\mathbb{R}$ is the activation function which acts component-wise on its vector argument in Eq.~\eqref{nnaffine}. An example is the ReLU activation function defined by $\sigma(z)={\rm max}(0,z)$. When ReLU activations are used, one can think of a feedforward neural network as a piecewise linear approximation of the function of interest.
When using neural networks to solve differential equations, the differentiability of the activation function is particularly important. In this work, we primarily use smooth activation functions, since the differential equations under consideration involve second-order derivatives.

Fully connected feed-forward neural networks are constructed by composing functions of the form~\eqref{nnaffine}, so that
\begin{equation}\label{nncomp}
F_\theta=\hat f_{W_\delta,b_\delta}\circ f_{W_{\delta-1},b_{\delta-1}}\circ\cdots\circ f_{W_1,b_1}
\end{equation}
where the $W_i$ are $d_i\times d_{i-1}$ weight matrices, $b_i\in\mathbb{R}^{d_i}$ are the biases, $d_{\rm in}=d_0$, $d_{\rm out}=d_\delta$ and the parameters $\theta=(W_1,b_1,\ldots ,W_\delta,b_\delta)$ are given by the collection of all weights and biases. The number of compositions, $\delta$, in Eq.~\eqref{nncomp} is called the depth of the neural network and the typical dimension $d_i$ its width. Note that the activation function $\sigma$ is not included in the final layer.

Supervised learning of neural networks relies on a dataset $(x_i,y_i)_{i=1,\ldots ,N}$ of inputs (`features') $x_i$ and outputs (`labels') $y_i$, which is split into a training set and a validation set. The model is fit on the training set, and the validation set is used to evaluate how well it generalises to unseen data. In addition, we need a loss function $L:\mathbb{R}^n\rightarrow\mathbb{R}$ which measures how well the neural network approximates the data. A simple choice is the mean square loss
\begin{equation}\label{msl}
 L(\theta)=\sum_{i}(F_\theta(x_i)-y_i)^2
\end{equation}
where the sum runs over a batch sampled from the training data set. The parameters $\theta$ are then adjusted by a gradient descent, that is $\theta\mapsto\theta-\lambda\nabla_\theta L(\theta)$, where $\lambda\in\mathbb{R}$ is called the learning rate. The training process consists of repeated adjustments of this form, for different batches from the training data, and this method is referred to as stochastic gradient descent. During training, the generalisation is checked by evaluating the loss on the `unseen' data from the validation set. This continues until a loss minimum $\theta_*$ is found so that the associated function $F_{\theta_*}$ (hopefully) provides a good approximation of the data.

\subsubsection{Neural networks and differential equations}
How can neural networks be used to solve differential equations? Suppose we have a partial differential equation on $\mathbb{R}^d$ of the form
\begin{equation}\label{deq}
     D(f)(x)=0\;,\qquad B(f)(x)=0\; ,
\end{equation}
where $D$ is a differential operator, $B$ represent a set of boundary (or matching) conditions and $f:\mathbb{R}^d\rightarrow\mathbb{R}$. We can attempt to represent the prospective solution $f$ to this differential equation by a neural network $F_\theta:\mathbb{R}^d\rightarrow\mathbb{R}$, for example by a fully-connected neural network of the form~\eqref{nncomp}. To train such a neural network we can certainly generate a dataset of features $(x_i)_{i=1,\ldots ,N}$ but, since we do not know the solution to \eqref{deq}, labels are not available. Hence, a typical loss function for supervised learning, such as the mean square loss~\eqref{msl}, is not suitable. Instead, we can consider the loss
\begin{equation}
    L(\theta)=\sum_i\left[\alpha_1\,\left|D(F_\theta)(x_i)\right|^{n_1}+\alpha_2\,|B(F_\theta)(x_i)|^{n_2}\right]
\end{equation}
(where $\alpha_1,\alpha_2\in\mathbb{R}$ are weights, and $n_1,n_2$ are positive real numbers) which measures how well the neural network $F_\theta$ satisfies the differential equation and boundary conditions in Eq.~\eqref{deq}. Performing a stochastic gradient descent with this loss function then leads to a loss minimum $\theta_*$ and the associated function $F_{\theta_*}$ is (hopefully) a good approximate solution to the differential equation~\eqref{deq}. This methodology is known as PINNs (Physics Informed Neural Networks) in the machine learning literature~\cite{raissi2019physics}.

A variation of this method is possible if an analytic reference function $f^\rf$ which provides a crude approximate solution to Eq.~\eqref{deq} is known. In this case, it might be more efficient to search for a solution by deforming the reference function, that is by writing
\begin{equation}\label{fref}
  f=f^\rf+h\; ,
\end{equation}
and represent the deformation $h$, rather than the entire function $f$, by the neural network $F_\theta$. In this case, the relevant loss function is
\begin{equation}
    L(\theta)=\sum_i\left[\alpha_1\, \left(D\left(f^\rf+F_\theta\right)(x_i)\right)^2+\alpha_2\,\left(B\left(f^\rf+F_\theta\right)(x_i)\right)^2 \right]\; .
\end{equation}

From a functional-analytic perspective, the training procedure can be viewed as the minimisation of a discretised loss functional. For instance, in the absence of boundary conditions, the corresponding continuous functional can be written as
\begin{equation}
    I[f]=\int_X |D(f)|^p\,\dd V_g,
\end{equation}
where $\dd V_g$ is the volume form associated with a metric $g$ on $X$. The choice of point sampling measure and the corresponding integration weights therefore plays an important role in the training procedure, as we discuss in the next subsection.

Universal approximation theorems motivate the use of neural networks as flexible function approximators. For differential equations, however, one requires control over the relevant derivatives of the approximating functions, in addition to the functions themselves. Moreover, is important to note that $h$ is not necessarily small, and so this methodology does not equate to some perturbative analysis.

\subsubsection{Differential equations on manifolds}\label{sec:deqman}
So far we have discussed differential equations for functions whose domain is $\mathbb{R}^d$. What we would actually like to tackle are differential equations for functions (or sections) on a manifold $X$ and this gives rise to additional complications.

To discuss these, we introduce an atlas $(U_s,\varphi_s)$ of $X$, where $s$ labels the charts, $U_s\subset X$ are open subsets,  $\varphi_s:U_s\rightarrow V_s$ are the chart maps and $V_s\subset\mathbb{C}^3$ the parameter spaces. There are various ways of how this structure might be incorporated into a neural network set-up.
\begin{enumerate}
\item[(1)] The most obvious way to proceed is to create several neural networks, one for each chart of the atlas, and implement the correct patching of any quantity via contributions to the loss function. This links the various neural networks via the loss. The disadvantage of this approach is that it can require a very large number of neural networks which need to be trained simultaneously.
\item[(2)] In many cases of interest, there exists a covering space $P$ of $X$ such that the open sets $U_s$ can be viewed as sub-manifolds of $P$. Then, we can work with a single neural network $F_\theta$ with domain $P$ but we still need to ensure correct transitions between patches. Consider a point $x\in X$ with corresponding points $p_s\in U_s\subset P$ and assume $F_\theta$ represents a section of a bundle $U\rightarrow X$. Then, we require a contribution to the loss that ensures that $F_\theta(p_s)\simeq T_{s,t}(p_t)F_\theta(p_t)$ for all $s\neq t$, where $T_{s,t}$ are the transition functions of $U$. In particular, if $F_\theta$ represent a function then these conditions should be enforced with $T_{s,t}=1$.
\item[(3)] Finally, the covering space $P$ may have an equivalence relation $\sim$ and a sub-manifold $Q\subset P$ such that $X\cong Q/\sim$. As before, we can work with a single neural network $F_\theta$ with domain $P$. If we can define a network $F_\theta$ invariant under $\sim$ (that is, the values of $F_\theta$ only depend on the equivalence classes) the correct transitions to represent a function are built in: there is no need for an addition transition loss. We can also generalise this to sections of nontrivial bundles. Such neural network architectures are known as equivariant neural networks in the machine learning literature~\cite{cohen2016group,kondor2018generalization,weiler2023equivariant,Douglas:2020hpv}
\end{enumerate}
Our example CY manifolds are complete intersections in products of projective spaces, for which the required ingredients for methods (2) and (3) arise naturally from the construction. In this work, we rely on method (3), incorporating the correct transformation properties directly into the neural network architecture. We refer to such networks as globally defined neural networks.

\subsection{Point sampling and numerical integration}
\label{sec:sampling-integrating}

A fundamental requirement for the methods discussed above is the ability to sample points on the manifold according to a suitable measure. Such point samples are required both for training the neural networks to solve differential equations and for evaluating the integrals entering the physical Yukawa couplings. A direct discretisation of a CY threefold is difficult due to its high dimension and complicated topology. Instead, we use Monte Carlo methods, approximating integrals by sums over randomly sampled points. Ideally, one would sample directly from the Ricci-flat CY volume form, which is known explicitly from the Monge--Amp\`ere equation even in the absence of an explicit expression for the Ricci-flat metric. However, efficiently generating point samples according to this measure on a general CY threefold is a non-trivial computational problem.

Fortunately, the work of Shiffman and Zelditch~\cite{Shiffman_1999}, further developed in~\cite{Douglas:2006rr,Braun:2007sn}, and extended to toric varieties in~\cite{Larfors:2022nep}, provides a practical alternative. By sampling the zero loci of random sections of line bundles over the manifold, one can generate point distributions whose expectation values correspond to specific measures related to those bundles. We discuss this approach for multiple line bundles, which proves important for variance reduction in our examples. We also describe a potential problem with the sampling scheme and discuss conditions on the choice of line bundles required to avoid it.

\subsubsection{Sampling from random sections of line bundles}
\label{sec:point-sampling}

The approach of Shiffman and Zelditch begins with a smooth compact algebraic variety $X$ of complex dimension $n$ and a line bundle $L$ on $X$ which has enough sections to define a Kodaira embedding into projective space (that is, $L$ is very ample),
\begin{equation}
    i:X\longrightarrow\mathbb{P}\big(H^0(X,L)^*\big).
\end{equation}
Choosing $n$ independent random global sections of $L$, with coefficients sampled according to the Fubini--Study probability measure on the projectivised space of sections, one can consider the expected distribution of their simultaneous zero loci on $X$. The resulting distribution is proportional to the volume form associated with the pullback of the Fubini--Study metric under the embedding $i$.

As an initial example, let us take $X\subset\mathbb{P}^{n+1}$ to be a hypersurface and choose the line bundle $L=\mathcal{O}_X(1)$. Its sections can be taken to be linear polynomials and hence define hyperplanes in $\mathbb{P}^{n+1}$. The intersection of $n$ randomly chosen hyperplanes with $X$ consists of a finite set of points, whose expected distribution is proportional to the volume form of the Fubini--Study metric restricted to $X$.

Whilst this construction generalises straightforwardly to other line bundles and varieties, it is not necessarily the most effective choice. Indeed, if we select only a single line bundle and work on a product of projective spaces, we may either end up with high-degree equations which are difficult to solve numerically or encounter issues related to the degeneracy of the sampling measure, as discussed below. A natural extension of the method is to select multiple line bundles, as discussed in~\cite{Braun:2007sn}.

As in~\cite{Shiffman_1999}, we work in the Poincar\'e dual formulation, where the divisor associated with a section is represented by a current. The question of the distribution of zeros then becomes easier to address: we work with a single section and ask what the expectation value of its associated current is. Whilst the current associated with an individual divisor is not smooth, its expectation value is a smooth differential form.

Let $X$ be a smooth projective variety of complex dimension $n$ and let $L_1,\ldots,L_n$ be a collection of globally generated line bundles on $X$. Each line bundle defines a holomorphic map
\begin{equation}
    i_j:X\longrightarrow\mathbb{P}\big(H^0(X,L_j)^*\big),\qquad j=1,\ldots,n,
\end{equation}
where the projective spaces are endowed with Fubini--Study forms $\omega_j^{\rm FS}$, normalised to represent the corresponding hyperplane classes. Note that the maps $i_j$ need not be embeddings.

We choose a single random section $s_j$ from each space $H^0(X,L_j)$, independently according to the Fubini--Study probability measure on the projectivised space of sections. Each section $s_j$ defines a divisor $Z_{s_j}\subset X$ and hence an associated zero current $T_{s_j}$. For generic sections whose divisors have a non-empty intersection, their simultaneous intersection is of codimension $n$ in $X$. The corresponding intersection current is an $(n,n)$-current,
\begin{equation}
    T_{s_1,\ldots,s_n}=T_{s_1}\wedge\cdots\wedge T_{s_n}.
\end{equation}
The result of Shiffman and Zelditch for the expected zero current of each individual divisor is
\begin{equation}
    \mathbb{E}(T_{s_j})=i_j^*\omega_j^{\rm FS}.
\end{equation}
Moreover, since the sections $s_1,\ldots,s_n$ are chosen independently, taking the expectation value of the intersection current gives
\begin{equation}
    \mathbb{E}\big(T_{s_1}\wedge\cdots\wedge T_{s_n}\big)=\mathbb{E}(T_{s_1})\wedge\cdots\wedge\mathbb{E}(T_{s_n}).
\end{equation}
Substituting the expression for the expected zero current of each divisor, one arrives at the formula
\begin{equation}\label{eq:expected-intersection-current}
    \mathbb{E}(T_{s_1,\ldots,s_n})=i_1^*\omega_1^{\rm FS}\wedge\cdots\wedge i_n^*\omega_n^{\rm FS}.
\end{equation}
The generalisation to multiple line bundles is thus straightforward: one simply keeps track of the data corresponding to each line bundle separately. The total number of intersection points, counted with multiplicities, is given by the intersection number
\begin{equation}
    \mathcal{N}=\int_X c_1(L_1)\wedge\cdots\wedge c_1(L_n).
\end{equation}
Provided that $\mathcal{N}>0$, the sampling probability measure $\dd A$ is obtained by dividing the expected intersection current by $\mathcal{N}$.

For CICY threefolds embedded in an ambient space $\mathcal{A}=\prod_{f=1}^F\mathbb{P}^{n_f}$, we can take the three line bundles to be restrictions of ambient space line bundles,
\begin{equation}
    L_i=\mathcal{O}_X(m_{i1},\ldots,m_{iF}),\qquad i=1,2,3,
\end{equation}
with non-negative integers $m_{if}$. With an appropriate choice of measure on the spaces of ambient polynomial sections, the expected zero currents are simply given by $\mathbb{E}(T_{s_i})=\sum_f m_{if}J_f$, where $J_f$ denotes the restriction to $X$ of the normalised Fubini--Study form associated with the $f$-th ambient space factor. The resulting sampling measure is therefore
\begin{equation}\label{eq:sampling-measure}
    \dd A=\frac{1}{\mathcal{N}}\left(\sum_{f=1}^F m_{1f}J_f\right)\wedge\left(\sum_{f=1}^F m_{2f}J_f\right)\wedge\left(\sum_{f=1}^F m_{3f}J_f\right).
\end{equation}
This freedom in the choice of line bundles allows us to construct sampling measures which are computationally convenient and lead to smaller statistical errors in Monte Carlo integration.

\subsubsection{Constraints on the sampling procedure}
\label{sec:constraintscoverage}

The point sampling procedure outlined above must be performed subject to certain constraints to ensure well-behaved Monte Carlo integration. In particular, we would like the sampling measure to be non-degenerate everywhere on the manifold.

Consider again a CICY threefold $X$ defined by $K$ polynomial equations within an ambient space $\mathcal{A}=\prod_{f=1}^F\mathbb{P}^{n_f}$. We sample points using random sections $s_1,s_2,s_3$ drawn from line bundles characterised by multi-degrees $m_{if}$, as above. Let $S_i=\{f\mid m_{if}>0\}$ be the set of ambient space factors covered by the line bundle $L_i$. The total coverage set is then $S=S_1\cup S_2\cup S_3$.

If an ambient space factor $\mathbb{P}^{n_k}$ is absent from the total coverage set $S$, the sampling measure can become degenerate. To understand this, consider the projection from $X$ onto the product of the remaining ambient space factors. Since the sampling measure is constructed entirely from forms associated with these factors, it vanishes wherever the differential of the projection has a non-trivial kernel.

If $n_k>K$, this kernel is necessarily non-trivial everywhere on $X$, and hence the sampling measure vanishes identically. If $n_k\leq K$, the degeneracy locus is determined by a rank deficiency of the Jacobian of the defining equations with respect to the coordinates of the uncovered factor. When the expected determinantal codimension is attained, the corresponding locus has complex dimension $2+n_k-K$. Whether such a locus is non-empty depends, in general, on the configuration of the CICY.

Failure of coverage can therefore lead to a sampling measure which vanishes either identically or on a subvariety of $X$. In the latter case, the Monte Carlo importance weights $w=\dd V_g/\dd A$, used for integrating with respect to a target measure $\dd V_g$, become unbounded near this subvariety. Depending on the behaviour of the sampling measure and the integrand near the degeneracy locus, this can result in infinite variance for the numerical integration estimates. In practice, this effect is obscured by the finiteness of the point sample, although the distribution of weights typically exhibits a long tail.
Such a degeneracy is also undesirable when training neural networks to solve differential equations, since regions near the degeneracy locus are poorly represented in the training data.

Collective coverage of all ambient space factors is, however, not sufficient to ensure that the sampling measure is non-degenerate. To show this, consider a CY hypersurface in a product of four $\mathbb{P}^1$s, as in the tetra-quadric example studied in Section~\ref{sec:model1}. Since $J_f\wedge J_f=0$, the sampling measure in Eq.~\eqref{eq:sampling-measure} can be expanded as
\begin{equation}
    \dd A=\frac{1}{\mathcal{N}}\sum_{t=1}^4 p_t\,J_1\wedge\cdots\wedge\widehat{J_t}\wedge\cdots\wedge J_4,
\end{equation}
where the hat indicates omission and $p_t$ is the permanent of the $3\times 3$ minor $(m_{if})_{f\neq t}$. A sufficient condition for the sampling measure to be everywhere non-degenerate is that all four permanents are strictly positive. Equivalently, for every ambient space factor, the three line bundles must admit a system of distinct representatives among the remaining three factors.

As we will see below, this condition can be satisfied with a relatively simple choice of line bundles for the tetra-quadric. The resulting improvement in the sampling measure leads to a significant reduction in the variation of the Monte Carlo weights and hence in the statistical errors of the numerical integration.

\subsubsection{Monte Carlo integration}
\label{sec:montecarlointegration}

Equipped with a point sample distributed according to a suitable measure $\dd A$, we now turn to the details of integration over manifolds. As discussed above, we consider a single neural network $F_\theta$, with domain $P$, which represents a function or section on $X$. The training and validation sets consist of points $(x_i)_{i=1,\ldots,N}$, where $x_i\in X$, represented by points $p_i\in P$ on the covering space $P$. We also denote the different manifestations of a point $x_i$ in the various open sets by $p_{i,s}\in U_s\subset P$.

Integrals of functions $f$ on $X$ with respect to the sampling probability measure $\dd A$ can be estimated via Monte Carlo integration,
\begin{equation}
    \int_X f\,\dd A\simeq\frac{1}{|B|}\sum_{i\in B}f(x_i),
\end{equation}
where $B\subset\{1,\ldots,N\}$ labels a subset (or batch) of the data. To integrate with respect to a different measure, such as the volume form $\dd V_g$ induced by a metric $g$, we use importance sampling,
\begin{equation}
    \int_X f\,\dd V_g=\int_X f\frac{\dd V_g}{\dd A}\,\dd A\simeq\frac{1}{|B|}\sum_{i\in B}w_i f(x_i),\qquad w_i=\frac{\dd V_g(x_i)}{\dd A(x_i)},
\end{equation}
where the $w_i$ are referred to as the integration weights.
For the purpose of training neural networks, it is convenient to introduce normalised weights
\begin{equation}\label{eq:normalised-weights}
    \hat{w}_i=\frac{w_i}{\sum_{j\in B}w_j},
\end{equation}
such that
\begin{equation}
    \frac{\int_X f\,\dd V_g}{\int_X\dd V_g}\simeq\sum_{i\in B}\hat{w}_i f(x_i).
\end{equation}
In particular, we use the weights associated with the Ricci-flat CY volume form when evaluating the loss functions. This ensures that the resulting loss functions approximate continuous functionals defined with respect to the geometrically natural measure on $X$, rather than the auxiliary sampling measure $\dd A$.

In the context of CY manifolds defined as CICYs, reference metrics $g^{(\rm ref)}$ are obtained by restricting Fubini--Study type metrics from the ambient space $\mathcal{A}$ to $X$. The sampling measure $\dd A$ constructed above is related to, but in general not the same as, the measure $\dd V_{g^{(\rm ref)}}$ induced by the reference metric. For hypersurfaces in a single projective space, the two measures coincide up to normalisation when sampling with sections of $\mathcal{O}_X(1)$.

The statistical error on Monte Carlo integration typically scales as $\mathcal{O}(N^{-1/2})$. For a sample of $N$ independent points, the variance of the estimator $\hat{I}$ is given by
\begin{equation}
    \operatorname{Var}(\hat{I})=\frac{1}{N}\operatorname{Var}_{\dd A}(fw)=\frac{1}{N}\left(\int_X |f|^2w^2\,\dd A-\left|\int_X fw\,\dd A\right|^2\right).
\end{equation}
In practice, we estimate this variance using the sample variance,
\begin{equation}
    \widehat{\operatorname{Var}}(\hat{I})=\frac{1}{N(N-1)}\sum_{i=1}^N\left|f(x_i)w_i-\hat{I}\right|^2.
\end{equation}
Note that a single choice of random sections generally produces several intersection points, which need not be statistically independent. In this case, statistical errors can instead be estimated by grouping points according to the independent choices of random sections from which they arise.

When integrating top-degree differential forms $\tau$, as in the computation of holomorphic Yukawa couplings, the Monte Carlo estimator takes the form
\begin{equation}
    I=\int_X\tau\simeq\hat{I}=\frac{1}{N}\sum_{i=1}^N\frac{\tau(x_i)}{\dd A(x_i)}.
\end{equation}
In this case, we can encounter a numerical sign problem: when $\tau$ varies in sign or phase across the manifold, the integral may be small due to cancellations between large individual contributions, potentially leading to a large relative statistical error. For independent samples, the variance is estimated by
\begin{equation}
    \widehat{\operatorname{Var}}(\hat{I})=\frac{1}{N(N-1)}\sum_{i=1}^N\left|\frac{\tau(x_i)}{\dd A(x_i)}-\hat{I}\right|^2.
\end{equation}
It follows from the Cauchy--Schwarz inequality that
\begin{equation}
    \int_X\left|\frac{\tau}{\dd A}\right|^2\dd A\geq\left(\int_X|\tau|\right)^2,
\end{equation}
where we have used $\int_X\dd A=1$. The inequality is saturated when $\dd A\propto|\tau|$, which is therefore the optimal sampling measure in the sense of minimising the variance. Since sampling directly from this measure is generally not feasible, we aim to choose a sampling measure for which the ratio $|\tau|/\dd A$ is as uniform as possible across the manifold.

When integrating functions against a target measure $\dd V_g$ using weighted samples from $\dd A$, the effective sample size (ESS) provides a heuristic measure of sampling efficiency,
\begin{equation}
    N_{\rm ESS}=\frac{\left(\sum_{i=1}^N w_i\right)^2}{\sum_{i=1}^N w_i^2},\qquad w_i=\frac{\dd V_g(x_i)}{\dd A(x_i)}.
\end{equation}
For uniform weights, $N_{\rm ESS}=N$, whereas large variations in the weights reduce the effective sample size. Although the ESS does not account for correlations between sampled points or for the variation of the integrand itself, it provides a useful diagnostic for comparing different sampling schemes.

Whilst it is plausible that the $\mathcal{O}(10^6)$ points used in this paper are not strictly in the asymptotic regime, for the functions under consideration we observe good convergence of the integrals. Significantly lower statistical errors were obtained using the multiple-line-bundle sampling procedure described above, at almost no additional computational cost. We discuss this improvement explicitly for the tetra-quadric manifold in Section~\ref{sec:model1}.

We are now ready to apply the neural network methods discussed above to the computation of the geometric quantities entering the physical Yukawa couplings, namely the Ricci-flat CY metric, the HYM bundle metrics and the harmonic bundle-valued forms.

\subsection{Globally defined neural networks}
\label{sec:globalnns}

As discussed in Section~\ref{sec:deqman}, we would like to incorporate the transformation properties of functions and sections on manifolds directly into the neural network architecture, rather than enforcing them through additional contributions to the loss function. This idea, with various degrees of generality, has appeared in the literature in the form of bihomogeneous neural networks, projective neural networks and spectral networks~\cite{Douglas:2020hpv,Douglas:2021zdn,Constantin:2024yxh,Butbaia:2024tje,Jejjala:2020wcc}. At the core of these approaches is the construction of neural networks from quantities which transform appropriately under changes of coordinates and local trivialisations. We first describe the general construction and subsequently specialise to the case of CICY manifolds and line bundles thereon.

\subsubsection{Learning functions on manifolds}
\label{sec:learningfunctions}

Consider a standard neural network $G_\theta:\mathbb{R}^k\rightarrow\mathbb{R}$ and a set of smooth, globally defined real-valued functions $\{r^1,\ldots,r^k\}$ on a manifold $X$. We can define a function $F_\theta:X\rightarrow\mathbb{R}$ by composition,
\begin{equation}\label{eq:globalNN}
    F_\theta(x)=G_\theta(r^1(x),\ldots,r^k(x)).
\end{equation}
Since the functions $r^a$ are globally defined on $X$, the function $F_\theta$ is automatically well-defined and requires no explicit patching or transition loss terms.

The effectiveness of this approach hinges on the choice of functions $\{r^a\}$. Ideally, these functions provide an embedding of the manifold into a real vector space,
\begin{equation}
    r:X\longrightarrow\mathbb{R}^k,\qquad x\longmapsto(r^1(x),\ldots,r^k(x)).
\end{equation}
The Whitney embedding theorem guarantees the existence of such an embedding for any smooth compact manifold, although explicitly constructing a suitable set of functions $r^a$ may be difficult. Given such an embedding, the problem of approximating a function on $X$ reduces to that of approximating a function on the embedded image $r(X)\subset\mathbb{R}^k$, for which the usual neural network approximation methods can be employed.

In practice, we consider method (3) from Section~\ref{sec:deqman}, where the manifold $X$ is realised as a quotient $Q/\sim$ of a space $Q$ under an equivalence relation $\sim$. We then choose functions $r^a$ such that
\begin{equation}
    r^a(p)=r^a(p')\qquad\text{whenever}\qquad p\sim p'.
\end{equation}
These functions descend to globally defined functions on $X$. Provided that sufficiently many such functions are chosen to define an embedding, they can be used to construct neural network representations of arbitrary functions on $X$. In this way, the neural network architecture consists of an initial, geometrically determined layer implementing the map $r$, followed by a standard neural network $G_\theta$ with trainable parameters.

\subsubsection{Projective neural networks}
\label{sec:cicynns}

For CICY manifolds, the construction outlined above is particularly straightforward. Recall that a CICY manifold is defined as the common zero locus of a set of homogeneous polynomials in a product of projective spaces $\mathcal{A}=\mathbb{P}^{n_1}\times\cdots\times\mathbb{P}^{n_F}$. The equivalence relation $\sim$ is therefore given by the independent rescalings of the homogeneous coordinates in each projective space factor.

Let us first consider a single projective space $\mathbb{P}^N$ with homogeneous coordinates $z_i$, where $i=0,\ldots,N$. We require the neural network to be invariant under projective rescaling,
\begin{equation}
    F_\theta(\lambda z_0,\ldots,\lambda z_N)=F_\theta(z_0,\ldots,z_N),\qquad \lambda\in\mathbb{C}^*.
\end{equation}
We achieve this by defining globally defined functions from the real and imaginary parts of the quantities
\begin{equation}\label{eq:projective-invariants}
    f_{i\bar{\jmath}}=\frac{z_i\bar{z}_{\bar{\jmath}}}{\kappa},\qquad \kappa=\sum_{i=0}^N|z_i|^2.
\end{equation}
These quantities are manifestly invariant under projective rescaling and are everywhere regular on $\mathbb{P}^N$. Since the matrix $(f_{i\bar{\jmath}})$ is Hermitian, it can be described by $(N+1)^2$ real components, which we collectively denote by $r^a$, where $a=1,\ldots,(N+1)^2$. The map defined by these functions is an embedding of $\mathbb{P}^N$ into $\mathbb{R}^{(N+1)^2}$.

Taking $\mathbb{P}^1$ as an example, the corresponding initial layer of the neural network takes the form
\begin{equation}
    \begin{pmatrix}\operatorname{Re}(z_0)\\ \operatorname{Im}(z_0)\\ \operatorname{Re}(z_1)\\ \operatorname{Im}(z_1)\end{pmatrix}\longmapsto\begin{pmatrix}\operatorname{Re}(z_0\bar{z}_1/\kappa)\\ \operatorname{Im}(z_0\bar{z}_1/\kappa)\\ |z_0|^2/\kappa\\ |z_1|^2/\kappa\end{pmatrix}.
\end{equation}
We then feed the output of this layer into a standard neural network, for example a fully connected feed-forward neural network of the type discussed in Section~\ref{sec:NNs}. Since the initial layer is invariant under projective rescaling, all subsequent layers inherit this property.

For a product of projective spaces $\mathcal{A}=\mathbb{P}^{n_1}\times\cdots\times\mathbb{P}^{n_F}$, we apply an invariant layer of this form independently to each factor, with $\kappa_f=\sum_{i=0}^{n_f}|z_{f,i}|^2$ for the $f$-th factor. Denoting the corresponding vectors of invariant quantities by $r_f$, we have various options for combining them. We can either concatenate the vectors or take their tensor product,
\begin{equation}\label{eq:projective-product-embedding}
    r_{\rm tot}=(r_1,\ldots,r_F)\qquad\text{or}\qquad r_{\rm tot}=r_1\otimes\cdots\otimes r_F.
\end{equation}
Both constructions define embeddings of the ambient space into real vector spaces, of dimensions 
\begin{equation}
\sum_{f=1}^F(n_f+1)^2~~\text{ and }~~\prod_{f=1}^F(n_f+1)^2~,
\end{equation}respectively. The drawback of the latter is that the dimensionality of the embedding space can quickly become very large. In practice, it is not a priori clear which of these constructions is preferable for a given computational budget. Restricting either embedding to the CICY manifold $X\subset\mathcal{A}$ provides the required globally defined functions on $X$.

The construction in Eq.~\eqref{eq:projective-invariants} can be generalised to other globally generated line bundles. Note that the coordinates $z_i$ in this equation form a basis of global sections of the line bundle $\mathcal{O}_{\mathbb{P}^N}(1)$. More generally, let $\{P_0,\ldots,P_M\}$ be a basis of global sections of a globally generated line bundle $L$. The corresponding invariant quantities are given by
\begin{equation}\label{eq:general-projective-invariants}
    f_{i\bar{\jmath}}=\frac{P_i\overline{P_j}}{\sum_{m=0}^M|P_m|^2}.
\end{equation}
Since the numerator and denominator transform identically under changes of local trivialisation, these expressions define globally defined functions. Moreover, if $L$ is very ample, the associated functions define an embedding. From this perspective, the tensor product construction in Eq.~\eqref{eq:projective-product-embedding} corresponds to using a basis of sections of the line bundle $\mathcal{O}_{\mathcal{A}}(1,\ldots,1)$.

This construction also extends naturally to toric varieties, which provide another important class of ambient spaces for CY manifolds. In the homogeneous coordinate description of a toric variety, sections of a given line bundle transform with the same character under the group action defining the quotient. Consequently, the ratios in Eq.~\eqref{eq:general-projective-invariants} are invariant under this action and can again be used to construct globally defined neural networks.

Following~\cite{Douglas:2020hpv}, we use neural networks with quadratic activation functions and a logarithmic output layer. We also introduce a final affine layer after the logarithmic layer to allow the network to adjust the overall scale and additive constant of the function. More explicitly, let $N(r;\theta')$ denote a network of the form
\begin{equation}\label{eq:neuralnetphi}
    N(r;\theta')=(A^{(D+1)}\circ\log\circ A^{(D)}\circ\sigma_{\rm act}\circ A^{(D-1)}\circ\cdots\circ\sigma_{\rm act}\circ A^{(1)})(r),
\end{equation}
where $r$ denotes the output of the invariant input layer, the $A^{(i)}$ are affine transformations, $\sigma_{\rm act}(u)=u^2$ is the component-wise quadratic activation function and $\theta'$ collectively denotes the parameters of the affine transformations.

We also consider an architecture combining two such networks in parallel, with independently trainable parameters $\theta_+$ and $\theta_-$, according to
\begin{equation}
    F_\theta(r)=N(r;\theta_+)-N(r;\theta_-),\qquad \theta=(\theta_+,\theta_-).
\end{equation}
The network parameters are initialised such that the arguments of the logarithms are positive. Empirically, this initialisation is sufficient to prevent the logarithms from becoming singular during the training of the networks considered here. If several output functions are required, for example when representing complex-valued functions, the output layers can be widened accordingly. 

\subsubsection{Learning sections of non-trivial bundles}
\label{sec:bundlenns}

The framework described above naturally extends to learning sections of non-trivial vector bundles. Unlike scalar functions, such sections must transform appropriately between different local trivialisations. We can incorporate this transformation property directly into the network architecture by choosing a set of smooth, not necessarily holomorphic, globally generating sections $\{s_a\}_{a=1,\ldots,M}$ of a vector bundle $\mathcal{V}\rightarrow X$. A general section $\sigma$ can then be written as
\begin{equation}\label{eq:sectionNN}
    \sigma(x)=\sum_{a=1}^M f_a(x)s_a(x),
\end{equation}
where the $f_a$ are globally defined functions represented by the outputs of a projectively invariant neural network. Since the $s_a$ transform as sections of $\mathcal{V}$, the resulting network automatically satisfies the required transition properties, without the need for an additional transition loss.

For concreteness, consider the line bundle $\mathcal{O}_{\mathbb{P}^1}(k)$ over $\mathbb{P}^1$, with homogeneous coordinates $(z_0,z_1)$. A section must transform as $\sigma(\lambda z_0,\lambda z_1)=\lambda^k\sigma(z_0,z_1)$. For $k\geq 0$, we can take the degree-$k$ monomials in $(z_0,z_1)$ as generating sections. For $k<0$, we instead use the smooth sections
\begin{equation}
    \{s_a\}=\left\{\frac{\bar z_0^{\,a}\bar z_1^{\,|k|-a}}{\kappa^{|k|}}:a=0,\ldots,|k|\right\},\qquad \kappa=|z_0|^2+|z_1|^2.
\end{equation}
These sections have the correct transformation properties and globally generate the corresponding smooth line bundle. The generalisation to line bundles $\mathcal{O}_X(k_1,\ldots,k_F)$ on CICY manifolds embedded in products of projective spaces follows by taking products of the generating sections from the individual factors.

The resulting architecture combines a projectively invariant input layer, a neural network producing the functions $f_a$, and a final contraction with the generating sections $s_a$. We will use this construction in Section~\ref{sec:forms} to represent the bundle-valued sections required for computing harmonic $(0,1)$-forms.

\subsection{Metrics and harmonic forms from neural networks}
\label{sec:metricsformsNN}

We are now ready to apply the machine learning methods discussed above to the problem of computing the quantities which enter the physical Yukawa couplings, that is, the Ricci-flat CY metric, HYM bundle metrics and harmonic bundle-valued forms. We use the globally defined neural network architectures introduced in Section~\ref{sec:globalnns}, together with the point sampling and numerical integration methods described in Section~\ref{sec:sampling-integrating}. We begin with the Ricci-flat CY metric.

\subsubsection{Ricci-flat metric from neural networks}
\label{sec:metric}

To learn the Ricci-flat CY metric we start with a reference metric, following, schematically, Eq.~\eqref{fref}. This approach has been computationally realised in the {\sf CYmetric} package~\cite{Larfors:2021pbb,Larfors:2022nep}. Suppose we have a K\"ahler reference metric $g^\rf$, with associated K\"ahler form $J^\rf$ on $X$. Yau's theorem tells us there exists a unique Ricci-flat metric $g$ with K\"ahler form $J$ in the same K\"ahler class, that is, with $[J]=[J^\rf]$. The Ricci-flat and reference quantities can be related by
\begin{equation}\label{Jref}
    J=J^\rf+dd^c\phi\;,\qquad g_{\alpha\bar{\beta}}=g_{\alpha\bar{\beta}}^\rf+\partial_\alpha\bar{\partial}_{\bar{\beta}}\phi\;,
\end{equation}
where $d^c=\frac{i}{2}(\bar{\partial}-\partial)$ and $\phi:X\rightarrow\mathbb{R}$ is a globally defined real function on $X$, unique up to an irrelevant additive constant. This function is determined by the Monge--Amp\`ere equation~\eqref{MAeq} which, with Eq.~\eqref{Jref} inserted and written in terms of local complex coordinates $z^\alpha$, turns into
\begin{equation}\label{MA2}
    {\rm det}(g_{\alpha\bar{\beta}})={\rm det}\left(g^\rf_{\alpha\bar{\beta}}+\partial_\alpha\bar{\partial}_{\bar{\beta}}\phi\right)=\frac{\kappa}{6}\frac{\Omega\wedge\bar{\Omega}}{d^3z\wedge d^3\bar{z}}\;.
\end{equation}
Note that this equation also implies that the volume form induced by the Ricci-flat metric $g$ is known explicitly (as $\Omega$ and $\kappa$ are known), even though the Ricci-flat metric itself is not.

The idea is now to consider Eq.~\eqref{MA2} as an equation for $\phi$ and attempt to solve this equation with machine learning methods. There are several advantages to this approach compared to one where the entire metric $g$ is represented by a neural network. First, a suitable choice of reference metric $g^\rf$ might, in some sense, be already `close' to the desired Ricci-flat metric $g$ so that training becomes more efficient. Also, the presence of a non-singular reference metric, together with sufficiently small deformations, helps maintain the regularity of the metric during the training process. Clearly, singular metrics can lead to numerical problems. Positivity of the metric is not, however, guaranteed by the ansatz and must be checked numerically.

Since the neural network for $\phi$ represents a globally defined function, the present approach has two further advantages. First, the structure of Eq.~\eqref{Jref} ensures that $J$ automatically remains a real, closed $(1,1)$-form throughout the training process. Provided that the metric remains positive definite, it is therefore K\"ahler. Second, Eq.~\eqref{Jref} ensures that the cohomology class of $J$ is the same as that of the reference K\"ahler form $J^\rf$. This means we can start with a certain K\"ahler class for the reference metric and this will remain unchanged during the training process -- we are able to compute the Ricci-flat metric for a given K\"ahler class. If the neural network represented the entire metric there would be no control over how the K\"ahler class evolves during training, unless additional constraints were imposed via the loss function.

In practice, we use method (3) from Section~\ref{sec:deqman} and introduce a single neural network $F_\theta$, whose domain is the covering space $P$ of $X$ and which represents the function $\phi$. Using the globally defined neural network architecture introduced in Section~\ref{sec:globalnns}, the correct transformation properties are built into the network and there is no need for a transition loss. The loss function for the training process is given by
\begin{equation}\label{phiLoss}
    \mathscr{L}(\theta)=\mathscr{L}_{\rm MA}(\theta)=\sum_{i\in B}\hat{w}_i\left|1-\frac{1}{i\kappa}\frac{J_\theta(p_i)\wedge J_\theta(p_i)\wedge J_\theta(p_i)}{\Omega(p_i)\wedge\overline{\Omega}(p_i)}\right|^p\;,
\end{equation}
where $J_\theta(p)=J^\rf(p)+dd^c F_\theta(p)$, $B\subset\{1,\ldots,N\}$ labels a batch and $\hat{w}_i$ are the normalised CY importance weights introduced in Section~\ref{sec:montecarlointegration}. The Monge--Amp\`ere loss $\mathscr{L}_{\rm MA}$ is designed to enforce Eq.~\eqref{MA2}, while the importance weights ensure that the loss approximates an integral with respect to the Ricci-flat CY volume form. We typically use $p=1$, which was observed to lead to good performance for our purposes.

For the trained neural network we require suitable measures of how well the Monge--Amp\`ere equation~\eqref{MA2} is solved. For $p=1$, the loss itself measures the mean absolute relative deviation from the Monge--Amp\`ere equation and should be much smaller than unity for a good approximate solution. To assess the improvement over the reference metric, we introduce the quantity
\begin{equation}\label{eq:MMA}
    M_{\rm MA}=\frac{\mathscr{L}_{\rm MA}(\theta_*)}{\mathscr{L}_{\rm MA}^\rf}\;,
\end{equation}
where $\theta_*$ denotes the parameter values at the end of training, $\mathscr{L}_{\rm MA}(\theta_*)$ is the Monge--Amp\`ere loss~\eqref{phiLoss} evaluated over the validation set $V$ and, in order to normalise, we divide by
\begin{equation}
    \mathscr{L}_{\rm MA}^\rf=\sum_{i\in V}\hat{w}_i\left|1-\frac{1}{i\kappa}\frac{J^\rf(p_i)\wedge J^\rf(p_i)\wedge J^\rf(p_i)}{\Omega(p_i)\wedge\overline{\Omega}(p_i)}\right|^p\;,
\end{equation}
the Monge--Amp\`ere loss of the reference metric, evaluated over the same validation set, with the same normalised importance weights and the same value of $p$.

\subsubsection{Hermitian bundle metrics from neural networks}
\label{sec:bundlemetric}

The discussion for the bundle metric is analogous to the one we have just carried out for the Ricci-flat metric. We focus on line bundles over CY manifolds, which are sufficient for the line bundle models considered in this paper. Bundles with non-Abelian structure groups can be treated following the same basic steps but are technically more involved.

Consider a line bundle $L\rightarrow X$ over a CY threefold $X$. For the purpose of applying this to line bundle models, $L$ has to be identified with one of the line bundles which appear in Table~\ref{tab:quarks}. Of course, a given Yukawa coupling involves multiple fields, associated to the cohomology of different line bundles, and we need to apply the present discussion to all of these. The details depend on the model under consideration and we will discuss this explicitly in Section~\ref{sec:model1}, when we consider our example calculation.

On the line bundle $L\rightarrow X$ we introduce a reference Hermitian bundle metric $H^\rf$ with associated gauge field $A^\rf=\partial\ln H^\rf$ and field strength $F^\rf=\bar{\partial}\partial\ln H^\rf$. The construction of such reference metrics for CICYs was discussed in Section~\ref{sec:CICYbundleMetric} and will be carried out explicitly for our example in Section~\ref{sec:model1}. Any other Hermitian bundle metric $H$ on $L$, with associated gauge field $A$ and field strength $F$, can be written as
\begin{equation}\label{HHref}
    H=e^\beta H^\rf\;,\qquad A=A^\rf+\partial\beta\;,\qquad F=F^\rf+\bar{\partial}\partial\beta\;,
\end{equation}
where $\beta$ is a globally defined real function on $X$. Note that, unlike the ansatz for the Ricci-flat metric, the present ansatz automatically preserves the positivity of the metric. Furthermore, the first two HYM conditions, which require the field strength to be of type $(1,1)$, are automatically satisfied.
For the slope-zero line bundles of interest, the remaining HYM equation is $g^{\alpha\bar{\beta}}F_{\alpha\bar{\beta}}=0$, which translates into the Poisson equation
\begin{equation}\label{betaeq}
    \Delta_g\beta=\rho_H\;,\qquad \rho_H:=-g^{\alpha\bar{\beta}}\partial_\alpha\bar{\partial}_{\bar{\beta}}\ln H^\rf\;,
\end{equation}
for $\beta$, where $\Delta_g=g^{\alpha\bar{\beta}}\partial_\alpha\bar{\partial}_{\bar{\beta}}$ is the complex scalar Laplacian with respect to the Ricci-flat metric $g$.

In analogy with the metric discussion, the idea is to solve Eq.~\eqref{betaeq} for $\beta$ using machine learning methods and then obtain the HYM bundle metric by inserting the result into Eq.~\eqref{HHref}. Note that in order to do this we require the Ricci-flat metric $g$, both to compute the Laplacian $\Delta_g$ and the source $\rho_H$, so we assume that $g$ has already been obtained numerically, as described in the previous subsection.

Just as for the metric, the function $\beta$ is represented by a single neural network $F_\theta$ on the covering space $P$ of $X$. We use the same globally defined neural network architecture as for the Ricci-flat metric, which automatically enforces the correct transformation properties, rendering the transition loss unnecessary. Training is performed with the loss function
\begin{equation}\label{eqBetaLoss}
    \mathscr{L}(\theta)=\mathscr{L}_{\rm HYM}(\theta)=\sum_{i\in B}\hat{w}_i\left|\Delta_g F_\theta(p_i)-\rho_H(x_i)\right|^p\;.
\end{equation}
The HYM loss $\mathscr{L}_{\rm HYM}$ enforces the HYM equation~\eqref{betaeq}. As before, the normalised importance weights $\hat{w}_i$ ensure that the loss approximates an integral with respect to the Ricci-flat CY volume form, rather than the auxiliary sampling measure. We again use $p=1$.

To measure the quality of the trained network with final parameters $\theta_*$ we introduce the quantity
\begin{equation}\label{Mbeta}
    M_{\rm HYM}=\frac{\mathscr{L}_{\rm HYM}(\theta_*)}{\mathscr{L}_{\rm HYM}^\rf}\;,
\end{equation}
which measures how well Eq.~\eqref{betaeq} is satisfied relative to the reference bundle metric. The numerator is the HYM loss~\eqref{eqBetaLoss} evaluated over the validation set $V$ and, in order to normalise, we divide by
\begin{equation}
    \mathscr{L}_{\rm HYM}^\rf=\sum_{i\in V}\hat{w}_i|\rho_H(x_i)|^p\;,
\end{equation}
the HYM loss of the reference bundle metric, corresponding to $\beta=0$, evaluated over the same validation set, with the same normalised importance weights and the same value of $p$.

The solution of Eq.~\eqref{betaeq} is unique up to an additive constant, which corresponds to an overall rescaling of the bundle metric $H$. This ambiguity does not affect the associated HYM connection and can be fixed by imposing a normalisation condition on $\beta$.

\subsubsection{Harmonic forms from neural networks}
\label{sec:forms}

To find bundle-valued harmonic forms, we focus on line bundle models and start with a line bundle $L\rightarrow X$ over a CY manifold $X$. We assume the Ricci-flat CY metric $g$ and the HYM bundle metric $H$ on $L$ have already been computed, as described in Sections~\ref{sec:metric} and~\ref{sec:bundlemetric}. We would like to compute $L$-valued harmonic $(0,1)$-forms $\nu$ with cohomology class $[\nu]\in H^1(X,L)$. As we have seen, these harmonic forms represent the low-energy matter fields and are a key ingredient in computing physical Yukawa couplings. For a specific model and type of Yukawa coupling we will need to consider several line bundles and their harmonic forms, as indicated in Table~\ref{tab:quarks}. This will be carried out in detail for the example model in Section~\ref{sec:model1}. Here, we proceed with a general line bundle $L$.

As a first step we need to specify which matter field we are interested in and this is done by choosing a cohomology class in $H^1(X,L)$. Next, we construct a reference $L$-valued $(0,1)$-form $\nu^\rf$ which is closed, that is, $\bar{\partial}_L\nu^\rf=0$, and which represents the given cohomology class. In Section~\ref{sec:model1}, we will describe how to construct such reference forms for CICYs, but for now we assume this can be done. The reference form and the unique harmonic form $\nu$ in the same cohomology class are related by
\begin{equation}\label{nudef}
    \nu=\nu^\rf+\bar{\partial}_L\sigma\;,
\end{equation}
where $\sigma$ is a section of $L$. In analogy with the approach for space and bundle metrics outlined above, we want to represent $\sigma$ by a neural network. This is somewhat easier than representing $\nu$ directly by a neural network, as $\sigma$ is merely a section rather than a one-form. Moreover, since $\bar{\partial}_L^2=0$, the construction guarantees that $\nu$ remains closed and represents the desired cohomology class, provided that $\sigma$ is indeed a globally defined section of $L$.
By inserting Eq.~\eqref{nudef} into the harmonic equation~\eqref{harm1}, or equivalently imposing $\bar{\partial}_L^\dagger\nu=0$, we find the Poisson equation
\begin{equation}\label{sigmaeq}
    \Delta_L\sigma=\rho_\nu\;,\qquad \rho_\nu:=-\bar{\partial}_L^\dagger\nu^\rf=H^{-1}g^{\alpha\bar{\beta}}\partial_\alpha\left(H\nu_{\bar{\beta}}^\rf\right)\;,
\end{equation}
which determines $\sigma$. Here, $\Delta_L=\bar{\partial}_L^\dagger\bar{\partial}_L$ is the non-negative Dolbeault Laplacian acting on sections of $L$, and the coordinate expression for $\rho_\nu$ is given in a local holomorphic trivialisation. Note that the source $\rho_\nu$ depends on the Ricci-flat metric $g$ as well as on the HYM bundle metric $H$, both of which have to be first determined numerically, as described in Sections~\ref{sec:metric} and~\ref{sec:bundlemetric}. Moreover, $\rho_\nu$ is itself a section of $L$, so its magnitude must be measured using the Hermitian bundle metric.

As mentioned, we represent $\sigma$ by a single neural network $F_\theta$, defined on the covering space $P$ of $X$. We use the bundle-valued neural network architecture introduced in Section~\ref{sec:bundlenns}, which automatically ensures that $F_\theta$ transforms correctly as a section of $L$, rendering the transition loss unnecessary.

Training is performed with the loss function
\begin{equation}\label{eqSigmaLoss}
    \mathscr{L}(\theta)=\mathscr{L}_\Delta(\theta)=\sum_{i\in B}\hat{w}_i\left|\Delta_LF_\theta(p_i)-\rho_\nu(x_i)\right|_H^p\;,
\end{equation}
where the residual is evaluated in a common local trivialisation and $|\cdot|_H$ denotes the pointwise norm induced by the Hermitian bundle metric, that is,
\begin{equation}
    |s|_H^p=\left(H|s|^2\right)^{p/2}\;,
\end{equation}
for a section $s$ of $L$, expressed locally in a holomorphic frame. The harmonic loss $\mathscr{L}_\Delta$ enforces Eq.~\eqref{sigmaeq}. As before, the normalised importance weights $\hat{w}_i$ ensure that the loss approximates an integral with respect to the Ricci-flat CY volume form. The Hermitian bundle metric $H$, in turn, ensures that the norm of the residual is invariant under changes of local trivialisation, so that the integrand is a globally defined scalar function on $X$. We again use $p=1$.

To assess the quality of the trained neural network with final parameters $\theta_*$ we introduce the quantity
\begin{equation}\label{Mnu}
    M_\Delta=\frac{\mathscr{L}_\Delta(\theta_*)}{\mathscr{L}_\Delta^\rf}\;,
\end{equation}
which measures how well Eq.~\eqref{sigmaeq} is satisfied relative to the reference form. The numerator is evaluated from Eq.~\eqref{eqSigmaLoss} with the sum running over the validation set $V$ and we have defined
\begin{equation}
    \mathscr{L}_\Delta^\rf=\sum_{i\in V}\hat{w}_i|\rho_\nu(x_i)|_H^p\;,
\end{equation}
the harmonic loss of the reference form, corresponding to $\sigma=0$, evaluated over the same validation set, with the same normalised importance weights and the same value of $p$.

Once the correction section $\sigma$ has been determined, we obtain the numerical approximation to the harmonic form by inserting it into Eq.~\eqref{nudef}. This completes the sequence of computations required to determine the geometric quantities entering the physical Yukawa couplings.

\subsubsection{Convexity of the loss functionals and uniqueness of solutions}
\label{sec:loss-convexity}

The loss functions introduced for the HYM bundle metrics and harmonic forms have useful mathematical properties when viewed as continuous functionals. We focus on the harmonic-form problem, although analogous considerations apply to the Poisson equation~\eqref{betaeq} for the HYM bundle metric.

The loss function~\eqref{eqSigmaLoss} is a Monte Carlo approximation of the continuous functional
\begin{equation}\label{eq:LossFunctionalContinuous}
    I[\sigma]=\frac{1}{\mathcal{V}}\int_X|\Delta_L\sigma-\rho_\nu|_H^p\,\dd V_g\;,
\end{equation}
where $\mathcal{V}=\int_X\dd V_g$ is the CY volume. For $p\geq1$, this functional is convex: the operator $\Delta_L$ is linear, the map $u\mapsto|u|_H^p$ is convex and integration preserves convexity.

The kernel of the Dolbeault Laplacian acting on sections of $L$ is precisely the space of holomorphic sections, that is, $\ker\Delta_L=H^0(X,L)$. Since the source $\rho_\nu=-\bar{\partial}_L^\dagger\nu^\rf$ is orthogonal to this kernel, the Fredholm alternative guarantees the existence of a solution to Eq.~\eqref{sigmaeq}. Consequently, the global minima of the functional~\eqref{eq:LossFunctionalContinuous} are precisely the solutions of the Poisson equation and satisfy $I[\sigma]=0$.

If $\sigma_p$ is a particular solution, the general solution is given by
\begin{equation}
    \sigma=\sigma_p+\zeta\;,\qquad \zeta\in H^0(X,L)\;.
\end{equation}
Hence, for $H^0(X,L)=\{0\}$, the solution is unique. Otherwise, it is unique up to the addition of a holomorphic section. Since $\bar{\partial}_L\zeta=0$, this ambiguity does not affect the harmonic form obtained from Eq.~\eqref{nudef}, which is therefore unique in either case.

The same considerations apply to the Poisson equation~\eqref{betaeq} for the HYM bundle metric. For a slope-zero line bundle, the source $\rho_H$ has vanishing integral, and hence the equation admits a solution. Since the kernel of the scalar Laplacian on a connected compact manifold consists of constant functions, the solution is unique up to an additive constant.
Note that convexity of these functionals in function space does not imply convexity of the corresponding loss functions in the space of neural network parameters. Nevertheless, these properties establish the existence and characterise the global minima of the underlying continuous optimisation problems.

The situation is somewhat different for the Ricci-flat metric. Although the ansatz~\eqref{Jref} is analogous to the bundle metric ansatz~\eqref{HHref}, the Monge--Amp\`ere equation is non-linear in the correction function $\phi$, whereas the HYM equation for a line bundle, with the CY metric held fixed, is linear in $\beta$. Hence, the above convexity argument does not directly apply to the Monge--Amp\`ere loss functional. Nevertheless, Yau's theorem guarantees the existence and uniqueness of the Ricci-flat K\"ahler metric in the specified K\"ahler class, with $\phi$ determined up to an additive constant. Furthermore, the connection between the two problems is apparent at the linearised level, since the variation of the logarithm of the metric determinant with respect to a deformation $\delta\phi$ is given by
$\delta\ln\det(g_{\alpha\bar{\beta}})=g^{\alpha\bar{\beta}}\partial_\alpha\bar{\partial}_{\bar{\beta}}\delta\phi=\Delta_g\delta\phi$.s
Thus, the linearisation of the Monge--Amp\`ere equation also leads to a Poisson equation, albeit with a Laplacian that depends on the metric being determined. In the present work, however, we do not make use of this linearisation and instead solve the full non-linear Monge--Amp\`ere equation directly using neural networks.

\subsection{Complex structure moduli-space geometry}
\label{sec:modulispacesofcys}

So far, we have discussed the computation of physical Yukawa couplings for a fixed choice of K\"ahler and complex structure moduli. However, one of the objectives of the present work is to study the properties of these couplings as functions of the moduli. In particular, we would like to investigate how strongly the physical Yukawa couplings vary as we move through complex structure moduli space and whether significant hierarchies between couplings can be generated in this way.

For CICY manifolds, a convenient parametrisation of complex structure deformations is provided by the coefficients of the defining polynomials. However, variations in these coefficients do not themselves provide an intrinsic measure of the distance between different complex structures. For this purpose, we make use of the natural metric on the complex structure moduli space, the Weil--Petersson metric. In addition to providing a notion of distance, this metric induces a natural measure on moduli space, which can be used to study the statistical distribution of physical Yukawa couplings.

\subsubsection{The Weil--Petersson metric and distances}
\label{sec:WPmetric}

Let $Z^a$, $a=1,\ldots,h^{2,1}(X)$, denote local complex coordinates on the complex structure moduli space $\mathcal{M}_{\rm CS}$ of $X$. As discussed in Section~\ref{review:CYmetric}, the holomorphic three-form $\Omega$ varies with these moduli and its periods provide natural coordinates on moduli space. Recall that the complex structure contribution to the moduli K\"ahler potential is given by
\begin{equation}\label{eq:modulikahlerpotential}
    K_{\rm CS}=-\ln\kappa_Z\;,\qquad \kappa_Z=i\int_X\Omega\wedge\bar{\Omega}\;.
\end{equation}
The associated K\"ahler metric, known as the Weil--Petersson metric, is
\begin{equation}\label{eq:WPmetric}
    G_{a\bar b}=\partial_a\bar{\partial}_{\bar b}K_{\rm CS}=-\partial_a\bar{\partial}_{\bar b}\ln\kappa_Z\;.
\end{equation}
For the downstairs geometry $\hat X=X/\Gamma$, we restrict attention to complex structure deformations of $X$ which preserve the freely acting discrete symmetry $\Gamma$. Since $\hat{\kappa}_Z=\kappa_Z/|\Gamma|$, as in Eq.~\eqref{kappahat}, the upstairs and downstairs complex structure K\"ahler potentials differ only by an additive constant. Consequently, the Weil--Petersson metric on the downstairs complex structure moduli space can be computed by restricting the upstairs Weil--Petersson metric to these deformations.

The holomorphic three-form $\Omega$ is only defined up to a non-zero complex rescaling. Under a holomorphic rescaling $\Omega\mapsto f(Z)\Omega$, the K\"ahler potential transforms according to
\begin{equation}
    K_{\rm CS}\mapsto K_{\rm CS}-\ln f(Z)-\ln\overline{f(Z)}\;,
\end{equation}
so that the metric~\eqref{eq:WPmetric} is invariant under this transformation.

An equivalent expression for the Weil--Petersson metric can be obtained from the variation of the cohomology class of $\Omega$. Infinitesimal deformations of the complex structure of $X$ are described by elements of the Dolbeault cohomology group $H^1(X,TX)$, where $TX$ is the holomorphic tangent bundle. Such deformations can be represented by $TX$-valued $(0,1)$-forms, known as Beltrami differentials. Let $\mu_a$ denote a Beltrami differential associated with the infinitesimal complex structure deformation in the direction of the modulus $Z^a$. In local complex coordinates $z^\alpha$ on $X$, it can be written as
\begin{equation}
    \mu_a=(\mu_a)^\alpha{}_{\bar{\beta}}\,\dd\bar z^{\bar{\beta}}\otimes\frac{\partial}{\partial z^\alpha}\;.
\end{equation}
Contraction of the vector index of $\mu_a$ with the holomorphic $(3,0)$-form $\Omega$ gives rise to a $(2,1)$-form $\chi_a$, that is,
\begin{equation}
    \chi_a=\iota_{\mu_a}\Omega=(\mu_a)^\alpha{}_{\bar{\beta}}\,\dd\bar z^{\bar{\beta}}\wedge\iota_{\partial/\partial z^\alpha}\Omega\;,
\end{equation}
where $\iota$ denotes the interior product. Since $\Omega$ is nowhere vanishing, this contraction induces the isomorphism
\begin{equation}
    H^1(X,TX)\cong H^{2,1}(X)\;,\qquad [\mu]\mapsto[\iota_\mu\Omega]\;.
\end{equation}
By Griffiths transversality, the variation of the cohomology class $[\Omega]\in H^3(X,\mathbb{C})$ with respect to the complex structure modulus $Z^a$ takes the form
\begin{equation}
    \partial_a[\Omega]=k_a[\Omega]+[\chi_a]\;,\qquad [\chi_a]\in H^{2,1}(X)\;,
\end{equation}
where the derivative is defined using the Gauss--Manin connection, which provides a local identification of the cohomology groups of nearby manifolds. Here, $k_a$ is the coefficient of the $(3,0)$ component of the variation and is given by
\begin{equation}
    k_a=\frac{\int_X(\partial_a\Omega)\wedge\bar{\Omega}}{\int_X\Omega\wedge\bar{\Omega}}=\partial_a\ln\kappa_Z\;,
\end{equation}
where $\partial_a\Omega$ denotes a closed representative of $\partial_a[\Omega]$. While the first term in the variation accounts for changes in the component along $\Omega$, the second term describes the infinitesimal variation of the complex structure. Taking the harmonic representatives of the classes $[\chi_a]$, the Weil--Petersson metric can be written as
\begin{equation}\label{eq:WP_metric_def_Hodge}
    G_{a\bar b}=\frac{\int_X\chi_a\wedge\star\bar{\chi}_{\bar b}}{\int_X\Omega\wedge\star\bar{\Omega}}=-\frac{\int_X\chi_a\wedge\bar{\chi}_{\bar b}}{\int_X\Omega\wedge\bar{\Omega}}\;.
\end{equation}
The Weil--Petersson metric therefore measures the magnitude of infinitesimal complex structure deformations and, physically, determines the kinetic terms of the complex structure moduli in the four-dimensional effective theory.

Given this metric, we can introduce an intrinsic notion of distance on moduli space. Consistent with our metric conventions in Section~\ref{review:CYmetric}, the real line element associated with the Weil--Petersson metric is
\begin{equation}
    \dd s^2_{\rm WP}=2G_{a\bar b}\dd Z^a\dd\bar Z^{\bar b}\;.
\end{equation}
The factor of two also ensures consistency with the canonical normalisation of real scalar kinetic terms in the four-dimensional effective theory, see Eq.~\eqref{eqn:4DQuants}. Consider a smooth path $\gamma:[t_0,t_1]\rightarrow\mathcal{M}_{\rm CS}$, specified in local coordinates by $Z^a(t)$. Its length with respect to the Weil--Petersson metric is
\begin{equation}\label{eq:WPpathlength}
    \ell_{\rm WP}[\gamma]=\int_{t_0}^{t_1}\sqrt{2G_{a\bar b}(Z(t),\bar Z(t))\frac{\dd Z^a}{\dd t}\frac{\dd\bar Z^{\bar b}}{\dd t}}\,\dd t\;.
\end{equation}
The geodesic distance between two points $Z_1,Z_2\in\mathcal{M}_{\rm CS}$ is defined as
\begin{equation}\label{eq:WPdistance}
    d_{\rm WP}(Z_1,Z_2)=\inf_{\gamma:Z_1\rightarrow Z_2}\ell_{\rm WP}[\gamma]\;,
\end{equation}
where the infimum is taken over all piecewise smooth paths connecting the two points. Computing this distance in a high-dimensional moduli space is generally a difficult problem. For our purposes, however, it is often sufficient to consider the distance travelled along a particular trajectory in moduli space. Suppose, for example, that we consider a one-parameter family of CY manifolds, parametrised by a real parameter $\psi$ entering the defining polynomials. The metric induced along this trajectory is
\begin{equation}\label{eq:WPinducedmetric}
    g_{\psi\psi}=2G_{a\bar b}\frac{\dd Z^a}{\dd\psi}\frac{\dd\bar Z^{\bar b}}{\dd\psi}\;.
\end{equation}
We can then introduce a canonically normalised coordinate $\tilde{\psi}$ along the trajectory by
\begin{equation}\label{eq:canonicalmodulus}
    \dd\tilde{\psi}=\sqrt{g_{\psi\psi}}\,\dd\psi\;,\qquad \tilde{\psi}(\psi)=\int_{\psi_{\rm ref}}^\psi\sqrt{g_{\psi\psi}(\psi')}\,\dd\psi'\;,
\end{equation}
where $\psi_{\rm ref}$ is an arbitrary reference point. In terms of this coordinate, the induced line element is simply $\dd s^2_{\rm WP}=\dd\tilde{\psi}^2$.

Plotting physical Yukawa couplings against $\tilde{\psi}$, rather than against the original polynomial parameter $\psi$, allows us to characterise their variation in a geometrically meaningful way. Note that this construction measures distance along a chosen trajectory and does not, in general, determine the geodesic distance between two points in the full moduli space. Moreover, the construction applies to smooth portions of the trajectory; singular members of the family must be treated by taking appropriate limits.

\subsubsection{Numerical evaluation of the Weil--Petersson metric}
\label{sec:evaluatingmodulispacemetric}

Although the Weil--Petersson metric can be computed from the periods of $\Omega$, determining these periods explicitly is generally difficult. For CY manifolds defined as complete intersections in products of projective spaces, an alternative approach is available, based directly on the defining equations and the explicit expression for $\Omega$.

The main complication in differentiating Eq.~\eqref{eq:modulikahlerpotential} is that both the form $\Omega$ and the manifold over which it is integrated vary with the complex structure moduli. To compute these derivatives, we identify nearby members of the family as differentiable manifolds, so that the variation of the complex structure can be encoded in the variation of $\Omega$ on a fixed underlying manifold.

Consider a CICY manifold $X$ defined by the vanishing of a collection of polynomials $p^j$, $j=1,\ldots,K$, and an infinitesimal deformation of these polynomials,
\begin{equation}\label{eq:polydeformation}
    p_t^j=p^j+tF^j\;,
\end{equation}
where each $F^j$ has the same multi-degree as the corresponding defining polynomial $p^j$. Denote the resulting family of manifolds by $X_t$, with $X_0=X$.
A smooth identification of $X$ with $X_t$ can be constructed infinitesimally by means of an ambient vector field $\xi$. For a point $x\in X$, we require that its deformation $x+t\xi(x)$ lies on $X_t$ to first order in $t$. Hence,
\begin{equation}
    p_t^j(x+t\xi(x))=t\left(F^j(x)+\sum_M\frac{\partial p^j}{\partial x^M}\xi^M(x)\right)+\mathcal{O}(t^2)=0\;,
\end{equation}
which gives the condition
\begin{equation}\label{eq:modulivectorfield}
    \operatorname{Jac}(p)\cdot\xi=-F\;,
\end{equation}
where $\operatorname{Jac}(p)$ is the Jacobian matrix of the defining polynomials and $F=(F^1,\ldots,F^K)^T$.

This system is underdetermined, since a vector field tangent to $X$ can be added to any solution without changing Eq.~\eqref{eq:modulivectorfield}. A convenient choice is to take the solution of minimal norm with respect to the ambient Fubini--Study metric, which can be obtained using a suitably defined Moore--Penrose pseudoinverse,
\begin{equation}\label{eq:minimaldeformationvector}
    \xi_{\rm min}=-\operatorname{Jac}(p)^+F\;.
\end{equation}
This choice corresponds to taking the deformation vector field orthogonal to the tangent space of $X$. The construction of this vector field and its implementation in homogeneous coordinates are discussed in Appendix~\ref{app:moduligeometry}.

Using this identification of nearby manifolds, the infinitesimal variation of the holomorphic three-form, pulled back to $X$, takes the form
\begin{equation}\label{eq:variationOmega}
    \dot{\Omega}:=\left.\frac{\dd}{\dd t}\Phi_t^*\Omega_t\right|_{t=0}=k\Omega+\chi\;,
\end{equation}
where $\Phi_t:X\rightarrow X_t$ denotes the differentiable identification, $k\Omega$ is the $(3,0)$ component of the variation and $\chi$ is its $(2,1)$ component. The latter is determined by the anti-holomorphic derivatives of the deformation vector field and represents, after passage to cohomology, the corresponding Kodaira--Spencer deformation contracted with $\Omega$. Explicit local expressions for these variations are given in Appendix~\ref{app:moduligeometry}.

Let $\Omega_a$ denote the closed three-form obtained in this way from the polynomial deformation associated with the modulus $Z^a$. Its cohomology class is the derivative of $[\Omega]$ with respect to $Z^a$, using the Gauss--Manin connection to identify the cohomologies of nearby manifolds. In contrast to Eq.~\eqref{eq:WP_metric_def_Hodge}, we do not need to determine harmonic representatives of these variations.

Indeed, differentiating the K\"ahler potential~\eqref{eq:modulikahlerpotential} gives
\begin{equation}\label{eq:WP_metric_deriv_Omega}
    G_{a\bar b}=-\frac{\int_X\Omega_a\wedge\bar{\Omega}_{\bar b}}{\int_X\Omega\wedge\bar{\Omega}}+\frac{\left(\int_X\Omega_a\wedge\bar{\Omega}\right)\left(\int_X\Omega\wedge\bar{\Omega}_{\bar b}\right)}{\left(\int_X\Omega\wedge\bar{\Omega}\right)^2}\;.
\end{equation}
The second term removes the contribution associated with variations of the overall normalisation of $\Omega$. All integrals entering Eq.~\eqref{eq:WP_metric_deriv_Omega} are integrals of top-degree forms and depend only on the corresponding cohomology classes. In particular, the result is independent of the choice of differentiable identification of nearby manifolds.

These integrals can be computed by Monte Carlo integration using the point sampling methods described in Section~\ref{sec:montecarlointegration}. Importantly, the numerical computation of the Weil--Petersson metric in this way does not require prior knowledge of the Ricci-flat CY metric. It can therefore be carried out independently of the neural network training described in Section~\ref{sec:metricsformsNN}.

For a one-parameter trajectory in complex structure moduli space, only the corresponding directional component of the Weil--Petersson metric is required. Evaluating this component at a suitable collection of points along the trajectory and numerically integrating Eq.~\eqref{eq:canonicalmodulus} gives the canonically normalised coordinate used in our analysis in Section~\ref{sec:model1}.

\subsubsection{Sampling complex structure moduli space}
\label{sec:sampling-wp}

In addition to studying physical Yukawa couplings along particular trajectories in moduli space, we would like to obtain some understanding of their distribution over more general regions of complex structure moduli space. For this purpose, we consider the measure induced by the Weil--Petersson metric.

Let $h=\dim_{\mathbb C}\mathcal{M}_{\rm CS}$. The Weil--Petersson K\"ahler form and associated volume form are given by
\begin{equation}\label{eq:WPmeasure}
    \omega_{\rm WP}=iG_{a\bar b}\dd Z^a\wedge\dd\bar Z^{\bar b}\;,\qquad \dd\mu_{\rm WP}=\frac{1}{h!}\omega_{\rm WP}^h=\det(G_{a\bar b})\bigwedge_{a=1}^h\left(i\dd Z^a\wedge\dd\bar Z^{\bar a}\right)\;.
\end{equation}
This provides a geometrically natural measure on complex structure moduli space, independently of the choice of coordinates used to parametrise it.

Directly sampling from the Weil--Petersson measure is generally difficult. Instead, in analogy with the point sampling procedure on CY manifolds discussed above, we use importance sampling. Starting with a simpler distribution of the coefficients of the defining polynomials, we assign appropriate weights to the resulting complex structures.

An important complication arises from the fact that the coefficients of the defining polynomials generally provide a redundant parametrisation of complex structure moduli space. For example, for a CY hypersurface defined by
\begin{equation}
    p(x)=\sum_\alpha a_\alpha p_\alpha(x)\;,
\end{equation}
where the $p_\alpha$ form a basis of polynomials of the appropriate degree, an overall rescaling of the coefficients $a_\alpha$ leaves the hypersurface unchanged. Moreover, projective coordinate transformations in the ambient space can relate different coefficient vectors defining isomorphic CY manifolds. Thus, the relevant moduli space is obtained from the space of coefficients by removing these redundancies and restricting to the locus of smooth manifolds. In practice, we can work locally with a gauge-fixed set of representatives $\hat a$, which provide coordinates on the moduli space, possibly up to residual discrete identifications.

Suppose we generate samples $a^{(i)}$ from a proposal density $p_A(a)$ on the coefficient space. Gauge fixing induces a corresponding proposal density $q([\hat a])$ on the moduli space. In particular, this induced density is obtained by marginalising the original proposal over the transformations relating equivalent coefficient vectors, rather than simply evaluating $p_A$ at the chosen representative.

Denoting by $p_{\rm WP}([\hat a])$ the density associated with the Weil--Petersson measure in the same coordinates, we assign importance weights
\begin{equation}\label{eq:importance_weight_main}
    w_{\rm WP}([\hat a])\propto\frac{p_{\rm WP}([\hat a])}{q([\hat a])}\;.
\end{equation}
Expectation values of an observable $\mathcal{O}$ with respect to the normalised Weil--Petersson measure can then be estimated by
\begin{equation}\label{eq:importance_sampling_estimator}
    \langle\mathcal{O}\rangle_{\rm WP}\simeq\frac{\sum_{i=1}^Nw_{\rm WP}([\hat a^{(i)}])\mathcal{O}([\hat a^{(i)}])}{\sum_{i=1}^Nw_{\rm WP}([\hat a^{(i)}])}\;,
\end{equation}
assuming that the target measure can be normalised on the region under consideration and that this region is covered by the proposal distribution.

Further details of the quotient construction and the computation of the induced proposal density are given in Appendix~\ref{app:moduligeometry}. In particular, the appendix discusses the case relevant to our example model, where the continuous redundancy in the polynomial coefficients is given by an overall complex rescaling. As with importance sampling on CY manifolds, the effectiveness of this procedure depends strongly on the choice of proposal distribution. Given the dimensionality of the moduli spaces of interest and the potentially large variations of the Weil--Petersson volume density, especially near degenerations of the CY manifold, the resulting estimators may have a large variance. Our aim in using this method is therefore primarily to obtain qualitative information about the distribution of physical Yukawa couplings over the regions of moduli space explored.

\subsection{Calculating physical Yukawa couplings -- summary}
\label{sec:yukawasummary}

We would now like to summarise the procedure for calculating physical Yukawa couplings explained above. We consider a compactification of the $E_8\times E_8$ heterotic string on a CY threefold $X$ with the (observable) bundle given by a line bundle sum $V=\bigoplus_{a=1}^5L_a$, as in Eq.~\eqref{lbs}. This upstairs model is divided by the freely acting symmetry $\Gamma$ of $X$, under which $V$ is required to carry an equivariant structure, and a Wilson line is added. This leads to the downstairs model whose particle content can be determined as indicated in Table~\ref{tab:smcoh}. If the cohomological conditions given in Eqs.~\eqref{upstairscondline} and~\eqref{downstairscondline} are satisfied, these compactifications lead to models with gauge group $G_{\rm SM}=SU_c(3)\times SU_W(2)\times U_Y(1)$, together with an additional $S(U(1)^5)$ symmetry subject to the Green--Schwarz mechanism, MSSM field content and additional moduli fields uncharged under the standard model group. For the remainder of this subsection, we focus on such MSSM models.

The MSSM multiplets are denoted by $C^I_r$, where $r$ is the $G_{\rm SM}$ representation and $I$ is a family index. These multiplets carry $S(U(1)^5)$ charges $q(r,I)$ whose patterns can be read off from Table~\ref{tab:quarks} and whose specific values depend on the model. The multiplets $C^I_r$ arise from the cohomologies of line bundles $L_{q(r,I)}$ with HYM bundle metrics $H_{q(r,I)}$. Each multiplet can be identified with a downstairs harmonic $(0,1)$-form $\hat{\nu}^I_r$, which descends from an upstairs harmonic form $\nu^I_r$ representing a cohomology class in $H^1_{W_r}(X,L_{q(r,I)})\subset H^1(X,L_{q(r,I)})$. Given this set-up, the calculation of physical Yukawa couplings at a chosen point in K\"ahler and complex structure moduli space proceeds as follows.
\begin{enumerate}
\item[(1)] The first step is to generate a set of points $(x_i)_{i=1,\ldots,N}$, where $x_i\in X$, on the CY manifold $X$, together with the corresponding points $p_i\in P$. This is done using the point sampling methods described in Section~\ref{sec:sampling-integrating}. The point set, split into two parts, serves as the training and validation sets for the subsequent training processes. The points are distributed according to an auxiliary sampling measure $\dd A$, which need not coincide with the measure associated with the reference metric $g^\rf$. Monte Carlo integration over $X$ can then be carried out using the appropriate importance weights, as described in Section~\ref{sec:montecarlointegration}.
\item[(2)] Next, the Ricci-flat metric $g$ and associated K\"ahler form $J$ on $X$ are computed for a chosen K\"ahler class $[J]$, following the procedure outlined in Section~\ref{sec:metric}. This involves training a globally defined neural network representing the correction function $\phi$ in Eq.~\eqref{Jref} by minimising the Monge--Amp\`ere loss~\eqref{phiLoss}.
\item[(3)] For the line bundles $L_{q(r,I)}$ associated with the MSSM multiplets $C^I_r$, the HYM bundle metrics $H_{q(r,I)}$ are computed following the method explained in Section~\ref{sec:bundlemetric}. This involves solving the relevant Poisson equations for the correction functions $\beta$, using the Ricci-flat metric obtained in step (2). In practice, it is sufficient to compute the HYM bundle metrics on the constituent line bundles $L_a$, from which the metrics on the associated line bundles $L_{q(r,I)}$ can be obtained.
\item[(4)] For all MSSM multiplets $C^I_r$, the associated upstairs harmonic $(0,1)$-forms $\nu^I_r$ are computed following Section~\ref{sec:forms}. This requires constructing reference forms in the appropriate cohomology classes and solving the corresponding bundle-valued Poisson equations using the Ricci-flat CY metric and HYM bundle metrics obtained in steps (2) and (3), respectively.
\item[(5)] The holomorphic Yukawa couplings are computed following Section~\ref{sec:holyuk} and, in particular, Eq.~\eqref{Wred}, using the previously computed harmonic forms $\nu^I_r$ and the holomorphic $(3,0)$-form $\Omega$ for the chosen complex structure. The resulting integrals of top-degree forms are evaluated by Monte Carlo integration, as described in Section~\ref{sec:montecarlointegration}. Note that the holomorphic Yukawa couplings depend only on the cohomology classes of the forms $\nu^I_r$ and not on their particular representatives. Therefore, they can equivalently be computed using the reference forms $\nu^{I\rf}_r$, without first determining the harmonic representatives.
\item[(6)] The matter field K\"ahler metrics for the various fields are computed following Section~\ref{sec:mattermetric} and, in particular, Eq.~\eqref{Kline}. Unlike the holomorphic Yukawa couplings, these quantities require the previously computed Ricci-flat CY metric $g$, the HYM bundle metrics $H_{q(r,I)}$ and the harmonic forms $\nu^I_r$. The integrals are again evaluated by Monte Carlo integration, using the appropriate importance weights.
\item[(7)] Finally, the results for the holomorphic Yukawa couplings and matter field K\"ahler metrics from steps (5) and (6), together with the relevant moduli-dependent normalisation factors, are inserted into Eq.~\eqref{Yukphys} to obtain the physical Yukawa couplings.
\end{enumerate}
The physical Yukawa couplings obtained in this way depend on both the K\"ahler and complex structure moduli. The K\"ahler moduli enter through the choice of K\"ahler class $[J]$, while the complex structure moduli determine the complex geometry of $X$, including its holomorphic $(3,0)$-form $\Omega$. In particular, while the holomorphic Yukawa couplings are independent of the K\"ahler moduli at the classical level, the physical Yukawa couplings acquire a dependence on these moduli through the matter field K\"ahler metrics and the moduli-dependent normalisation factors.
Ultimately, the moduli will have to be stabilised and the computation of physical Yukawa couplings will then have to be carried out at the corresponding point in moduli space. In this paper, we will not attempt to stabilise moduli. Rather, we will compute physical Yukawa couplings for different moduli choices to explore their properties across moduli space.

\newpage
\section{A Model on the Tetra-Quadric Manifold}\label{sec:model1}

In this section, we apply the general framework developed above to the model studied in Ref.~\cite{Constantin:2024yxh}, revisiting the computation of the physical Yukawa couplings in substantially greater detail and extending the analysis over the complex structure moduli space. Given the technical complexity of this end-to-end calculation which combines a considerable amount of differential geometry with the training of eleven neural networks, we have independently reconstructed and systematically revalidated the complete computational pipeline rather than simply modifying the results of the previous analysis. In the course of this reanalysis, we identified several minor errors in the calculation presented in Ref.~\cite{Constantin:2024yxh}, which are corrected here and lead to small quantitative differences in some of the results reported below. 

The present calculation also incorporates several important improvements. First, we employ the globally defined, projective neural-network framework developed above, closely related to architectures previously referred to as bihomogeneous neural networks~\cite{Douglas:2020hpv, Douglas:2021zdn, Constantin:2024yxh, Butbaia:2024tje}, in which the relevant manifold structure and transformation properties are built directly into the network representation rather than imposed through patching conditions. Second, we adopt a geometrically motivated treatment of the complex structure moduli space based on its Weil--Petersson geometry, rather than regarding the defining polynomial coefficients as intrinsic coordinates or measures of separation on moduli space. 
Finally, the present analysis provides a substantially more extensive set of results for the physical Yukawa couplings as functions of the complex structure moduli.

\subsection{Structure of the model: geometry}
\subsubsection{The tetra-quadric family before quotienting}\label{sec:model1man}
Underlying this model is the family of tetra-quadric CY threefolds $X$ which are defined as zero loci of multi-degree $(2,2,2,2)$-polynomials $p$ in the ambient space $\mathcal{A}=\mathbb{P}^1\times\mathbb{P}^1\times\mathbb{P}^1\times\mathbb{P}^1$. The Hodge numbers are $(h^{1,1}(X),h^{2,1}(X))=(4,68)$ and the Euler number is $\eta(X)=2(h^{1,1}(X)-h^{2,1}(X))=-128$. We introduce homogeneous ambient space coordinates $x_{i,a}$, where $i=1,2,3,4$ labels the $\mathbb{P}^1$-factors and $a=0,1$. On the affine patch $U=\{x_{1,0},x_{2,0},x_{3,0},x_{4,0}\neq 0\}$ we define the affine coordinates $z_i=x_{i,1}/x_{i,0}$. In terms of these coordinates, the general multi-degree $(2,2,2,2)$ polynomial can be written as
\begin{equation} \label{p}
p~~~=\!\!\!\!\sum_{a,a',b,b',c,c',d,d'=0}^1c_{aa'bb'cc'dd'}\;x_{1,a}x_{1,a'}x_{2,b}x_{2,b'}x_{3,c}x_{3,c'}x_{4,d}x_{4,d'}
\end{equation} 
where the coefficients $c_{aa'bb'cc'dd'}\in\mathbb{C}$ provide a (redundant) parametrisation of the complex structure moduli space of $X$. The form of the holomorphic three-form on $X$ can be understood from the Poincar\'e residue construction, as follows.

On the affine patch $U$, consider the meromorphic ambient four-form
\begin{equation}
\frac{\dd z_1\wedge\dd z_2\wedge\dd z_3\wedge\dd z_4}{p}~,
\end{equation}
which has a simple pole along the hypersurface $X=\{p=0\}$, and its residue defines a holomorphic three-form on $X$. To obtain its local expression explicitly, suppose that $\partial p/\partial z_4\neq0$.  
This condition implies, by the holomorphic implicit-function theorem, that $z_4$ can locally be solved for as a holomorphic function of $z_1,z_2,z_3$. Equivalently, since the holomorphic map $(z_1,z_2,z_3,z_4)\longmapsto (z_1,z_2,z_3,p)$ has Jacobian determinant equal to $\partial p/\partial z_4\neq 0$, it is therefore locally biholomorphic by the holomorphic inverse-function theorem. Thus $(z_1,z_2,z_3,p)$ provide local holomorphic coordinates on the ambient space, with the hypersurface $X$ given simply by $p=0$. In this coordinate system, $z_1,z_2,z_3$ parametrise directions tangent to $X$, while $p$ provides a local holomorphic coordinate transverse to $X$.
Moreover, since
\begin{equation}
\dd p = \sum_{i=1}^4 \frac{\partial p}{\partial z_i}\dd z_i~,
\end{equation}
we have, upon wedging with $\dd z_1\wedge\dd z_2\wedge\dd z_3$,
\begin{equation}
\dd z_1\wedge\dd z_2\wedge\dd z_3\wedge\dd p = \frac{\partial p}{\partial z_4} \dd z_1\wedge\dd z_2\wedge\dd z_3\wedge\dd z_4~.
\end{equation}
Consequently, the meromorphic four-form can locally be written as
\begin{equation}
\frac{\dd z_1\wedge\dd z_2\wedge\dd z_3\wedge\dd z_4}{p} = \frac{\dd p}{p} \wedge \frac{\dd z_1\wedge\dd z_2\wedge\dd z_3}{\partial p/\partial z_4},
\end{equation}
up to an overall sign associated with the ordering of the wedge products. The coefficient of $\dd p/p$ is precisely the Poincar\'e residue, and hence
\begin{equation}
\label{omega1}
\Omega = \left. \frac{ \dd z_1\wedge\dd z_2\wedge\dd z_3}{\frac{\partial p}{\partial z_4}}
\right|_X .
\end{equation}
More generally, on a patch where $\partial p/\partial z_k\neq0$, the same argument gives
\begin{equation}
\Omega = (-1)^{k-1} \left. \frac{ \dd z_1\wedge\cdots\wedge\widehat{\dd z_k}\wedge\cdots\wedge\dd z_4}{\frac{\partial p}{\partial z_k}}\right|_X ,
\end{equation}
where the hat denotes omission. These expressions agree on overlaps because they are different local representations of the same Poincar\'e residue. Moreover, smoothness of $X$ implies that the derivatives $\partial p/\partial z_i$ cannot all vanish simultaneously on $X$, so these patches cover the hypersurface. The local expressions therefore glue together to give a globally defined, nowhere-vanishing holomorphic three-form.

For numerical purposes it is useful to write the same construction directly in homogeneous coordinates. For each $\mathbb{P}^1$ factor, introduce the homogeneous one-form
\begin{equation}
\mu_i = \epsilon_{ab}x_{i,a}\dd x_{i,b} = x_{i,0}\dd x_{i,1} - x_{i,1}\dd x_{i,0}.
\end{equation}
Under the projective rescaling $x_{i,a}\mapsto\lambda_i x_{i,a}$, this transforms as $\mu_i\mapsto\lambda_i^2\mu_i$. It follows that the ambient four-form
$\Theta = \bigwedge_{i=1}^4\mu_i = \bigwedge_{i=1}^4 \left( \epsilon_{a_i b_i}x_{i,a_i}\dd x_{i,b_i}\right)$
has multi-degree $(2,2,2,2)$, exactly the same multi-degree as $p$. Therefore the meromorphic form $\Theta/p$ has vanishing projective weight and is invariant under the four independent projective rescalings. It is the homogeneous counterpart of the affine meromorphic form used above, and its Poincar\'e residue along $p=0$ defines $\Omega$.
More explicitly, on a patch where $\partial p/\partial x_{k,c}\neq0$, one can choose $x_{k,c}$ as the coordinate transverse to the hypersurface and write
\begin{equation}
\label{affineomega}
\Omega = \left.\frac{ \iota_{\partial/\partial x_{k,c}} \left[\bigwedge_{i=1}^4\left( \epsilon_{a_i b_i}x_{i,a_i}\dd x_{i,b_i}\right)\right]}{\partial p/\partial x_{k,c}}\right|_X .
\end{equation}
The reason the numerator and denominator combine into a well-defined expression is again their homogeneity. Differentiating $p$, which has multi-degree $(2,2,2,2)$, with respect to $x_{k,c}$ lowers its degree in the $k^{\rm th}$ $\mathbb{P}^1$ factor by one. Contracting $\Theta$ with $\partial/\partial x_{k,c}$ lowers the projective degree of the numerator in precisely the same way. The ratio consequently has zero net projective weight and defines a genuine differential form on $X$. The result is independent of the choice of $(k,c)$ on overlapping patches. Different choices simply correspond to different choices of a local coordinate transverse to $X$ in the Poincar\'e residue construction, and hence give different local representatives of the same globally defined form $\Omega$. 

Having described the holomorphic three-form $\Omega$, we now turn to the K\"ahler geometry of $X$. Since $h^{1,1}(X)=4$, a natural basis of $H^{1,1}(X,\mathbb{R})$ is inherited from the four ambient $\mathbb{P}^1$ factors. Specifically, it is provided by the cohomology classes $[J_i^\rf]$ of the restrictions of their Fubini--Study K\"ahler forms.
On the affine patch introduced above, the restricted Fubini--Study forms are
\begin{equation}\label{Jhatdef}
J^\rf_i=\left.\frac{i}{2\pi}\partial\bar{\partial}\ln\kappa_i\right|_X, \qquad \kappa_i=1+|z_i|^2~.
\end{equation}
Here $\ln\kappa_i$ is a local K\"ahler potential on the chosen affine patch, while $J_i^\rf$ is globally well-defined, since the K\"ahler potentials on overlapping patches differ by the sum of a holomorphic and an anti-holomorphic function, which is annihilated by $\partial\bar{\partial}$.

Relative to this basis of $H^{1,1}(X,\mathbb{R})$, the second Chern class of the tangent bundle is characterised by
\begin{equation}
\left(\int_X c_2(TX)\wedge J_i^\rf\right)=(24,24,24,24),
\end{equation}
while the triple intersection numbers are
\begin{equation}
d_{ijk} = \int_X J_i^\rf\wedge J_j^\rf\wedge J_k^\rf =
\begin{cases}
2, & i,j,k\text{ pairwise distinct},\\
0, & \text{otherwise}.
\end{cases}
\end{equation}
The K\"ahler cone is
\begin{equation}
\mathcal{K}_X = \left\{t^i[J_i^\rf]\,\middle|\,t^i>0\right\}.
\end{equation}

For a K\"ahler class $[J]=t^i[J_i^\rf]\in\mathcal{K}_X$, we choose the reference K\"ahler form
\begin{equation}
J^\rf=t^iJ_i^\rf, \qquad [J^\rf]=[J],
\end{equation}
with associated K\"ahler metric
\begin{equation}\label{gref}
g_{\alpha\bar{\beta}}^{(\rm ref)} = \left. \sum_{i=1}^4 \frac{t^i}{2\pi} \partial_\alpha\bar{\partial}_{\bar{\beta}} \ln\kappa_i \right|_X .
\end{equation}
The Ricci-flat K\"ahler form in the same K\"ahler class can then be written as
\begin{equation}
J=J^\rf+i\partial\bar{\partial}\phi,
\qquad
[J]=[J^\rf],
\end{equation}
where the globally defined function $\phi$ is determined numerically by solving the Monge--Amp\`ere equation following the procedure described in Section~\ref{sec:metric}. Thus the parameters $t^i$ fix the K\"ahler class, while $\phi$ determines the Ricci-flat representative within this class.

The CY volume depends only on the K\"ahler class and is therefore independent of the particular representative. With the intersection numbers given above, it is
\begin{equation}
V
=
\frac{1}{3!}\int_X J^3
=
\frac{1}{3!}d_{ijk}t^it^jt^k
=
2\left(
t^1t^2t^3+t^1t^2t^4+t^1t^3t^4+t^2t^3t^4
\right).
\end{equation}

Line bundles $L=\mathcal{O}_X(k)\rightarrow X$ are specified by integral vectors
$k=(k^1,k^2,k^3,k^4)^{\rm T}$, with first Chern class
\begin{equation}
c_1(L)=k^i[J_i^\rf].
\end{equation}
A natural reference Hermitian bundle metric is
\begin{equation}\label{HrefTQ}
H^\rf=\prod_{i=1}^4\kappa_i^{-k^i}.
\end{equation}
The associated reference connection and curvature are obtained from $H^\rf$:
\begin{equation}\label{FrefTQ}
A^\rf = \partial\ln H^\rf = -\sum_{i=1}^4 k^i\,\partial\ln\kappa_i,
\qquad
F^\rf=\bar{\partial}\partial\ln H^\rf =-2\pi i\,k^iJ_i^\rf .
\end{equation}
With the convention $c_1(L)=[iF/(2\pi)]$, this gives
\begin{equation}
c_1(L) = \left[\frac{i}{2\pi}F^\rf\right] = k^i[J_i^\rf],
\end{equation}
as required. The Hermitian Yang--Mills bundle metric is written as $ H=e^\beta H^\rf$, where the globally defined function $\beta$ is determined numerically by solving the bundle Poisson equation described in Section~\ref{sec:bundlemetric}. The corresponding HYM connection and curvature therefore differ from their reference values by the $\beta$-dependent correction.

\subsubsection{The bundle}
On this manifold, we consider the line bundle sum
\begin{equation}\label{L1}
\begin{array}{rcl}
  &&\qquad\;\;\;\begin{array}{rrrrr}L_1\,& L_2\,& L_3\,& L_4\,& L_5\end{array}\\[2mm]
  V&=&\mathcal{O}_X\left[\begin{array}{rrrrr}
  -1&-1&0&1&1\\
  0&-3&1&1&1\\
  0&2&-1&-1&0\\
  1&2&0&-1&-2
  \end{array}\right]\;.
\end{array}  
\end{equation} 
with second Chern class characterised by $(\int_X c_2(V)\wedge J^\rf_i)=(24,8,20,12)$. Hence, we have
\begin{equation}
    \left(\int_X (c_2(TX)-c_2(V))\wedge J^\rf_i\right)=(0,16,4,12)\; ,
\end{equation}
which means that the anomaly cancellation condition~\eqref{anomaly2} is satisfied. The slope-zero conditions~\eqref{slopezero} for this bundle read
\begin{equation}    \left(\mu(L_a)\right)=4\left(\begin{array}{c}t_1 t_2-t_4 t_2+t_1 t_3-t_3 t_4\\
    4 t_1 t_2+t_3t_2+t_4 t_2-t_1 t_3-t_1 t_4-4 t_3 t_4\\
    -t_1 t_2-t_4t_2+t_1 t_3+t_3 t_4\\
    2 t_3 t_4-2 t_1 t_2\\
    -2 t_1 t_2-t_3t_2+t_4 t_2-t_1 t_3+t_1 t_4+2 t_3 t_4
\end{array}\right)\stackrel{!}{=}0\; ,
\end{equation}
and the only solution in the K\"ahler cone is $t:=t_1=t_2=t_2=t_4$. This means bundle supersymmetry forces us to this specific locus in K\"ahler moduli space, effectively stabilising three out of the four K\"ahler moduli and leaving unfixed only the overall K\"ahler modulus $t$. The volume along this locus is given by
\begin{equation}\label{model1V}
 V=8\,t^3\; .
\end{equation}
The non-zero cohomology dimensions of the line bundles $L_a$ and their relevant tensor products are
\begin{equation}\label{coh1}
    \begin{array}{rclcrcl}
    h^\bullet(X,L_2)&=&(0,8,0,0)&\quad&h^\bullet(X,L_5)&=&(0,4,0,0)\\
    h^\bullet(X,L_2\otimes L_4)&=&(0,4,0,0)&&h^\bullet(X,L_2\otimes L_5)&=&(0,3,3,0)\\
    h^\bullet(X,L_4\otimes L_5)&=&(0,8,0,0)&&h^\bullet(X,L_1\otimes L_2^*)&=&(0,0,12,0)\\
    h^\bullet(X,L_1\otimes L_5^*)&=&(0,0,12,0)&&h^\bullet(X,L_2\otimes L_3^*)&=&(0,20,0,0)\\
    h^\bullet(X,L_2\otimes L_4^*)&=&(0,12,0,0)&&h^\bullet(X,L_3\otimes L_5^*)&=&(0,0,4,0)
    \end{array}
\end{equation}
These cohomologies can be obtained using computer algebra packages~\cite{cicypackage, cicytoolkit, Anderson:2026eyl} or the analytic formulae given in Refs.~\cite{Constantin:2018hvl, Abel:2023zwg}.
Note that these cohomology dimensions satisfy the upstairs conditions~\eqref{upstairscondline} for a phenomenologically viable spectrum for a symmetry of order $|\Gamma|=4$ and $n_H=3$ Higgs multiplet pairs.

\subsubsection{The downstairs model}
Within the family of tetra-quadric CY threefolds described above, there are subfamilies whose defining polynomials are invariant under freely acting discrete symmetries. Of particular interest here is a subfamily admitting a symmetry group of order four, $\Gamma=\mathbb{Z}_2\times\mathbb{Z}_2$. The action of $\Gamma$ is induced from an action on the ambient space $\mathcal{A}=(\mathbb{P}^1)^4$. It is generated by two transformations $g_1$ and $g_2$, which act identically on each of the four $\mathbb{P}^1$ factors according to
\begin{equation}\label{Z2Z2}
 \left(\begin{array}{l}x_{i,0}\\x_{i,1}\end{array}\right)\stackrel{g_1}{\longmapsto}\left(\begin{array}{rr}1&0\\0&-1\end{array}\right)\left(\begin{array}{l}x_{i,0}\\x_{i,1}\end{array}\right)\;,\qquad \left(\begin{array}{l}x_{i,0}\\x_{i,1}\end{array}\right)\stackrel{g_2}{\longmapsto}\left(\begin{array}{rr}0&1\\1&0\end{array}\right)\left(\begin{array}{l}x_{i,0}\\x_{i,1}\end{array}\right)\;,~~\forall i\in\{1,2,3,4\}.
\end{equation}
Although the matrices representing $g_1$ and $g_2$ anticommute, they
commute projectively and therefore define commuting transformations of
$\mathbb{P}^1$. Their induced action on $(\mathbb{P}^1)^4$ thus generates
$\Gamma\simeq\mathbb{Z}_2\times\mathbb{Z}_2$.

For this ambient-space action to restrict to a symmetry of the
CY hypersurface $X$, its defining polynomial must be invariant
under $\Gamma$. This restricts the general tetra-quadric polynomial
\eqref{p} to the form
\begin{align}
    p=&c_1 x_{1,0} x_{1,1} x_{2,0} x_{2,1} x_{3,0} x_{3,1} x_{4,0}
   x_{4,1}+c_{10} \left(x_{1,1}^2 x_{2,0}^2+x_{1,0}^2
   x_{2,1}^2\right) x_{3,0} x_{3,1} x_{4,0} x_{4,1}\nn\\
   &+c_{19}
   \left(x_{1,0}^2 x_{2,0}^2+x_{1,1}^2 x_{2,1}^2\right)
   x_{3,0} x_{3,1} x_{4,0} x_{4,1}+c_{13} x_{2,0} x_{2,1}
   \left(x_{1,1}^2 x_{3,0}^2+x_{1,0}^2 x_{3,1}^2\right)
   x_{4,0} x_{4,1}\nn\\
   &+c_{16} x_{2,0} x_{2,1} \left(x_{1,0}^2
   x_{3,0}^2+x_{1,1}^2 x_{3,1}^2\right) x_{4,0} x_{4,1}+c_4
   x_{1,0} x_{1,1} \left(x_{2,1}^2 x_{3,0}^2+x_{2,0}^2
   x_{3,1}^2\right) x_{4,0} x_{4,1}\nn\\
   &+c_7 x_{1,0} x_{1,1}
   \left(x_{2,0}^2 x_{3,0}^2+x_{2,1}^2 x_{3,1}^2\right)
   x_{4,0} x_{4,1}+c_{14} x_{2,0} x_{2,1} x_{3,0} x_{3,1}
   \left(x_{1,1}^2 x_{4,0}^2+x_{1,0}^2
   x_{4,1}^2\right)\nn\\
   &+c_{15} x_{2,0} x_{2,1} x_{3,0} x_{3,1}
   \left(x_{1,0}^2 x_{4,0}^2+x_{1,1}^2 x_{4,1}^2\right)+c_5
   x_{1,0} x_{1,1} x_{3,0} x_{3,1} \left(x_{2,1}^2
   x_{4,0}^2+x_{2,0}^2 x_{4,1}^2\right)\nn\\
   &+c_6 x_{1,0} x_{1,1}
   x_{3,0} x_{3,1} \left(x_{2,0}^2 x_{4,0}^2+x_{2,1}^2
   x_{4,1}^2\right)+c_2 x_{1,0} x_{1,1} x_{2,0} x_{2,1}
   \left(x_{3,1}^2 x_{4,0}^2+x_{3,0}^2
   x_{4,1}^2\right)\nn\\
   &+c_{20} \left(x_{1,1}^2 x_{2,1}^2
   x_{3,1}^2 x_{4,0}^2+x_{1,0}^2 x_{2,0}^2 x_{3,0}^2
   x_{4,1}^2\right)+c_9 \left(x_{1,0}^2 x_{2,1}^2 x_{3,1}^2
   x_{4,0}^2+x_{1,1}^2 x_{2,0}^2 x_{3,0}^2
   x_{4,1}^2\right)\nn\\
   &+c_{11} \left(x_{1,1}^2 x_{2,0}^2
   x_{3,1}^2 x_{4,0}^2+x_{1,0}^2 x_{2,1}^2 x_{3,0}^2
   x_{4,1}^2\right)+c_{18} \left(x_{1,0}^2 x_{2,0}^2
   x_{3,1}^2 x_{4,0}^2+x_{1,1}^2 x_{2,1}^2 x_{3,0}^2
   x_{4,1}^2\right)\nn\\
   &+c_3 x_{1,0} x_{1,1} x_{2,0} x_{2,1}
   \left(x_{3,0}^2 x_{4,0}^2+x_{3,1}^2
   x_{4,1}^2\right)+c_{17} \left(x_{1,1}^2 x_{2,1}^2
   x_{3,0}^2 x_{4,0}^2+x_{1,0}^2 x_{2,0}^2 x_{3,1}^2
   x_{4,1}^2\right)\nn\\
   &+c_{12} \left(x_{1,0}^2 x_{2,1}^2
   x_{3,0}^2 x_{4,0}^2+x_{1,1}^2 x_{2,0}^2 x_{3,1}^2
   x_{4,1}^2\right)+c_8 \left(x_{1,1}^2 x_{2,0}^2 x_{3,0}^2
   x_{4,0}^2+x_{1,0}^2 x_{2,1}^2 x_{3,1}^2
   x_{4,1}^2\right)\nn\\
   &+c_{21} \left(x_{1,0}^2 x_{2,0}^2
   x_{3,0}^2 x_{4,0}^2+x_{1,1}^2 x_{2,1}^2 x_{3,1}^2
   x_{4,1}^2\right)~.\label{pZ2Z2}
\end{align}
The $\Gamma$-invariant family is therefore parametrised by the $21$ coefficients $c_i\in\mathbb{C}$ appearing in \eqref{pZ2Z2}. At least one of these parameters is redundant, since $p=0$ and $\alpha p=0$ define the same hypersurface in $(\mathbb{P}^1)^4$ for any $\alpha\in\mathbb{C}^{*}$. 
For sufficiently generic choices of the invariant coefficients, $X$ is
smooth and the induced $\Gamma$-action is free. One can therefore form
the smooth quotient
\begin{equation}
\hat{X}=X/\Gamma ~,
\end{equation}
which is again a CY threefold and has fundamental group $\pi_1(\hat{X})\simeq\Gamma = \mathbb{Z}_2\times\mathbb{Z}_2$.
It is on this quotient manifold, which we refer to as \emph{the downstairs
geometry}, that the four-dimensional model is ultimately defined. Its Hodge numbers are $h^{1,1}(\hat{X})=4$ and $h^{2,1}(\hat{X})=20$. Since the number of complex structure parameters is equal to the number of coefficients $c_i$ in Eq.~\eqref{pZ2Z2} minus one, we can use the projectivised space of the $c_i$ coefficients as a non-redundant parametrisation of the complex structure moduli space. 

In the following, we will also consider a two-parameter sub-family $\mathcal{F}(\psi_0, \psi)$ of \eqref{pZ2Z2} defined by
\begin{equation}\label{pdef}   p=\sum_{\stackrel{a+b+c+d}{\rm even}}x_{1,a}^2x_{2,b}^2x_{3,c}^2x_{4,d}^2+\psi_0\sum_{\stackrel{a+b+c+d}{\rm odd}}x_{1,a}^2x_{2,b}^2x_{3,c}^2x_{4,d}^2
+\psi\prod_{a,b,c,d}x_{1,a}x_{2,b}x_{3,c}x_{4,d}\; ,
\end{equation}
where the first two sums run over $a,b,c,d=0,1$ with $a+b+c+d$ even or odd, respectively, and $\psi_0,\psi\in\mathbb{C}$ are the two parameters. This family is somewhat analogous to the Dwork pencil of quintic three-folds and it defines a smooth CY hyper-surface for $\psi_0\neq 1$ and generic values of $\psi$. 
We also consider a second family $\mathcal{F}_s(\psi_0,\psi,\psi_s)$ of
\eqref{pZ2Z2}, obtained by introducing an additional complex structure
parameter $\psi_s\in\mathbb{C}$,
\begin{equation}\label{eq:Fprime_def}
    \mathcal{F}_s(\psi_0, \psi, \psi_s) = \mathcal{F}(\psi_0, \psi) + \psi_s \left( x_{1,1}^2 x_{2,0}^2 + x_{1,0}^2 x_{2,1}^2 \right) x_{3,0} x_{3,1} x_{4,0} x_{4,1}
\end{equation}
The purpose of this additional deformation is to lift the degeneracy in the physical masses of quarks present on the more symmetric two-parameter family $\mathcal{F}(\psi_0,\psi)$. 

From Eqs.~\eqref{Vhat} and \eqref{model1V}, the downstairs CY volume is given 
\begin{equation}
    \hat{V}=\frac{V}{|\Gamma|}=2t^3\; .
\end{equation}

The $\IZ_2\times\IZ_2$ action~\eqref{Z2Z2} on the projective coordinates of the ambient space $\cA$ in which $X$ is embedded induces an action on the sections of every line bundle on $\cA$ and on $X$. This action may, or may not form a representation. For instance, for the line bundle $L=\cO_X(1,1,0,0)$, the space of global sections is generated by $H^0(X,L)=\langle x_{1,0}x_{2,0}, x_{1,0}x_{2,1}, x_{1,1}x_{2,0}, x_{1,1}x_{2,1} \rangle$ and, assuming a trivial action on the fibers, splits into the following one-dimensional representations
\begin{equation}
H^0(X,L)=\underbrace{\langle x_{1,0}x_{2,0}{+}x_{1,1}x_{2,1}\rangle}_{(0,0)}\oplus 
\underbrace{\langle x_{1,0}x_{2,1}{+}x_{1,1}x_{2,0} \rangle}_{(1,0)} \oplus 
\underbrace{\langle x_{1,0}x_{2,0}{-}x_{1,1}x_{2,1} \rangle}_{(0,1)} \oplus 
\underbrace{\langle x_{1,0}x_{2,1}{-}x_{1,1}x_{2,0} \rangle}_{(1,1)}~.
\end{equation}
where $(0,0),(1,0),(0,1),(1,1)$ denote the four irreducible $\Gamma$-representations, $(q_1,q_2)$ denoting the charges under the two $\mathbb{Z}_2$ group actions.
It can be shown that the existence of a linear action on the space of sections of globally generated line bundles is equivalent with the existence of an equivariant structure on the line bundle. As such, the above discussion shows that $\cO_X(1,1,0,0)$ admits an equivariant structure. A similar statement applies to every line bundle obtained from  $\cO_X(1,1,0,0)$ through a permutation of the line bundle integers and also to $\cO_X(2,0,0,0)$, permutations thereof, and any line bundle obtained from these by tensoring and duals. In particular, all five line bundles $L_a$ in Eq.~\eqref{L1} admit an equivariant structure. Consequently, their cohomologies receive a grading according to the four irreducible $\Gamma$-representations
\begin{equation}
(0,0),~(1,0),~(0,1),~(1,1)~.
\end{equation}
By looking at the induced action on cohomology representatives, the following gradings are obtained: 
\begin{equation}\label{coh1Z2Z2}
  \begin{array}{rclcrcl}
    H^1(X,L_2)&\cong& 2\,R_{\rm reg}&\quad&
    H^1(X,L_5)&\cong&R_{\rm reg}\\
    H^1(X,L_2\otimes L_4)&\cong&R_{\rm reg}&&
    H^1(X,L_4\otimes L_5)&\cong&2 R_{\rm reg}\\
    H^1(X,L_2\otimes L_5)&\cong&(1,0)\oplus(0,1)\oplus (1,1)&&
    H^2(X,L_2\otimes L_5)&\cong&(1,0)\oplus(0,1)\oplus (1,1)\\
    H^2(X,L_1\otimes L_2^*)&\cong&3\,R_{\rm reg}&&
    H^2(X,L_1\otimes L_5^*)&\cong&3\, R_{\rm reg}\\
    H^1(X,L_2\otimes L_3^*)&\cong&5\, R_{\rm reg}&&H^1(L_2\otimes L_4^*)&\cong&3\, R_{\rm reg}\\
    H^2(X,L_3\otimes L_5^*)&\cong&R_{\rm reg}
 \end{array}  
\end{equation}
where $R_{\rm reg}=(0,0)\oplus(1,0)\oplus(0,1)\oplus (1,1)$ is the regular representation of $\Gamma$. 

Finally, we need to specify a Wilson line such that the Higgs triplets are projected out. The Higgs fields $(H^u, H^d)$ correspond to the $SU(2)$ doublets in a $\mathbf{5}-\bar{\mathbf{5}}$ pair. Before quotienting, there are three such pairs which transform in the representations $(1,0)$, $(0,1)$ and $(1,1)$, as indicated in~\eqref{coh1Z2Z2}. Choosing $W_3=(0,0)$ ensures that no triplets survive the quotienting. For $W_2$ we have three choices for cancelling out the $\IZ_2\times \IZ_2$ charges of one $\mathbf{5}-\bar{\mathbf{5}}$ pair; we opt for $W_2=(0,1)$. Note, however, that at this level $H^d$ and the lepton doublets are indistinguishable and the final up-Higgs doublet may turn out to be a linear combination of these.

\subsection{The effective field theory}
\subsubsection{The spectrum}
Comparing the cohomology dimensions in Eq.~\eqref{coh1} with Table~\ref{tab:SU5coh} shows that the upstairs spectrum of the model is given by
\begin{equation}
    8\,{\bf 10}_2,\; 4\,{\bf 10}_5,\; 4\,\bar{\bf 5}_{2,4},\; 8\,\bar{\bf 5}_{4,5},\; 3\,\bar{\bf 5}_{2,5},\; 3\,{\bf 5}_{2,5},\; 12\,{\bf 1}_{2,1},\; 12\,{\bf 1}_{5,1},\; 20\,{\bf 1}_{2,3},\; 12\,{\bf 1}_{2,4},\; 4\,{\bf 1}_{5,3}\; .
\end{equation}
After quotienting by $\Gamma$ and introducing the Wilson line, the downstairs spectrum obtained from Eq.~\eqref{coh1Z2Z2} is
\begin{equation}\label{model1fields}
\begin{aligned}
Q^I &=(Q_2^a,Q_5),                 && a=1,2,\\
U^I &=(U_2^a,U_5),                 && a=1,2,\\
D^I &=(D_{4,5}^a,D_{2,4}),         && a=1,2,\\
\cL^I &=(\cL_{4,5}^a,\cL_{2,4},\cL_{2,5}),
                                      && a=1,2,\\
E^I &=(E_2^a,E_5),                 && a=1,2,\\
\caH^u &=\caH^u_{2,5},
\end{aligned}
\end{equation}
together with
\begin{equation}
S_{2,1}^a\;(a=1,2,3),\quad
S_{5,1}^a\;(a=1,2,3),\quad
S_{2,3}^a\;(a=1,\ldots,5),\quad
S_{2,4}^a\;(a=1,2,3),\quad
S_{5,3}.
\end{equation}
Here the subscripts denote the $S(U(1)^5)$ charges, while the superscript $a$ distinguishes fields with identical charges. The four doublets $\cL^I$, $I=1,\ldots,4$, contain the three lepton doublets and the down-type Higgs $\caH^d$ as linear combinations; this distinction will not play a role below, since the down-type Yukawa couplings vanish at the perturbative level.

\subsubsection{Structure of Yukawa couplings}
Given the $S(U(1)^5)$ charges in Eq.~\eqref{model1fields}, the only matter Yukawa couplings allowed in the cubic superpotential at the split locus are those associated with the up-quark and neutrino sectors,
\begin{equation}
    W_{\rm matter}=Y^U_{IJ}\caH^uQ^IU^J+Y^S_{IJ}\caH^u\cL^I_{4,5}S^J_{2,4}\; .
\end{equation}
The $S(U(1)^5)$ selection rules do not impose any further texture on the $2\times 3$ matrix $Y^S$, whereas they constrain the up-quark Yukawa matrix to take the form
\begin{equation}\label{YUhol}
    Y^U = \left(\begin{array}{ccc}
        0 & 0& \lambda_1 \\
        0 & 0& \lambda_2 \\
        \lambda_3 & \lambda_4& 0 
    \end{array} \right)~.
\end{equation}

Interestingly, the vanishing of the upper-left $2\times2$ block in \eqref{YUhol} is not solely a consequence of the $S(U(1)^5)$ selection rules. These entries also vanish independently as a consequence of a geometric vanishing theorem for holomorphic Yukawa couplings on complete-intersection CY manifolds~\cite{Blesneag:2021wdf,Blesneag:2016yag, Anderson:2022kgk}. 

The texture of the up-Yukawa matrix has rank at most two and, for generic non-zero values of the $\lambda_i$, rank two. Thus one up-type quark remains massless at this level. 
As it stands, the model is unlikely to provide a realistic description of fermion masses. In particular, the down-quark and charged-lepton Yukawa matrices vanish at the perturbative cubic level. They may receive non-perturbative contributions, but reproducing the observed third-family masses entirely from effects that are parametrically suppressed may be challenging. The rank-two structure of $Y^U$ is potentially less problematic. A suppressed correction can lift the vanishing eigenvalue and thereby generate a hierarchically small first-generation mass. In any case, as discussed in the Introduction, obtaining a fully realistic model is not our primary aim here. Rather, our objective is to provide a proof of concept that physical Yukawa couplings can be computed explicitly in heterotic compactifications of this type.

For the present model, we focus on the up-quark sector. The relevant matter-field kinetic terms are
\begin{equation}
K_{\rm matter} = K^Q_{I\bar J}Q^I\bar Q^{\bar J} + K^U_{I\bar J}U^I\bar U^{\bar J} + \hat V^{-1/3}k\,\caH^u\bar{\caH}^u +\cdots \; .
\end{equation}
The $S(U(1)^5)$ charges restrict the quark K\"ahler metrics to the block-diagonal form
\begin{equation}\label{Kstruct_sec2}
    K^Q=\hat{V}^{-\frac{1}{3}}\begin{pNiceArray}{ccc}
        \Block{2-2} {~~\cK^Q}  & &0\\
        & & 0\\
        0&0&k^Q
        \end{pNiceArray}\;,\qquad
    K^U=\hat{V}^{-\frac{1}{3}}\begin{pNiceArray}{ccc}
        \Block{2-2} {~~\cK^U}  & &0\\
        & & 0\\
        0&0&k^U
        \end{pNiceArray}.\;
\end{equation}  
where $k,k^Q,k^U\in\mathbb{R}_{>0}$, while $\cK^Q$ and $\cK^U$ are positive-definite Hermitian $2\times2$ matrices. The non-diagonal $2\times2$ blocks are allowed because the first two fields in each of the $Q$ and $U$ sectors carry identical $S(U(1)^5)$ charges, whereas fields with different charges cannot mix in the kinetic terms. 
We have displayed explicitly the universal factor $\hat V^{-1/3}$, which gives the dependence of the matter-field K\"ahler metrics on the overall CY volume. For the present model, the slope-zero conditions fix the ratios of the K\"ahler moduli, leaving only the overall volume modulus. Consequently, after extracting the factor $\hat V^{-1/3}$, the quantities $k,k^Q,k^U,\cK^Q,\cK^U$ are independent of the remaining K\"ahler modulus, although they can still depend on the complex structure moduli.

After canonically normalising the kinetic terms, Eqs.~\eqref{Kdiag} and~\eqref{Yukphys} give the physical up-type Yukawa matrix
\begin{equation}\label{Lphys}
Y_{\rm phys}^U =  \left(\begin{array}{ccc}
        0 & 0& a_1 \\
        0 & 0& a_2 \\
        b_1&b_2&0
    \end{array} \right)\;,\qquad
\begin{pNiceArray}{c}a_1\\a_2\end{pNiceArray}=\frac{1}{\sqrt{s\,k\,k^U}}\cP^Q \begin{pNiceArray}{c}\lambda_1\\ \lambda_2\end{pNiceArray}\;,\qquad 
 \begin{pNiceArray}{c}b_1\\b_2\end{pNiceArray} =\frac{1}{\sqrt{s\,k\,k^Q}}\cP^U \begin{pNiceArray}{c}\lambda_3\\\lambda_4\end{pNiceArray}\;.
\end{equation}
Here $s$ denotes the dilaton, while $\cP^Q$ and $\cP^U$ canonically normalise the two-dimensional charge-degenerate sectors and satisfy
\begin{equation}\label{KP}
\cP^Q\cK^Q{\cP^Q}^\dagger=\mathbbm{1}_2\;,\qquad \cP^U\cK^U{\cP^U}^\dagger=\mathbbm{1}_2\;.
\end{equation}
The dependence on the overall CY volume cancels in the physical Yukawa couplings. Indeed, the factor $e^{K/2}$ appearing in the conversion from holomorphic to physical Yukawa couplings scales as $\hat V^{-1/2}$, while canonical normalisation of the three matter fields, whose K\"ahler metrics each scale as $\hat V^{-1/3}$, contributes an overall factor $\hat V^{1/2}$. The physical Yukawa couplings are therefore independent of $\hat V$. Since the overall volume is the only unfixed K\"ahler modulus in the present model, $Y_{\rm phys}^U$ is independent of the K\"ahler moduli altogether, although it retains a non-trivial dependence on the complex structure moduli.

\subsubsection{Reference quantities}
To calculate the physical up-quark Yukawa couplings we require reference quantities for the metric, the relevant bundle metrics and the bundle-valued forms. The reference metric has been given above in \eqref{gref}. 

The calculation requires reference metrics for the line bundles $L_2$, $L_5$, associated with the quarks $Q^I$ and $U^I$, and for $L_2^*\otimes L_5^*$, associated with the up-Higgs $\caH^u$. Following Eqs.~\eqref{HrefTQ} and \eqref{L1}, these reference bundle metrics are explicitly given by
\begin{equation} \label{model1Href}   H_{e_2}^\rf=\kappa_1\kappa_2^3\kappa_3^{-2}\kappa_4^{-2}\;,\qquad
    H_{e_5}^\rf=\kappa_1^{-1}\kappa_2^{-1}\kappa_4^2\;,\qquad
    H_{-e_2-e_5}^\rf=\frac{1}{H_{e_2}^\rf H_{e_5}^\rf}\; ,
\end{equation}
such that $H_{e_2}^\rf H_{e_5}^\rf H_{-e_2-e_5}^\rf=1$. We have outlined in Section~\ref{sec:bundlemetric} the general procedure for how such reference bundle metrics can be used to calculate the associated HYM bundle metrics $H_{e_2}$, $H_{e_5}$ and $H_{-e_2-e_5}$. These HYM bundle metrics must also satisfy $H_{e_2}H_{e_5}H_{-e_2-e_5}=1$ and this identity can be used to check the quality of the numerical approximation.

Finally, we require reference bundle-valued $(0,1)$-forms representing the cohomology classes associated with the matter fields entering the up-quark Yukawa couplings. For later convenience, we introduce the standard homogeneous one-forms on the four $\mathbb{P}^1$ factors,
\begin{equation}
\mu_i = \epsilon_{ab}x_{i,a}\,\dd x_{i,b} = x_{i,0}\,\dd x_{i,1} - x_{i,1}\,\dd x_{i,0}~,
\qquad
\bar\mu_i = \bar x_{i,0}\,\dd\bar x_{i,1} - \bar x_{i,1}\,\dd\bar x_{i,0}~,
\end{equation}
together with $\kappa_i=|x_{i,0}|^2+|x_{i,1}|^2$. On the affine patch $x_{i,0}=1$, these reduce to $\kappa_i=1+|z_i|^2$ and $\bar\mu_i=\dd\bar z_i$.

Three of the required cohomology classes admit representatives obtained by restricting ambient-space harmonic forms to $X$. We choose
\begin{align}
\nu_{\caH^u}^\rf &= \kappa_3^{-2}x_{2,0}x_{2,1}\,\bar\mu_3~,\\
\nu_{U^3}^\rf &= \kappa_4^{-2} \left(x_{2,0}x_{1,1}-x_{2,1}x_{1,0}\right)\bar\mu_4~,\\
\nu_{Q^3}^\rf &= \kappa_4^{-2} \left(x_{2,0}x_{1,1}+x_{2,1}x_{1,0}\right)\bar\mu_4 ~.
\end{align}
These forms are $\bar\partial$-closed already on the ambient space and therefore remain closed upon restriction to the CY hypersurface. They are not, in general, harmonic with respect to the Ricci-flat metric on $X$.

The remaining four cohomology classes do not admit ambient-space $\bar\partial$-closed representatives of this form. Instead, we choose ambient $(0,1)$-forms satisfying
\begin{align}
\bar{\partial}\nu_{U^1}^\rf &= p\,\kappa_1^{-3}\kappa_2^{-5} \left( \bar x_{1,0}\bar x_{2,0}^3 +\bar x_{1,1}\bar x_{2,1}^3 \right) \bar\mu_1\wedge\bar\mu_2~,\\
\bar{\partial}\nu_{U^2}^\rf &= p\,\kappa_1^{-3}\kappa_2^{-5} \left( \bar x_{1,0}\bar x_{2,1}^2\bar x_{2,0} +\bar x_{1,1}\bar x_{2,1}\bar x_{2,0}^2 \right) \bar\mu_1\wedge\bar\mu_2~, \\
\bar{\partial}\nu_{Q^1}^\rf &= p\,\kappa_1^{-3}\kappa_2^{-5} \left( -\bar x_{1,0}\bar x_{2,0}^3 + \bar x_{1,1}\bar x_{2,1}^3 \right) \bar\mu_1\wedge\bar\mu_2~,\\
\bar{\partial}\nu_{Q^2}^\rf &= p\,\kappa_1^{-3}\kappa_2^{-5} \left( -\bar x_{1,0}\bar x_{2,1}^2\bar x_{2,0} + \bar x_{1,1}\bar x_{2,1}\bar x_{2,0}^2 \right)\bar\mu_1\wedge\bar\mu_2~.
\end{align}
Since $p=0$ on $X$, their restrictions to the CY are $\bar\partial$-closed and hence provide representatives of the required cohomology classes.
These four reference forms can be treated uniformly. For each case, write the anti-holomorphic polynomial appearing on the right-hand side above as
\begin{equation}
\rho = r_0(\bar x_2)\,\bar x_{1,0} + r_1(\bar x_2)\,\bar x_{1,1}~,
\end{equation}
and expand the defining polynomial with respect to the homogeneous coordinates of the first $\mathbb{P}^1$ factor as
\begin{equation}
p = p_0(x_2,x_3,x_4)\,x_{1,0}^2 + p_1(x_2,x_3,x_4)\,x_{1,0}x_{1,1} + p_2(x_2,x_3,x_4)\,x_{1,1}^2~.
\end{equation}
Define
\begin{align}
\mathcal R~=~& -\frac{1}{2}(p_1r_0+p_2r_1) |x_{1,0}|^2\bar x_{1,0} + p_0r_0|x_{1,0}|^2\bar x_{1,1} + \frac{1}{2}p_0r_1x_{1,0}\bar x_{1,1}^2\nn\\
&-\frac{1}{2}p_2r_0\bar x_{1,0}^2x_{1,1} - p_2r_1\bar x_{1,0}|x_{1,1}|^2 + \frac{1}{2}(p_0r_0+p_1r_1) \bar x_{1,1}|x_{1,1}|^2 .
\end{align}
A reference form solving the corresponding ambient-space equation is then
\begin{equation}
\nu^\rf = \kappa_1^{-2}\kappa_2^{-5}\, \mathcal R\,\bar\mu_2.
\end{equation}

Using the method described in Section~\ref{sec:forms} we then compute the harmonic forms $\nu_I^r$ in the same cohomology classes as these reference forms.

In our numerical implementation, a total of $11$ neural networks are trained to compute the quantities entering the physical up-quark Yukawa couplings: one for the Ricci-flat metric, three for the HYM bundle metrics associated with \eqref{model1Href}, and seven for the harmonic representatives of the relevant matter-field cohomology classes.

\subsection{Point sampling and Monte Carlo integration}

We sample and weight points using the prescription outlined in Section~\ref{sec:point-sampling}, choosing the three line bundles
\begin{equation}
    \mathcal{O}_X(1,1,0,0)\;,\qquad \mathcal{O}_X(0,1,1,0)\;,\qquad \mathcal{O}_X(0,0,1,1)\;.
\end{equation}
These satisfy the non-degeneracy condition discussed in Section~\ref{sec:constraintscoverage}. From Eq.~\eqref{eq:sampling-measure}, the resulting sampling measure is
\begin{equation}
    \dd A=\frac{1}{8}(J_1+J_2)\wedge(J_2+J_3)\wedge(J_3+J_4)=\frac{1}{8\cdot3!}(J_1+J_2+J_3+J_4)^3\;.
\end{equation}
Hence, for the choice of equal K\"ahler parameters required by the slope-zero conditions of this model, the sampling measure coincides with the normalised volume form of the reference metric.

The common zero locus of three generic random sections of these line bundles defines a one-dimensional subvariety of the ambient space, which intersects the CY hypersurface $X$ in eight points. Since each section is a bilinear form in the homogeneous coordinates of two adjacent projective factors, the three equations can be solved successively, parametrising this curve in terms of the homogeneous coordinates of one of the projective factors. Substituting this parametrisation into the defining polynomial of $X$ reduces the sampling problem to finding the roots of a homogeneous polynomial of degree eight in two variables.

For numerical accuracy, we solve this polynomial initially in double precision using the numerical root-finding algorithms implemented in \texttt{JAX}, and subsequently refine the roots using the arbitrary-precision numerical library \texttt{gmpy2}. This procedure allows us to obtain the sampled points to machine precision with little computational overhead.
This sampling procedure leads to significantly smaller variations in the importance weights compared to previous implementations, thereby improving the statistical accuracy of the Monte Carlo integrals considered here. 
The absence of degeneracies in the new sampling measure ensures that the importance weights are bounded on a smooth CY manifold, in agreement with the numerical results.

All networks were trained on the same sample of $3\times10^5$ points. Validation of the trained networks and evaluation of the final integrals were performed using an independent sample of $10^6$ points.

\subsection{Training of neural networks}
We used neural networks of depth 4 and width 128, following the architecture described in Section~\ref{sec:cicynns}. For the real-valued functions, the output dimension is 1, while for the bundle-valued sections we use a set of globally generating sections, as detailed in Section~\ref{sec:bundlenns}. For the embedding of the projective manifold, we used $\dim(r_{\rm tot})=(2^2)^4=256$, corresponding to the tensor product construction in Eq.~\eqref{eq:projective-product-embedding}, or equivalently to the line bundle $\mathcal O_{\mathcal A}(1,1,1,1)$. We also experimented with the concatenation of the invariant vectors associated with the individual projective factors, but observed marginally inferior results at approximately equivalent training cost. An embedding of this dimensionality is not strictly necessary, but as it did not appreciably affect training time, we used the tensor product construction. The performance of the trained networks is summarised in Table~\ref{tab:nn_errors}, along with the relevant hyperparameters.

Results also demonstrate stability against the choice of network architecture. We experimented with different activation functions and architectures; we achieved mildly more stable results with a log output/quadratic activation architecture (for all functions/sections) compared to a pure GELU architecture. The results presented here use networks of depth 4; depth 5 networks produced qualitatively and quantitatively similar results, while lowering the validation error at a higher computational expense.

\begin{table}[h!]
    \centering
    \resizebox{\textwidth}{!}{%
    \begin{tabular}{|c|c|ccc|ccccccc|}
        \hline
        & \multicolumn{1}{c|}{$\mathcal{L}_{\text{MA}}$} & \multicolumn{3}{c|}{$M_{\text{HYM}}$} & \multicolumn{7}{c|}{$M_{\Delta}$} \\ \cline{2-12}
        \begin{tabular}{@{}c@{}}\textbf{Mean} \\ \textbf{Quantity}\end{tabular} & $\phi$ & $\beta_1$ & $\beta_2$ & $\beta_3$ & $\nu_H$ & $\nu_{Q1}$ & $\nu_{Q2}$ & $\nu_{Q3}$ & $\nu_{U1}$ & $\nu_{U2}$ & $\nu_{U3}$ \\ \hline \hline
        \textbf{Value} & $ 0.015$ & $ 0.03$ & $ 0.06$ & $ 0.06$ & $ 0.08$ & $ 0.05$ & $ 0.05$ & $ 0.05$ & $ 0.07$ & $ 0.07$ & $ 0.09$ \\
        \textbf{Error} & $\pm$ 0.005 & $\pm 0.02$ & $\pm 0.02$ & $\pm 0.03$ & $\pm 0.02$ & $\pm 0.02$ & $\pm 0.02$ & $\pm 0.02$ & $\pm 0.02$ & $\pm 0.02$ & $\pm 0.03$ \\ \hline
    \end{tabular}
    }
    \caption{Summary of the validation errors for the 11 neural networks over the complex structure moduli range $\psi\in[-20,20]$. The measures used are the Monge--Amp\`ere loss $\mathscr L_{\rm MA}$ and the normalised residuals $M_{\rm HYM}$ and $M_\Delta$ associated with the HYM and harmonic form equations, respectively, as defined in Eqs.~\eqref{phiLoss}, \eqref{Mbeta} and~\eqref{Mnu}. For the latter two measures, a value of 1 corresponds to the reference quantity and a value of 0 to an exact solution of the corresponding equation. For the CY metric, the reference loss is typically $\mathscr L_{\rm MA}^\rf\simeq0.3$, so that the reported value corresponds to a normalised residual $M_{\rm MA}\simeq0.05$. Each neural network was trained for 20 epochs on CPUs using the Adam optimiser with hyperparameters $(\texttt{lr},\beta_1^{\rm ADAM},\beta_2^{\rm ADAM})=(10^{-4},0.99,0.999)$. This enabled the training of many networks in parallel with limited computational resources.}
    \label{tab:nn_errors}
\end{table}

The validation errors reported in Table~\ref{tab:nn_errors} quantify how well the learned geometric quantities satisfy their defining differential equations, with the residuals evaluated at sampled points on the manifold. They do not directly measure the errors in the geometric quantities themselves, nor do they translate directly into uncertainties in the physical Yukawa couplings. The latter are obtained from integrals involving the Ricci-flat metric, HYM bundle metrics and harmonic forms, so local approximation errors can be suppressed or partially cancel in the final results. Nevertheless, this does not guarantee that the errors in the Yukawa couplings are smaller than the corresponding equation residuals. We therefore assess the numerical uncertainty associated with the neural network approximations by examining the stability of the computed couplings under changes in random seeds, point sampling procedures and network architectures. Separately, the Monte Carlo integration introduces a statistical uncertainty, which can be estimated from the sample variance. The resulting error estimates, incorporating both sources of uncertainty, are illustrated in Figs.~\ref{fig:model1_psi_variation_F} and~\ref{fig:model1_psi_variation_Fs}.

We also checked whether the learned quantities respect the discrete symmetry $\Gamma$ of the tetra-quadric model. Although our network architectures ensure the correct transformation properties under projective coordinate rescalings, they do not automatically impose invariance or equivariance under the additional discrete group action. Since the defining geometry is $\Gamma$-invariant, the corresponding Ricci-flat metric and HYM bundle metrics are expected to respect this symmetry. For the metric potential $\phi$, we compared its values at points related by a symmetry transformation $g\in\Gamma$. The mean absolute deviation $|\phi(x)-\phi(g x)|$ was typically about $0.02\,\sigma_\phi$, where $\sigma_\phi$ denotes the standard deviation of $\phi$ over the manifold. This normalisation provides a measure of the discrepancy relative to the typical variation of the learned potential and is insensitive to its additive constant ambiguity. Similar checks were performed for the HYM corrections and harmonic form corrections, taking into account the appropriate transformation properties of the associated line bundles. The small observed discrepancies provide an additional consistency check of the learned solutions, independent of their differential equation residuals.

\subsection{Physical Yukawa couplings}

\subsubsection{Holomorphic Yukawa couplings}

As discussed earlier, the holomorphic Yukawa couplings $Y^U$ depend only on the cohomology classes of the forms $\nu$, rather than on the particular representatives chosen. Hence, they can be evaluated directly using the reference forms $\nu^\rf$, without training the neural networks. Comparing these results with those obtained using the numerically determined harmonic forms provides a consistency check of our numerical implementation. In this particular model, we can establish a stronger result: with our choice of cohomology representatives and normalisation of $\Omega$, the holomorphic Yukawa couplings are independent of the complex structure parameters.
Amending the argument of Ref.~\cite{Blesneag:2016yag}, as explained in Appendix~\ref{app:correctionholo}, we find
\begin{equation}\label{eq:model1_YU_analytic}
    Y^U=\frac{\pi^3}{6}\begin{pmatrix}
        0 & 0 & 0 \\
        0 & 0 & 1 \\
        0 & 1 & 0
    \end{pmatrix}\;.
\end{equation}
We verify this result numerically by evaluating the relevant top-form integrals using the Monte Carlo methods discussed in Section~\ref{sec:montecarlointegration}. We find excellent agreement with the analytical result $Y^U_{23}=Y^U_{32}=\pi^3/6\simeq5.1677$, with numerical deviations below $10^{-3}$ over the sampled smooth members of the family~\eqref{pdef} in the range $\psi\in[-100,100]$. The remaining entries are consistent with zero within the estimated Monte Carlo uncertainties. For randomly sampled complex structures, the maximum observed relative deviation in the non-zero entries increases only slightly, to approximately $4\times10^{-3}$. In all cases, the numerical results are consistent with the analytical result within the estimated Monte Carlo uncertainties.

We also observe numerical agreement with the analytical expression at parameter values for which the defining hypersurface is singular. These evaluations are useful as numerical checks, although the corresponding geometries lie outside the regime of smooth CY compactifications considered here.

The Monte Carlo uncertainties are estimated using the sample variance, as discussed in Section~\ref{sec:montecarlointegration}, and checked through independent evaluations with different random seeds.

\subsubsection{Moduli-dependent couplings}

While the holomorphic Yukawa couplings in this model are independent of the complex structure parameters, the matter-field K\"ahler metrics possess no such invariance. Together with the complex structure dependence of the normalisation factors in Eq.~\eqref{Yukphys}, this leads to a non-trivial moduli dependence of the physical Yukawa couplings.

\begin{figure}[h!]
    \centering
    \begin{minipage}{0.75\textwidth}
        \centering
        \includegraphics[width=\textwidth]{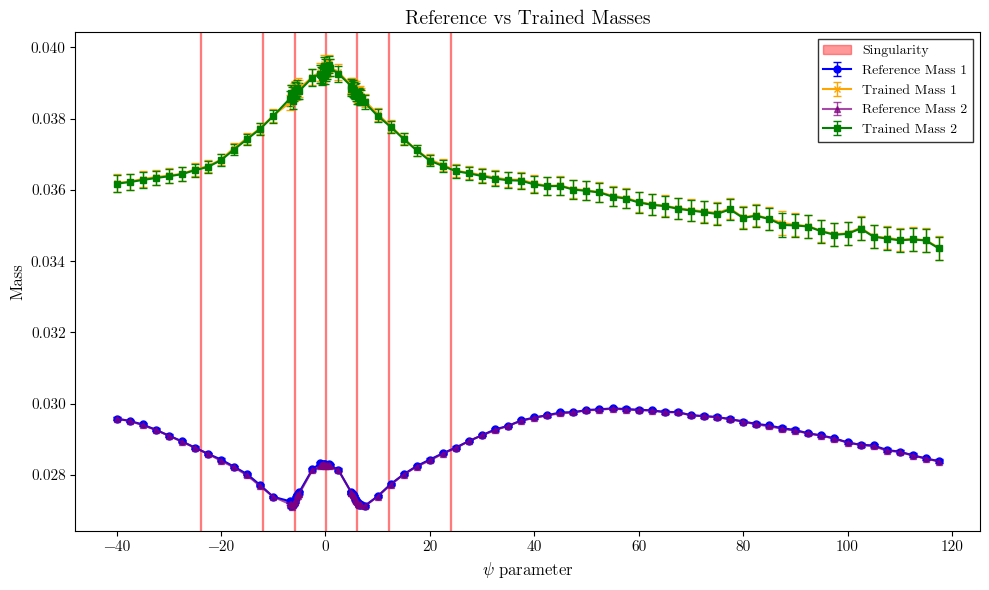}

        \smallskip
        \textbf{(a)} Using the parameter $\psi$.
    \end{minipage}

    \medskip

    \begin{minipage}{0.75\textwidth}
        \centering
        \includegraphics[width=\textwidth]{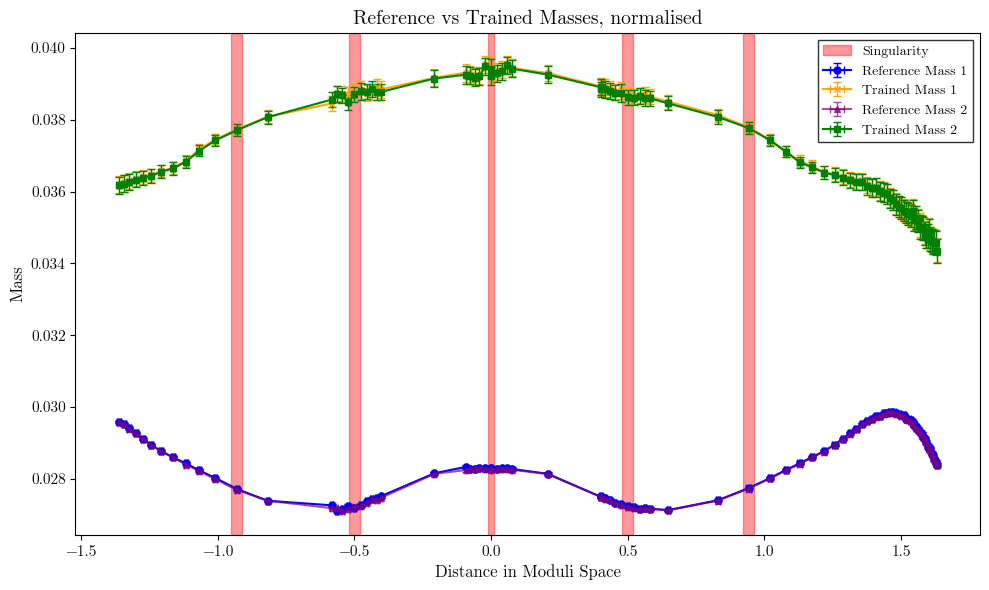}

        \smallskip
        \textbf{(b)} Using the canonically normalised coordinate $\tilde{\psi}$.
    \end{minipage}

\caption{Variation of the two non-zero physical up-type Yukawa singular values along the family $\mathcal F$ defined in Eq.~\eqref{pdef}, with $\psi_0=2$. We compare the results obtained using the reference geometric quantities with those obtained from the trained neural networks. The upper panel shows the variation against the polynomial parameter $\psi$, while the lower panel uses the canonically normalised coordinate $\tilde{\psi}$, which measures signed length along the trajectory in complex structure moduli space. We sampled more densely near $\psi=0,\pm6$, where the defining hypersurface becomes singular. Although the couplings exhibit non-trivial variation in these regions, no divergent behaviour is apparent. The singular parameter values $\psi=0,\pm6,\pm8,\pm12,\pm24$ are indicated in red.}
    \label{fig:model1_psi_variation_F}
\end{figure}

The polynomial parameters $\psi$ and $\psi_s$ provide convenient coordinates along the families considered below, but do not themselves measure distances in complex structure moduli space. Using the methods described in Section~\ref{sec:modulispacesofcys}, we evaluate the Weil--Petersson metric along these trajectories and introduce canonically normalised coordinates. For the real trajectory parameterised by $\psi$, the induced metric and coordinate satisfy $\dd\tilde{\psi}^{\,2}=g_{\psi\psi}\dd\psi^2$, $g_{\psi\psi}=2G_{\psi\bar\psi}$, with an analogous definition for $\tilde{\psi}_s$ along the split family. These coordinates measure lengths along the chosen trajectories, rather than geodesic distances in the full complex structure moduli space. They are defined on the smooth portions of the respective families.

We first consider the one-parameter family obtained from $\mathcal F(\psi_0,\psi)$ by fixing $\psi_0=2$ and varying $\psi$ along the real line. The resulting variation of the physical Yukawa couplings is shown in Fig.~\ref{fig:model1_psi_variation_F}.

\begin{figure}[h!]
    \centering
    \begin{minipage}{0.75\textwidth}
        \centering
        \includegraphics[width=\textwidth]{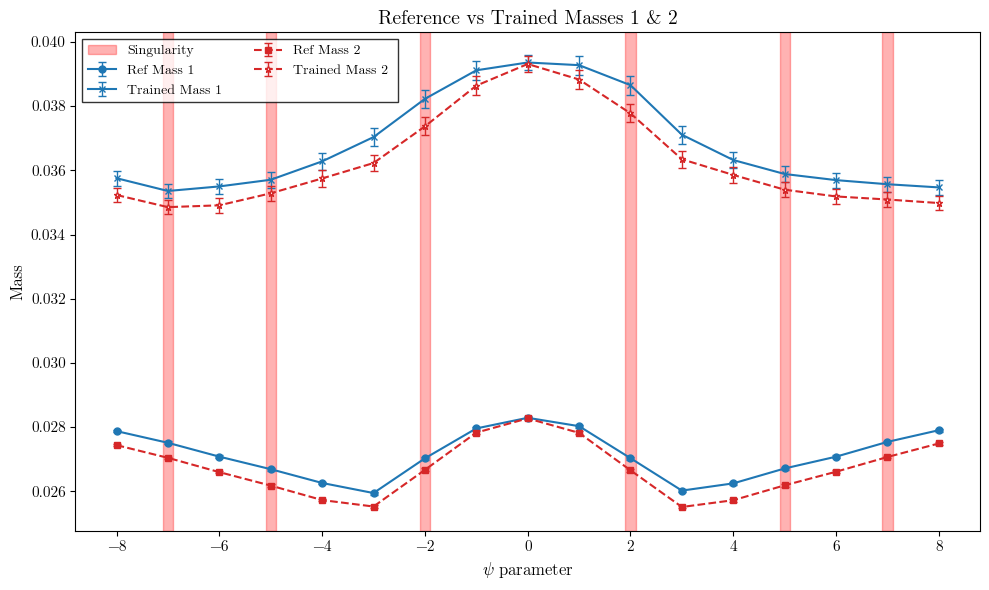}

        \smallskip
        \textbf{(a)} Using the parameter $\psi_s$.
    \end{minipage}

    \medskip

    \begin{minipage}{0.75\textwidth}
        \centering
        \includegraphics[width=\textwidth]{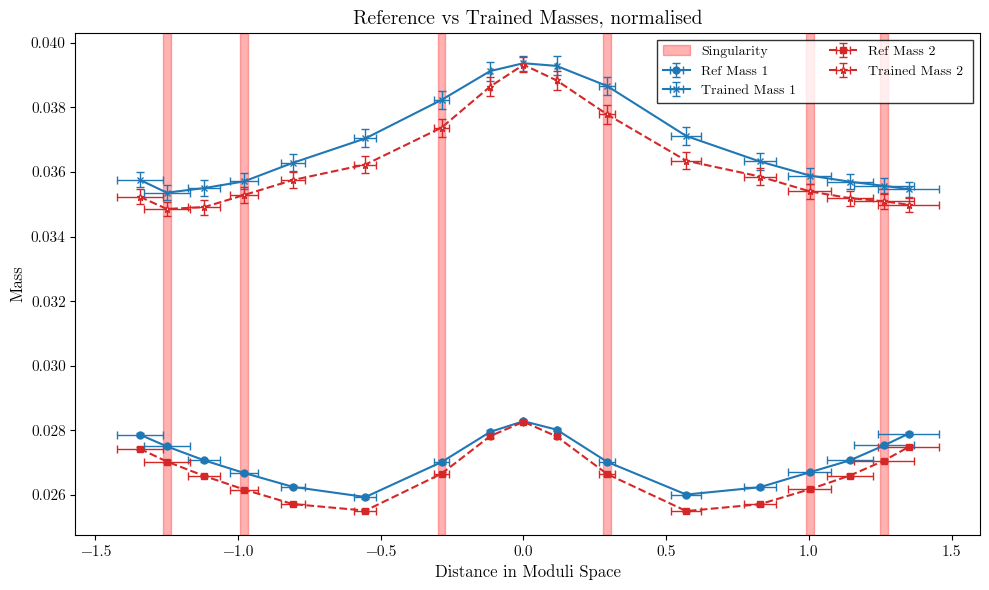}

        \smallskip
        \textbf{(b)} Using the canonically normalised coordinate $\tilde{\psi}_s$.
    \end{minipage}

    \caption{Variation of the physical Yukawa couplings along the split family $\mathcal F_s(\psi_0,\psi,\psi_s)$, with $\psi_0=2$ and $\psi=1$. The results are shown against the polynomial parameter $\psi_s$ in the upper panel and the canonically normalised coordinate $\tilde{\psi}_s$ in the lower panel. A mild hierarchy between the two non-zero physical Yukawa singular values develops as we deform away from $\psi_s=0$. Singular parameter values are indicated in red.}
    \label{fig:model1_psi_variation_Fs}
\end{figure}

For this symmetric family, the two non-zero singular values of the physical up-type Yukawa matrix~\eqref{Lphys}, corresponding to the two massive up-type quarks at this level, are degenerate. This degeneracy can be lifted by deforming along a different direction in complex structure moduli space. We therefore consider the family $\mathcal F_s$ defined in Eq.~\eqref{eq:Fprime_def}. Fixing $\psi_0=2$ and $\psi=1$, we vary $\psi_s$. This induces a mild hierarchy between the two non-zero singular values, as shown in Fig.~\ref{fig:model1_psi_variation_Fs}.

\begin{figure}[h]
    \centering
    \includegraphics[width=0.75\textwidth]{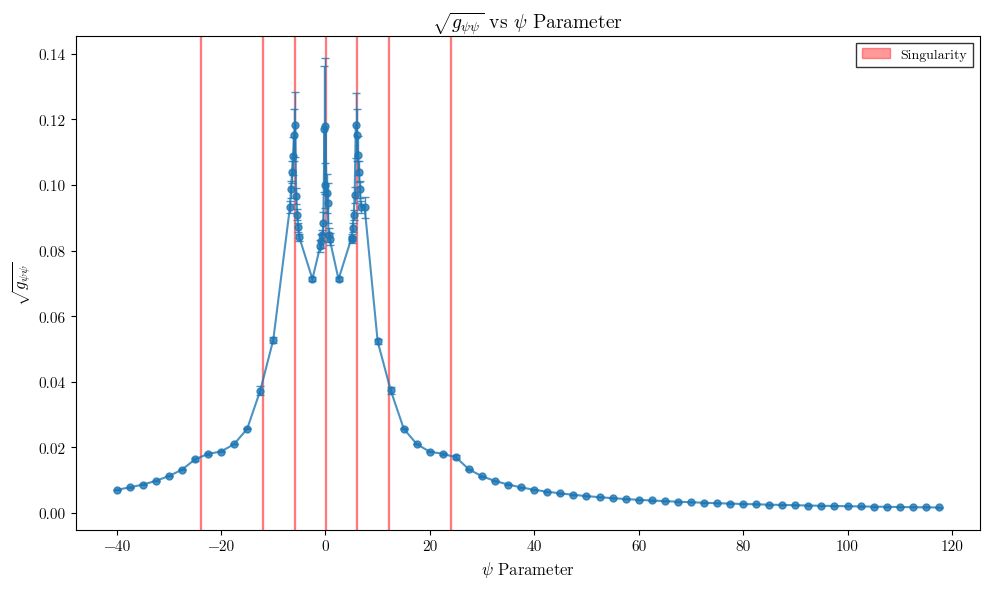}
    \caption{Behaviour of the Weil--Petersson-induced coordinate $\tilde{\psi}$ along the real parameter $\psi$. The derivative $\dd\tilde{\psi}/\dd\psi=\sqrt{g_{\psi\psi}}$ becomes large near certain singular members of the family, leading to substantial stretching of the coordinate. Singular parameter values are indicated in red.}
    \label{fig:model1_canonical_norm}
\end{figure}

For the family $\mathcal F$ with $\psi_0=2$, the defining hypersurface becomes singular at $\psi=0,\pm6,\pm8,\pm12,\pm24$. The behaviour of the Weil--Petersson metric can change significantly near these degenerations, as illustrated in Fig.~\ref{fig:model1_canonical_norm}. The numerical estimates of the metric also become more sensitive near certain singular parameter values. In particular, the relationship between the polynomial parameter $\psi$ and the canonically normalised coordinate $\tilde{\psi}$ can exhibit substantial stretching.
Over the range explored, the accumulated variation of the canonically normalised coordinate is of order unity. Although the split deformation lifts the degeneracy of the two non-zero physical Yukawa singular values, the resulting hierarchy remains mild, with their ratio typically close to unity, for example approximately $0.9$. Within the trajectories considered, this behaviour is stable against changes in the point sampling procedure and retraining of the neural networks.

We also explored the dependence of the Yukawa couplings on more general complex structure deformations by randomly sampling the coefficients of the defining polynomial. Since computing the fully trained physical Yukawa couplings at each sampled point is computationally expensive, we first considered approximate couplings obtained from the reference geometric quantities. However, the large variation in the moduli-space importance weights led to a high-variance estimator, preventing reliable conclusions about the distribution of Yukawa couplings. We additionally performed the full neural network calculation at 20 randomly selected complex structures, but the available statistics were insufficient to establish a systematic difference from the results obtained along the family $\mathcal F(\psi_0,\psi)$.

\section{Conclusion and outlook}\label{sec:conclusion}

In Section~\ref{sec:model1}, we presented a detailed computation of physical Yukawa couplings, including the necessary K\"ahler metric factors, for a heterotic string model with non-standard embedding, building on the proof-of-principle calculation in Ref.~\cite{Constantin:2024yxh}. This represents a concrete step towards deriving the parameters of the low-energy effective theory directly from a candidate fundamental theory. Our numerical methods allow exploration of the complex structure moduli space of these compactifications and yield the physical Yukawa couplings to an estimated relative precision of approximately 2\%. As discussed in the Introduction, these are tree-level Yukawa couplings at the compactification scale. A full phenomenological treatment would need to include quantum corrections, renormalisation group running and supersymmetry breaking effects, as well as a mechanism for moduli stabilisation to determine the compactification geometry.

While the specific model studied serves as a proof of principle, achieving realistic phenomenology remains a challenge. We explored the dependence of the physical Yukawa couplings on complex structure moduli, but found only modest hierarchies between the non-zero up-type Yukawa couplings in the regions considered. In this particular model, the holomorphic Yukawa couplings are independent of complex structure, with the chosen normalisation, so the observed variation of the physical Yukawa couplings arises from the canonical normalisation factors. Using the Weil--Petersson metric, we were able to measure distances along trajectories in moduli space in a geometrically meaningful way. We also explored random sampling of complex structure moduli space using importance weights, although the large variance of these weights prevented reliable conclusions about the distribution of Yukawa couplings. We verified analytically and numerically the complex structure independence of the holomorphic Yukawa couplings in this model. Additionally, we extended the Shiffman--Zelditch point sampling framework to suitable combinations of line bundles and derived conditions for avoiding degeneracies in the resulting sampling measures.

The methods developed in this paper apply to a broad class of CY manifolds, including the CICYs studied here and potentially hypersurfaces in toric varieties~\cite{He:2013ofa}. While we focused on vector bundles constructed as sums of line bundles for technical simplicity---a choice applicable to large classes of known models with standard model-like spectra---a generalisation to bundles with non-Abelian structure groups is feasible and desirable. With suitable modifications, these techniques might also be adapted to calculate physical Yukawa couplings in F-theory compactifications~\cite{Braun:2017feb,Braun:2018ovc}.

Further work could focus on improving the exploration of the moduli space. More sophisticated optimisation algorithms or high-dimensional search strategies might uncover regions exhibiting stronger hierarchies than those found here. Developing improved Monte Carlo sampling techniques, perhaps incorporating the reference Yukawa couplings as computationally inexpensive approximations to guide the exploration, could provide better statistical insights into the distribution of couplings.

Developing these techniques further opens the possibility of calculating fermion masses across large classes of string models and systematically searching for phenomenologically viable examples. Complementary work from the perspective of four-dimensional effective field theory, including non-Abelian extensions of heterotic line-bundle models, has already led to the identification of models in which the observed quark and charged-lepton masses and quark mixing parameters can all be reproduced~\cite{Constantin:2024fn,Constantin:2025flavour}. Together, these developments bring string phenomenology closer than ever to a realistic description of particle physics, with moduli stabilisation remaining the decisive challenge in turning phenomenologically viable models into genuine predictions.

\section*{Acknowledgements}
AC's work is supported by the Royal Society grant DHF/R1/231142. CSFT was supported by the Gould-Watson Scholarship at the University of Oxford. TRH is supported by the National Science Foundation under Cooperative Agreement PHY-2019786 (The NSF AI Institute for Artificial Intelligence and Fundamental Interactions, http://iaifi.org/). AL acknowledges support by the STFC consolidated grant ST/X000761/1. BO is supported in part by both the research grant DOE No.~DESC0007901 and SAS Account 020-0188-2-010202-6603-0338. 

The authors would like to thank Fabian Ruehle for support with {\sf cymetric}, Jonathan Patterson for assistance with the Oxford Theoretical Physics computing cluster Hydra, and Russell Jones for general technical support. BO would like to acknowledge the hospitality of the CCPP at New York University, where his contribution to this work was carried out.

While preparing the final version of this paper, we became aware of recent work by Chervonyi, Ruehle and Tomasev, carried out at Google DeepMind, which extends the methods discussed here to systematic searches across the existing databases of heterotic line bundle models and significantly advances the computation of physical Yukawa couplings and fermion masses~\cite{Chervonyi:2026tjx, Chervonyi:2026rxa}.

\appendix
\section{Dimensional reduction and group-theoretic factors}

\subsection{Dimensional reduction and Yukawa couplings}\label{app:reduction}

We now consider the dimensional reduction of the terms in the ten-dimensional heterotic action which are relevant for the matter-field kinetic terms and Yukawa couplings. Throughout this section, the compactification manifold is a Calabi--Yau threefold $X$. We use $M,N,\ldots$ for ten-dimensional spacetime indices, $\mu,\nu,\ldots$ for four-dimensional spacetime indices and $\alpha,\beta,\gamma,\ldots=1,2,3$ for holomorphic coordinate indices on $X$.

In four-dimensional $N=1$ supergravity, we use $\Phi^A=(\varphi^A,\psi^A)$ to denote the chiral multiplets, where $\varphi^A$ are complex scalars and $\psi^A$ their left-handed Weyl-fermion partners. The four-dimensional chiral multiplets are labelled by indices $A,B,\ldots$ and, in the heterotic compactifications considered here, they include both the moduli multiplets and the charged matter multiplets $C_r^I=(c_r^I,\psi_r^I)$. The latter arise from massless zero modes of the ten-dimensional gauge multiplet and are associated with bundle-valued harmonic $(0,1)$-forms on the Calabi--Yau manifold.

In reduced Planck units, the terms in the four-dimensional $N=1$ supergravity action relevant for physical Yukawa couplings are
\begin{equation}\label{eqn:4DQuants}
\frac{\mathcal{L}}{\sqrt{-g_4}} = -\mathcal{K}_{A\bar B} \partial_\mu\varphi^A\partial^\mu\bar{\varphi}^{\bar B} -i\mathcal{K}_{A\bar B} \bar{\psi}^{\bar B}\bar{\sigma}^\mu\widetilde{\mathcal D}_\mu\psi^A -\left[ \frac{1}{2}e^{\mathcal K/2} \psi^A\psi^B\mathcal D_A D_BW +{\rm h.c.} \right] +\cdots ,
\end{equation}
where $\mathcal{K}_{A\bar B}=\partial_A\partial_{\bar B}\mathcal K$ is the K\"ahler metric on the space of chiral fields and $\widetilde{\mathcal D}_\mu$ denotes the supergravity covariant derivative acting on the chiral fermions, including the spacetime, gauge and K\"ahler connection terms. Here $D_AW=\partial_AW+\mathcal K_AW$ and $\mathcal D_A D_BW$ is its K\"ahler- and field-space-covariant derivative. When restoring gravitational units for the dimensionless chiral fields, the component Lagrangian in Eq.~\eqref{eqn:4DQuants} carries an overall factor $1/\kappa_4^2$. For the calculation of matter Yukawa couplings below, we specialise this general expression to the charged matter multiplets $C_r^I$, while the moduli are treated as background fields whose values determine the effective couplings and matter-field K\"ahler metrics. The representation labels $r,s,t$ are suppressed wherever this does not lead to ambiguity.

The matter kinetic terms and Yukawa interactions can be obtained by reducing, respectively, the Yang--Mills term and the fermionic term of the ten-dimensional heterotic action. The relevant terms have the schematic form
\begin{equation}\label{eqn:10DQuants}
S\supset \frac{1}{2\kappa_{10}^2} \int d^{10}x\,\sqrt{-g}\,e^{-2\hat\phi} \left[ -\frac{\alpha'}{4}\operatorname{tr}(F_{MN}F^{MN}) -\frac{\alpha'}{2} \operatorname{tr}\!\left(\bar\chi\Gamma^M D_M\chi\right) \right],
\end{equation}
where $\operatorname{tr}$ denotes the invariant gauge-algebra pairing in the adjoint, with the generator normalisation used in Appendix~\ref{app:groupFactor} (on anti-Hermitian generators, the positive pairing is minus the ordinary adjoint matrix trace), and $\chi$ is the ten-dimensional Majorana--Weyl gaugino satisfying $\bar\chi=\chi^T\mathcal C$, where $\bar\chi=\chi^\dagger\Gamma^0$ and $\mathcal C$ is the charge-conjugation matrix. The gauge-covariant derivative is
\begin{equation}
D_M\chi=\nabla_M\chi+[A_M,\chi]~,
\end{equation}
so that
\begin{equation}
\operatorname{tr}\!\left(\bar\chi\Gamma^M D_M\chi\right) = \operatorname{tr}\!\left(\bar\chi\Gamma^M\nabla_M\chi\right) + \operatorname{tr}\!\left(\bar\chi\Gamma^M[A_M,\chi]\right)~.
\end{equation}
The first term gives the gaugino kinetic term, while the second is the gauge--gaugino interaction. The cubic interaction, with one insertion of a matter fluctuation of the internal gauge field and two gaugino zero modes, gives rise to the four-dimensional Yukawa couplings.

Taking the structure group of the bundle to be $H$, with commutant $G$ in $E_8$, we expand the fields around the background bundle connection $A^{(0)}$ as
\begin{align}
\hat\phi &=\phi(x)+\frac12\log\mathcal V~,\\
ds^2_{10} &=e^{2\phi}g^4_{\mu\nu}(x)\,dx^\mu dx^\nu +2g^6_{\alpha\bar\beta}(z,\bar z)\, dz^\alpha d\bar z^{\bar\beta}~,\\
A &=A^{(0)}+\delta A~,\qquad \delta A =c^I(x)\nu_{I\bar\alpha}(z,\bar z)\,d\bar z^{\bar\alpha}-{\rm h.c.}+\cdots~,\\
\chi&=e^{-\phi/2}\psi^I(x) \otimes\nu_{I\bar\alpha}(z,\bar z)\gamma^{\bar\alpha}\xi_++\text{Majorana conjugate}+\cdots~.
\end{align}
Here $\phi$ is the four-dimensional dilaton and $(c^I,\psi^I)$ are the components of the four-dimensional chiral multiplets $C^I$, $\nu_I$ are bundle-valued harmonic $(0,1)$-forms on $X$, and $\xi_\pm$ are the charge-conjugate covariantly constant spinors of opposite chirality on the Calabi--Yau manifold, with $\gamma^\alpha\xi_+=0$. The internal fermion zero mode is obtained from $\nu_I$ by Clifford multiplication. The factor $e^{-\phi/2}$ in the gaugino ansatz is fixed by requiring the four-dimensional fermion kinetic terms to be in Einstein frame with the metric ansatz above.

We define the dimensionless Calabi--Yau volume by
\begin{equation}\label{eqn:Vol}
\mathcal V =\frac{1}{6v}d_{ijk}t^it^jt^k =\frac{1}{v}\int_X \mathrm{vol}_6 =\frac{1}{3!v}\int_X J\wedge J\wedge J~.
\end{equation}
where $v$ is the fixed reference volume used to define dimensionless quantities and $V=\int_X\mathrm{vol}_6=v\mathcal V$. With these conventions,
\begin{equation}
\frac{1}{2\kappa_4^2} = \frac{v}{2\kappa_{10}^2}~.
\end{equation}

In what follows, we work in internal units in which the reference volume is set to unity, $v=1$, so that the dimensionless volume $\mathcal V$ coincides numerically with $V$.

We first consider the matter-field kinetic terms, which arise from the ten-dimensional Yang--Mills term. Substituting the zero-mode expansion
\begin{equation}
\delta A_{\bar\alpha} = c^I(x)\nu_{I\bar\alpha}(z,\bar z)
\end{equation}
into the mixed components of the field strength gives
\begin{equation}
F_{\mu\bar\alpha} = \mathcal D_\mu c^I\,\nu_{I\bar\alpha} +\cdots .
\end{equation}
Consequently, the part of the Yang--Mills term containing two four-dimensional derivatives takes the form
\begin{equation}
\operatorname{tr}(F_{MN}F^{MN}) \supset 4e^{-2\phi} \sum_{I,J} \zeta_r\, g_4^{\mu\nu} \mathcal D_\mu c^I \mathcal D_\nu\bar c^{\bar J}\, g_6^{\alpha\bar\beta} \nu_{I\bar\beta}^{a}\bar\nu_{J\alpha a},
\end{equation}
where the internal bundle components are expressed in a unitary frame and contracted with the fibre inner product, and we work within a fixed matter sector $r$ and $\zeta_r$ denotes the constant group-theoretic normalisation factor. With the generator normalisation adopted in Appendix~\ref{app:groupFactor},
\begin{equation}
\operatorname{Tr}(T_PT_Q^\dagger)=\frac12\delta_{PQ},
\end{equation}
where $P,Q$ label gauge generators. After contracting gauge indices, this gives $\zeta_r=1/2$ within each irreducible sector. Substituting this expression into the ten-dimensional action and performing the integral over $X$ gives
\begin{equation}
S_{\rm kin} = -\frac{\alpha'}{2\kappa_4^2} \frac{1}{\mathcal V} \int d^4x\,\sqrt{-g_4}\, \sum_{I,J} \zeta_r\, \mathcal D_\mu c^I \mathcal D^\mu\bar c^{\bar J} \int_X{\rm vol}_6\, g_6^{\alpha\bar\beta} \nu_{I\bar\beta}^{a}\bar\nu_{J\alpha a}.
\end{equation}
Comparing with the four-dimensional kinetic term, we identify the matter-field K\"ahler metric obtained directly from dimensional reduction as
\begin{equation}\label{eqn:MFM}
K^r_{I\bar J} = \frac{\alpha'}{2\mathcal V}\, \zeta_r \int_X \nu_I^r\wedge\bar{\star}_{\mathcal V_R}\nu_J^r~,
\end{equation}
where the overall factor $1/\kappa_4^2$ multiplying the four-dimensional matter component action has been kept outside the definition of $K^r_{I\bar J}$. Here $\bar{\star}_{\mathcal V_R}$ is the antilinear bundle-valued Hodge operator defined in the main text, with $\mathcal V_R$ the bundle associated with the GUT representation $R$ containing $r$.
In a holomorphic frame for the bundle, Eq.~\eqref{eqn:MFM} becomes
\begin{equation}
K^r_{I\bar J} = \frac{\alpha'}{2\mathcal V}\, \zeta_r \int_X \nu_I^{r,a}\wedge \star\!\left( H_{a\bar b}\bar\nu_J^{r,\bar b} \right)~,
\end{equation}
where $a,\bar b$ are bundle indices and $H_{a\bar b}$ is the Hermitian bundle metric.

We now turn to the holomorphic Yukawa couplings. Writing the cubic matter superpotential as $W_{\rm matter}=Y_{IJK}C^IC^JC^K/3!$, with the invariant gauge contractions understood, the cubic superpotential contribution to the four-dimensional supergravity interaction is
\begin{equation}\label{eqn:4DYuks}
-\frac12 e^{\mathcal K/2}\psi^I\psi^J\mathcal D_I D_JW+{\rm h.c.}\;\supset\;-\frac12 e^{\mathcal K_{\rm mod}/2}Y_{IJK}c^I\psi^J\psi^K+{\rm h.c.}~.
\end{equation}
Here $Y_{IJK}$ is the cubic superpotential coefficient in the four-dimensional field convention, while the physical Yukawa couplings are denoted by $\lambda_{IJK}$ after canonical normalisation. The geometric holomorphic Yukawa integral and the coefficient obtained from the dimensional reduction are distinguished below.

The corresponding interaction arises in ten dimensions from the gauge-field contribution to the gaugino covariant derivative,
\begin{equation}
\operatorname{tr}\!\left( \bar\chi\Gamma^M[\delta A_M,\chi] \right).
\end{equation}
Using the zero-mode expansions gives
\begin{align}
\operatorname{tr}\!\left( \bar\chi\Gamma^M[\delta A_M,\chi] \right) &\supset 2e^{-\phi}\sum_{I,J,K} \gamma_{IJK} \left( \psi^I c^J\psi^K \right) \nu_{I\bar\alpha} \nu_{J\bar\beta} \nu_{K\bar\gamma}\, \xi^\dagger_- \gamma^{\bar\alpha} \gamma^{\bar\beta} \gamma^{\bar\gamma} \xi_+ +{\rm h.c.}\\
&= 2e^{-\phi}\sum_{I,J,K} \gamma_{IJK} \left( \psi^I c^J\psi^K \right) \widetilde\Omega^{\bar\alpha\bar\beta\bar\gamma} \nu_{I\bar\alpha} \nu_{J\bar\beta} \nu_{K\bar\gamma} +{\rm h.c.},
\end{align}
where $\gamma_{IJK}$ is the coefficient of the ordered cubic trace in Appendix~\ref{app:groupFactor}. The adjoint cubic trace is antisymmetric, so the commutator gives twice the ordered trace, up to the overall sign convention for the invariant pairing, included in the common phase. $\widetilde\Omega^{\bar\alpha\bar\beta\bar\gamma}=g_6^{\delta\bar\alpha}g_6^{\epsilon\bar\beta}g_6^{\eta\bar\gamma}\widetilde\Omega_{\delta\epsilon\eta}$ denotes the raised-index components of the covariantly constant holomorphic three-form determined by the internal spinors. The factor $e^{-\phi}$ comes from the two gaugino zero modes and combines with the measure and dilaton factors $e^{4\phi}$ and $e^{-2\phi}$ to give the overall factor $e^{\phi}$ in the reduced interaction. The normalisation inherited from the covariantly constant spinor satisfies
\begin{equation}
J\wedge J\wedge J = \frac{3i}{4} \widetilde\Omega\wedge\overline{\widetilde\Omega}.
\end{equation}
Since
\begin{equation}
V = v\mathcal V = \frac1{3!}\int_XJ^3,
\end{equation}
it follows that
\begin{equation}
i\int_X \widetilde\Omega\wedge\overline{\widetilde\Omega} = 8V = 8v\mathcal V.
\end{equation}
By contrast, the holomorphic three-form $\Omega$ used in the four-dimensional superpotential is chosen independently of the K\"ahler moduli and satisfies
\begin{equation}
\kappa_Z = i\int_X\Omega\wedge\bar\Omega.
\end{equation}
Hence
\begin{equation}
\widetilde\Omega = 2\sqrt{\frac{2V}{\kappa_Z}}\, e^{i\theta}\Omega = 2\sqrt{\frac{2v\mathcal V}{\kappa_Z}}\, e^{i\theta}\Omega,
\end{equation}
where the phase $e^{i\theta}$ depends on conventions and does not affect physical Yukawa couplings. The conversion from the component contraction to the wedge-product expression also holds up to a convention-dependent overall phase. Substituting the relation between $\widetilde\Omega$ and $\Omega$ into the reduced gaugino interaction, in the zero-mode normalisation adopted above, gives
\begin{align}
S_{\rm Yuk} &\supset -\frac{\alpha'}{2\kappa_4^2} \sum_{I,J,K} \int d^4x\,\sqrt{-g_4}\, \frac{e^{\phi}}{\sqrt{\mathcal V\kappa_Z}}\, \left( \psi^I c^J\psi^K \right) \times \left[ 2\sqrt2\,\gamma_{IJK} \int_X \nu_I\wedge\nu_J\wedge\nu_K\wedge\Omega \right] +{\rm h.c.}\, . \label{eqn:reducedYukawa}
\end{align}
Here $\gamma_{IJK}$ is the ordered cubic trace coefficient with the representation labels suppressed, while the bundle indices of the three bundle-valued $(0,1)$-forms are contracted with the appropriate invariant map
\begin{equation}
\mathcal V_I\otimes\mathcal V_J\otimes\mathcal V_K \longrightarrow \mathcal O_X~.
\end{equation}
We denote the geometric holomorphic Yukawa integral on the upstairs manifold by
\begin{equation}
\Lambda^X_{IJK}=\int_X\nu_I\wedge\nu_J\wedge\nu_K\wedge\Omega~.
\end{equation}
For modes and a holomorphic three-form descending to $\hat X=X/\Gamma$, the corresponding downstairs integral used in the main text is $\Lambda_{IJK}=\Lambda^X_{IJK}/|\Gamma|$, with representation labels suppressed. It is therefore useful to define the holomorphic quantity appearing directly in the dimensional reduction on $X$ by
\begin{equation}\label{eqn:HolYuks}
\Lambda^{\rm DR}_{IJK} = 2\sqrt2\,\gamma_{IJK} \int_X \nu_I\wedge\nu_J\wedge\nu_K\wedge\Omega =2\sqrt2\,\gamma_{IJK}\Lambda^X_{IJK}~.
\end{equation}
In terms of this quantity, the four-dimensional interaction is
\begin{equation}
S_{\rm Yuk} \supset -\frac{\alpha'}{2\kappa_4^2} \int d^4x\,\sqrt{-g_4}\, \frac{e^{\phi}}{\sqrt{\mathcal V\kappa_Z}}\, \sum_{I,J,K}\Lambda^{\rm DR}_{IJK} \psi^I c^J\psi^K +{\rm h.c.}\, .
\end{equation}

The geometric integral $\Lambda^X_{IJK}$ and the coefficient $\Lambda^{\rm DR}_{IJK}$ are thus distinct. Matching the latter to $Y_{IJK}$ in Eq.~\eqref{eqn:4DYuks} requires a consistent choice of the overall four-dimensional field normalisations and the cubic-superpotential convention; the geometric integrals and numerical normalisation factors used in the subsequent calculation are retained here.

The dimensional reduction above may be carried out in a unitary frame for the gauge bundle, whereas the bundle-valued forms used in the cohomological description are most naturally expressed in a holomorphic frame. The two frames are related locally by a complex change of frame $h$, with unitary-frame components given by $\nu_{\rm u}^{c}=h_a{}^c\nu_{\rm hol}^{a}$. In a holomorphic frame, the corresponding Hermitian bundle metric can be written as
\begin{equation}
H_{a\bar b} = h_a{}^{c}\, \bar h_{\bar b}{}^{\bar d}\, \delta_{c\bar d}~,
\end{equation}
where $a,b,\ldots$ are bundle indices.

This change of frame explains the appearance of the Hermitian bundle metric in the matter-field K\"ahler metric. Once the bundle-valued $(0,1)$-forms $\nu_I$ are expressed in the holomorphic frame, however, the factors of $h$ are already incorporated into the representatives themselves and should not be written separately in the holomorphic Yukawa integral. In particular, the dependence of the matter-field metric on $H$ is genuine, whereas the holomorphic Yukawa coupling depends only on the holomorphic bundle structure and the corresponding Dolbeault cohomology classes, not on the choice of Hermitian bundle metric.

For line bundles, the Hermitian Yang--Mills metrics are determined only up to constant positive rescalings. Provided that the normalisations of the invariant bundle contractions entering the Yukawa couplings are transformed consistently, these rescalings cancel upon canonical normalisation of the four-dimensional matter fields. The physical Yukawa couplings are therefore independent of such choices of normalisation.

\section{Group-theoretic factors and constructing \texorpdfstring{$E_8$}{E8}}\label{app:groupFactor}

In this section, we explain the computation of the group-theoretic factors $\zeta_r$ and $\gamma_{IJK}$ that appear in the K\"ahler metric \eqref{eqn:MFM} and holomorphic Yukawa couplings \eqref{eqn:HolYuks}, respectively.
This requires an explicit construction of the $\mathfrak{e}_8$ Lie algebra and the relevant representations involved in the Lie-algebra branching $\mathfrak{e}_8 \rightarrow \mathfrak{su}(5) \oplus \mathfrak{su}(5)$.

We begin with the adjoint representation of $E_8$.
Choose a basis $T_i$, $i=1,\ldots,248$, of $\mathfrak{e}_8$. We also denote its adjoint-representation matrices by $T_i$.
The structure constants $f_{ij}^{\;\;k}$ are defined by the commutation relations:
\begin{equation}
[T_i,T_j]=f_{ij}^{\;\;k}T_k.
\end{equation}
The adjoint representation $\text{ad}(T_i)$ acts on the basis vectors as $\text{ad}(T_i)(T_j) = [T_i, T_j]$.
The matrix elements of the generator $T_i$ in the adjoint representation, denoted $(T_i)^k_{\;j}$, are given by the structure constants:
\begin{equation}
(T_i)^k_{\;j} = f_{ij}^{\;\;k}.
\end{equation}
This implies the relation used later:
\begin{equation}
[T_i,T_j]=(T_i)_{\;j}^{k}T_k.
\end{equation}

We compute a basis representation of $T_i$ by first
considering the decomposition
of $\text{ad}(\mathfrak{e}_8)$
into representations of the maximal subalgebra $\mathfrak{so}(16)$~\cite{Cederwall:2007qb}.
The adjoint splits as $\mathbf{248}\rightarrow\mathbf{120}+\mathbf{128}$, where {\bf 120} and {\bf
128} are the adjoint and chiral spinor representations of $\mathfrak{so}(16)$, respectively.
Here $\alpha,\beta=1,\ldots,128$ label the $\mathfrak{so}(16)$ spinor generators, rather than Calabi--Yau coordinates. We use the convention for chirality $\Gamma_{a_1\ldots a_{16}} \phi=+\epsilon_{a_1\ldots a_{16}}\phi$.
We pick a basis for the adjoint of $\mathfrak{so}(16)$ and thereby specify the commutation relations in $\mathfrak{e}_8$ (with $a,b=1,\dots,16$, $T^{ab}=-T^{ba}$):
\begin{align}
[T^{ab},T^{cd}]&= \frac{1}{2} \left(\delta^{ac}T^{bd} - \delta^{bc}T^{ad} - \delta^{ad}T^{bc} + \delta^{bd}T^{ac}\right),\\
[T^{ab},\phi^\alpha]&=\frac{1}{4}(\Gamma^{ab}\phi)^\alpha.
\end{align}
Closing the algebra using the Fierz identity $(\Gamma_{ab})_{[\alpha\beta}(\Gamma^{ab})_{\gamma\delta]}=0$, we find the commutator $[\phi^\alpha,\phi^\beta]$.
The normalisation of this last commutator is fixed by our choice\footnote{Note that this is the compact real form $E_{8(-248)}$.
Letting $\phi_\alpha \rightarrow i\phi_\alpha$, we instead obtain the noncompact $E_{8(8)}$.} of the quadratic invariant $X_2 = \frac{1}{2} T_{ab}T^{ab} + \phi_\alpha \phi^\alpha$:
\begin{align}
[\phi^\alpha,\phi^\beta]&=\frac{1}{8}(\Gamma_{ab})^{\alpha\beta}T^{ab}.
\end{align}
Our basis then becomes $T_i = T^{ab}$ with $a<b$, for $1\leq i \leq 120$, and $T_i = \phi^{\alpha}$ for $121\leq i \leq 248$.
Now we compute the $248\times248$ matrix representation of this basis using $(T_i)^k_{\;j} = f_{ij}^{\;\;k}$.
The result is a set of real basis matrices $(T_i)_j^{\;k}$ obeying the required rule:
\begin{equation}
[T_i,T_j]=(T_i)_{\;j}^{k}T_k.
\end{equation}

We want to pick the basis that realises the decomposition of $E_8\rightarrow SU(5)\times SU(5)$.
To identify the representations, we pass to a complex root basis of $\mathfrak{e}_8^{\mathbb C}$. The underlying compact real form is recovered by the corresponding reality condition on the generators.
We choose an orthonormal real basis with respect to the positive invariant pairing, with the normalisation $\operatorname{Tr}(T_iT_j)=-\frac{1}{2}\delta_{ij}$.

The Cartan subalgebra, spanned by $H_a$, $1\leq a\leq 8$, is given directly by the Cartan of $\mathfrak{so}(16)$.
Recalling that the eigenvalues of the Cartan give the root vectors, we now simultaneously diagonalise the adjoint action of the Cartan generators (multiplying them by $i$ if needed to obtain real weights).
In this new basis $[\tilde{H}_a,\tilde{T}_i] = \alpha_{i,a} \tilde{T}_i$, and we can explicitly determine which generators $\tilde{T}_i$ correspond to the group-theoretic decomposition of $E_8\rightarrow SU(5)\times SU(5)$ using the root vectors $\alpha_{i,a}$.
Each $\tilde{T}_i$ is just a linear combination of our transformed old generators.

Using \texttt{LieArt}~\cite{LieArt}, we generate the list of root vectors of $E_8$, $\tilde{\alpha}_{i,a}$, in Dynkin-label coordinates.
We then use the projection matrix $P$ to project to weights of $SU(5)\times SU(5)$:
\begin{center}
\begin{minipage}{0.3\textwidth}
\centering
\scalebox{1.5}{
\begin{dynkinDiagram}[labels={1,8,2,3,4,5,6,7}]{E}{8}
\end{dynkinDiagram}
}
\end{minipage}
\hfill
\begin{minipage}{0.6\textwidth}
\begin{equation*}
P=
\begin{bmatrix}
1 & 0 & 0 & 0 & 0 & 0 & 0 & 0\\
0 & 1 & 0 & 0 & 0 & 0 & 0 & 0\\
0 & 0 & 1 & 0 & 0 & 0 & 0 & 0\\
0 & 0 & 0 & 0 & 0 & 0 & 0 & 1\\
0 & 0 & 0 & 0 & 1 & 0 & 0 & 0\\
0 & 0 & 0 & 0 & 0 & 1 & 0 & 0\\
0 & 0 & 0 & 0 & 0 & 0 & 1 & 0\\
-2 & -4 & -6 & -5 & -4 & -3 & -2 & -3
\end{bmatrix}.
\end{equation*}
\end{minipage}
\end{center}
Examining the projected weights, together with the eight zero weights of the adjoint, we can assign them to representations of $SU(5)\times SU(5)$,
\begin{equation}
\mathbf{248} \rightarrow (\mathbf{1},\mathbf{24}) \oplus (\mathbf{24},\mathbf{1}) \oplus (\mathbf{5},\mathbf{10}) \oplus (\mathbf{\overline{5}},\mathbf{\overline{10}}) \oplus (\mathbf{10},\mathbf{\overline{5}}) \oplus (\mathbf{\overline{10}},\mathbf{5}).
\end{equation}
For each representation we assemble an array containing the appropriate weight vectors: e.g., for $(\mathbf{5},\mathbf{10})$, we assemble a $5\times 10$ array of $E_8$ weights, where each $SU(5)$ transformation mixes the rows and columns respectively.

We now compare the vectors ${\alpha}_{i,a}$ to $\tilde{\alpha}_{i,a}$.
The two root systems are related by a linear change of coordinates, which is not unique because of root-system symmetries. We use a point-set registration algorithm to find such a transformation.
In the end, we can identify a generator $\tilde{T}_i$ with each vector in each array representing the various representations $(\mathbf{R},\mathbf{R}')$.
That is, for the $(\mathbf{5},\mathbf{10})$ representation we have an array of matrices $\tilde{T}_i$:
\begin{equation*}
\left( \begin{array}{cccccccccc} \tilde{T}_{115} & \tilde{T}_{217} & \tilde{T}_{1} & \tilde{T}_{102} & \tilde{T}_{82} & \tilde{T}_{39} & \tilde{T}_{49} & \tilde{T}_{103} & \tilde{T}_{129} & \tilde{T}_{192} \\
\tilde{T}_{173} & \tilde{T}_{198} & \tilde{T}_{5} & \tilde{T}_{64} & \tilde{T}_{48} & \tilde{T}_{69} & \tilde{T}_{89} & \tilde{T}_{163} & \tilde{T}_{185} & \tilde{T}_{136} \\
\tilde{T}_{229} & \tilde{T}_{146} & \tilde{T}_{21} & \tilde{T}_{36} & \tilde{T}_{24} & \tilde{T}_{111} & \tilde{T}_{141} & \tilde{T}_{213} & \tilde{T}_{236} & \tilde{T}_{86} \\
\tilde{T}_{210} & \tilde{T}_{110} & \tilde{T}_{37} & \tilde{T}_{20} & \tilde{T}_{8} & \tilde{T}_{147} & \tilde{T}_{175} & \tilde{T}_{226} & \tilde{T}_{196} & \tilde{T}_{62} \\
\tilde{T}_{240} & \tilde{T}_{138} & \tilde{T}_{27} & \tilde{T}_{32} & \tilde{T}_{16} & \tilde{T}_{121} & \tilde{T}_{155} & \tilde{T}_{231} & \tilde{T}_{222} & \tilde{T}_{78} \end{array}\right).
\end{equation*}
This corresponds to a matrix $(\tilde{P}_{\hat{a}\hat{\mu}}^i)_{(\mathbf{R,R'})}$ which assigns indices $(\hat{a},\hat{\mu})$ for each representation $(\mathbf{R,R'})$ to the generators $i$: $(\tilde{P}_{\hat{a}\hat{\mu}}^i)_{(\mathbf{R,R'})}T_i$.

In the kinetic terms of the various fields, we have traces that look like $\operatorname{Tr}(T_i T_j^\dagger)$.
In both bases, with the complex basis chosen orthonormally, this gives $\delta_{ij}/2$ for all 248 generators. The trace $\operatorname{Tr}$ here is the ordinary adjoint matrix trace; the corresponding positive pairing on the compact real algebra is $-\operatorname{Tr}(T_iT_j)$.
The cubic trace relevant to the Yukawa term is $\operatorname{Tr}(T_i T_j T_k)$. It is antisymmetric in the adjoint representation, so that $\operatorname{Tr}(T_i[T_j,T_k])=2\operatorname{Tr}(T_iT_jT_k)$, as used in Appendix~\ref{app:reduction}.

From the representation decomposition, the following two matter-sector invariants (and their conjugates) of $SU(5)\times SU(5)$ should appear:
\begin{align}
\label{eq:su5invs} I_1&=\epsilon_{\mu\nu\rho\lambda\sigma} \tensor{(\mathbf{5}, \mathbf{10})}{^{a\mu\nu}} \otimes \tensor{(\mathbf{5},\mathbf{10})}{^{b\rho\lambda}} \otimes\tensor{(\mathbf{\overline{10}},\mathbf{5})}{_{ab}^\sigma},\\
I_2&=\epsilon_{abcde}\,\tensor{(\mathbf{10}, \mathbf{\overline{5}})}{^{ab}_{\mu}}\tensor{(\mathbf{10}, \mathbf{\overline{5}})}{^{cd}_{\nu} }\tensor{(\mathbf{5},\mathbf{10})}{^{e\mu\nu}}.
\end{align}
Here $a,b,\ldots$ and $\mu,\nu,\ldots$ label the fundamental representations of the internal and GUT $SU(5)$ factors, respectively. With our choice of basis, we find both of these invariant contractions in the ordered cubic trace. The phases of the root generators must be chosen consistently with the conventional invariant tensors; the weight matching alone does not fix them.
Moreover, we can extract the relevant coefficients: the ordered trace of the three generators corresponding to the components $\tensor{(\mathbf{5}, \mathbf{10})}{^{1,12}}$, $\tensor{(\mathbf{5}, \mathbf{10})}{^{2,34}}$ and $\tensor{(\mathbf{\overline{10}},\mathbf{5})}{_{12}^{5}}$ has magnitude $\frac{1}{8\sqrt{30}}$. The other invariant has the same coefficient in magnitude, with signs or phases fixed by the choice of basis.

Let us consider again the variation of the $A$ fields. Suppressing the family labels and displaying the $(0,1)$ matter contribution, we note that, since $A$ is an $\mathfrak{e}_8$-valued one-form, so is its variation:
\begin{equation}
\delta A = \delta A_M \dd x^M = \delta A^A_{M}T_A \dd x^M = \left(c(x)\nu(z,\bar z)_{\bar\alpha}\right)^{A} T_A \dd\bar z^{\bar\alpha} + \dots .
\end{equation}

Under the broken subgroup $SU(5)\times SU(5)$, some of these $\delta A$ mix with each other and form representations of $SU(5)\times SU(5)$.
That is, we should be able to give them indices $\hat{a},\hat{\mu}$, where $\hat a$ labels the internal $SU(5)$ representation and $\hat\mu$ the GUT $SU(5)$ representation.
Perturbing in the direction of a particular matter field, we have:
\begin{equation}
\delta A^{0,1} =\left(c(x)\nu(z,\bar z)_{\bar\alpha}\right)^A T_A \dd\bar z^{\bar\alpha}  = P^A_{\hat{a}\hat{\mu}} c^{\hat{\mu}}(x)\nu^{\hat{a}}_{\bar\alpha}(z,\bar z) T_A \dd\bar z^{\bar\alpha}.
\end{equation}

Under a transformation of $SU(5)\times SU(5)\subset E_8$ acting on the $T_A$, the components of $c^{\hat\mu}$ and $\nu^{\hat a}$ transform in the second and first factors, respectively.
Fixing a particular bundle-valued form $\nu^{\hat{a}}$, the gauge field variation is a low-energy field transforming in the GUT representation indexed by $\hat\mu$.
Consider Table~\ref{tab:SU5coh}.
Taking a $(\mathbf{5},\mathbf{10})$ representation, the low energy field transforms in the $\mathbf{10}$, and the one-form transforms in the $\mathbf{5}$.

Since we actually use an $S(U(1)^5)$-bundle, we can consistently decompose each one-form into $U(1)$-representations given in Table~\ref{tab:SU5coh}.
As such, each harmonic form is associated with some particular direction in its $SU(5)$-representation.
We assign the line bundle $L_a$ to the $a$-th direction in some particular local trivialisation of the $\mathbf{5}$ representation.
Since the transition functions are in $S(U(1)^5)$, this can be done consistently over the manifold.
A section of $L_a\otimes L_b$ then corresponds to the $\hat{a}=[ab]$ index of the $\mathbf{10}$.

The same considerations apply to $\chi$.
We can now use the matrices $\tilde{P}$ identified above as the embedding tensors $P^A_{\hat a\hat\mu}$ in a local trivialisation of the bundle.
The same constant embedding tensors can be used in each local trivialisation, with the bundle components transforming according to the transition functions.

Consider the ordered trace contributing to the Yukawa term, with the gauge--gaugino commutator accounted for as in Appendix~\ref{app:reduction}.
As we checked explicitly in the group theoretic calculation, the trace over the group generators leads to an invariant low energy $SU(5)$ tensor $\epsilon_{\mu\nu\rho\lambda\sigma}\delta^{12}_{12} = \epsilon_{\mu\nu\rho\lambda\sigma}$.
For the allowed matter-sector contractions considered here, we find $|\gamma_{IJK}|=\frac{1}{8\sqrt{30}}$ for non-vanishing components of the invariant tensors, and zero for forbidden contractions. The family labels $I,J,K$ merely identify the associated bundle and gauge sectors.
For example, the ordered trace gives the low-energy singlet $\frac{1}{8\sqrt{30}}\psi^{[\mu\nu]} c^\lambda \psi^{[\rho\sigma]} \epsilon_{\mu\nu\lambda\rho\sigma}$, up to the basis-dependent overall phase.
Similarly, $\operatorname{Tr}(T_AT_B^\dagger)=\frac{1}{2}\delta_{AB}$ yields $\zeta_r=\frac12$ after contracting gauge indices. 

The GUT $SU(5)$ is then broken by the Wilson line to the Standard Model gauge group $SU(3)\times SU(2)\times U(1)$.
Restricting the GUT tensors to the Standard Model components selected by the Wilson line corresponds to retaining certain directions in each representation $(\mathbf{R},\mathbf{R}')$, so the group theoretic factor is unchanged.

\section{Complex structure deformations and moduli-space measures}
\label{app:moduligeometry}

In this appendix, we provide further details of the numerical computation of the Weil--Petersson metric and the importance sampling procedure on complex structure moduli space introduced in Section~\ref{sec:modulispacesofcys}.

\subsection{Variation of the holomorphic three-form}
\label{sec:solvingforvectorfield}

Consider a family of CICY manifolds $X_t$ in an ambient space $\mathcal{A}=\mathbb{P}^{n_1}\times\cdots\times\mathbb{P}^{n_F}$, defined by polynomials $p_t^j=p^j+tF^j$, for $j=1,\ldots,K$. As described in Section~\ref{sec:evaluatingmodulispacemetric}, the infinitesimal deformation is generated by a vector field $\xi$ satisfying
\begin{equation}
    \operatorname{Jac}(p)\cdot\xi=-F
\end{equation}
on $X=X_0$.

Geometrically, the Jacobian of the defining polynomials determines the map from the restriction of the ambient tangent bundle to the normal bundle of $X$. This map is surjective at every point of a smooth complete intersection, and its kernel is the tangent bundle of $X$. Choosing a Hermitian metric on the ambient space, we can obtain a unique solution orthogonal to this kernel.

More explicitly, with the adjoint $\operatorname{Jac}(p)^\dagger$ defined using the ambient Fubini--Study metric and a Hermitian metric on the bundle of defining equations, this solution is given by
\begin{equation}\label{eq:moduliJacobianInverse}
    \xi_{\rm min}=-\operatorname{Jac}(p)^\dagger\left(\operatorname{Jac}(p)\operatorname{Jac}(p)^\dagger\right)^{-1}F\;.
\end{equation}
The inverse appearing in Eq.~\eqref{eq:moduliJacobianInverse} exists on the smooth complete intersection since the Jacobian has full rank there.

For numerical purposes, the same construction can be carried out in homogeneous coordinates on the space
\begin{equation}
    P=\prod_{f=1}^F\left(\mathbb{C}^{n_f+1}\setminus\{0\}\right)\;.
\end{equation}
The pullback of the ambient Fubini--Study metric to $P$ is degenerate along the directions generated by the Euler vector fields
\begin{equation}
    E_f=\sum_{a=0}^{n_f}x_{f,a}\frac{\partial}{\partial x_{f,a}}\;.
\end{equation}
These directions correspond to projective rescalings. By Euler's theorem for homogeneous functions, they also lie in the kernel of the Jacobian on the locus $p^j=0$. The pseudoinverse can therefore be computed on the quotient by these directions, or equivalently by choosing horizontal representatives of the tangent vectors in homogeneous coordinates. In this way, Eq.~\eqref{eq:moduliJacobianInverse} determines a deformation vector field on the projective ambient space.

To compute the variation of $\Omega$ explicitly, consider a local affine coordinate system $(u^\alpha,v^j)$ on the ambient space, where $\alpha=1,2,3$ and $j=1,\ldots,K$, such that the defining equations can locally be solved for the coordinates $v^j$ in terms of the $u^\alpha$. Introducing the matrix
\begin{equation}
    Q_{ij}=\frac{\partial p^i}{\partial v^j}\;,
\end{equation}
the holomorphic three-form can locally be written as
\begin{equation}
    \Omega=\frac{\dd u^1\wedge\dd u^2\wedge\dd u^3}{\det Q}\;,
\end{equation}
up to the overall sign associated with the choice of ordering of the coordinates.

Under the deformation generated by $\xi$, we have
\begin{equation}
    u_t^\alpha=u^\alpha+t\xi^\alpha+\mathcal{O}(t^2)\;,\qquad v_t^j=v^j+t\xi^{v^j}+\mathcal{O}(t^2)\;.
\end{equation}
Denoting by $\Phi_t$ the resulting identification of $X$ with $X_t$, the pullback of the deformed holomorphic three-form is
\begin{equation}
    \Phi_t^*\Omega_t=\frac{\dd(u^1+t\xi^1)\wedge\dd(u^2+t\xi^2)\wedge\dd(u^3+t\xi^3)}{\det Q_t(\Phi_t(x))}+\mathcal{O}(t^2)\;,
\end{equation}
where $(Q_t)_{ij}=\partial p_t^i/\partial v^j$. Differentiating with respect to $t$ gives
\begin{equation}\label{eq:variationOmegaLocal}
    \left.\frac{\dd}{\dd t}\Phi_t^*\Omega_t\right|_{t=0}=\frac{1}{\det Q}\sum_{\alpha=1}^3\dd u^1\wedge\cdots\wedge\dd\xi^\alpha\wedge\cdots\wedge\dd u^3-\operatorname{Tr}(Q^{-1}\dot Q)\Omega\;,
\end{equation}
where $\dd\xi^\alpha$ replaces $\dd u^\alpha$ in the corresponding position and
\begin{equation}
    \dot Q_{ij}=\frac{\partial F^i}{\partial v^j}+\xi^M\partial_M Q_{ij}\;.
\end{equation}
All quantities in these expressions are evaluated on $X$. Decomposing $\dd\xi^\alpha$ into holomorphic and anti-holomorphic parts gives
\begin{equation}
    \dot{\Omega}=k\Omega+\chi\;,\qquad k=\sum_{\alpha=1}^3\partial_{u^\alpha}\xi^\alpha-\operatorname{Tr}(Q^{-1}\dot Q)\;,
\end{equation}
where the derivatives with respect to $u^\alpha$ are taken along $X$. The $(2,1)$ component $\chi$ arises from the terms involving $\bar{\partial}\xi^\alpha$.

These expressions provide a local-coordinate realisation of the variation of the holomorphic three-form governed by Kodaira--Spencer theory. The variation $\dot{\Omega}$ is closed, since it is obtained by differentiating a family of closed forms pulled back to a fixed differentiable manifold. A different choice of the vector field $\xi$, differing from the original one by a tangent vector field on $X$, changes $\dot{\Omega}$ by the Lie derivative of $\Omega$ along that vector field. Since $\dd\Omega=0$, this change is exact and hence does not affect the cohomology class of the variation or the Weil--Petersson metric computed from Eq.~\eqref{eq:WP_metric_deriv_Omega}.

\subsection{Coefficient spaces and complex structure moduli}
\label{app:cymodulimeasures_gf_etc}

For concreteness, consider a CY hypersurface of degree $d=n+2$ in $\mathbb{P}^{n+1}$, defined by a homogeneous polynomial
\begin{equation}
    p(x)=\sum_{|\alpha|=d}a_\alpha x^\alpha\;.
\end{equation}
The coefficients $a_\alpha$ parametrise the vector space
\begin{equation}
    \mathcal{C}=H^0(\mathbb{P}^{n+1},\mathcal{O}(d))\cong\mathbb{C}^{N_c}\;,\qquad N_c=\binom{n+1+d}{d}\;.
\end{equation}
An overall complex rescaling of the coefficients leaves the hypersurface unchanged, and projective linear transformations of the homogeneous coordinates give rise to further equivalences. Accordingly, the space of smooth hypersurfaces modulo ambient projective transformations takes the form
\begin{equation}
    \mathcal{M}_{\rm poly}=\left(\mathbb{P}(\mathcal{C})\setminus\mathcal{D}\right)/PGL(n+2,\mathbb{C})\;,
\end{equation}
where $\mathcal{D}$ denotes the discriminant locus, consisting of coefficients for which the hypersurface is singular. Locally, infinitesimal polynomial deformations modulo these redundancies are mapped to $H^1(X,TX)$ by the Kodaira--Spencer map.

For the more general case of CICY manifolds in products of projective spaces, analogous redundancies arise from ambient projective coordinate transformations and redefinitions of the defining equations. In general, polynomial deformations need not account for all complex structure deformations. In the following, we restrict attention to the polynomial families under consideration.

\subsection{Importance sampling on moduli space}

Suppose that a coefficient space $\mathcal{C}$ carries a proposal density $p_A(a)$ and that a group $G$ acts on $\mathcal{C}$, relating coefficients which describe equivalent complex structures. We assume that, on a suitable open subset of the quotient, there is a local slice $\mathcal{S}$ parametrised by representatives $\hat a$, transverse to the group orbits.

The distribution of representatives obtained by sampling $a\sim p_A(a)$ and subsequently mapping to $\mathcal{S}$ is the pushforward of the original proposal distribution to the slice. In a local parametrisation of the coefficient space by $(g,\hat a)\mapsto g\cdot\hat a$, the induced proposal density is given by
\begin{equation}\label{eq:orbitmarginal}
    q([\hat a])\propto\int_G\dd g\,|\mathcal{J}(g,\hat a)|\,p_A(g\cdot\hat a)\;,
\end{equation}
where $\mathcal{J}(g,\hat a)$ is the real Jacobian of this change of variables, and a suitable treatment of any residual stabilisers and multiple representatives is understood. Equivalently, $q$ is the density obtained by integrating the proposal measure over the gauge orbits.

The importance weights are then given by Eq.~\eqref{eq:importance_weight_main}, with both the Weil--Petersson density and the induced proposal density expressed in the same local coordinates on moduli space.

\subsection{Gaussian sampling for the tetra-quadric model}

For the $\Gamma$-invariant tetra-quadric family considered in Section~\ref{sec:model1}, the defining polynomial is specified by $21$ complex coefficients $c_i$, as in Eq.~\eqref{pZ2Z2}, while the dimension of the downstairs complex structure moduli space is $h^{2,1}(\hat X)=20$. On the generic locus where the polynomial parametrisation has full rank, the continuous redundancy is therefore given by the overall complex rescaling
\begin{equation}
    (c_1,\ldots,c_{21})\sim(\lambda c_1,\ldots,\lambda c_{21})\;,\qquad \lambda\in\mathbb{C}^*\;.
\end{equation}
Possible residual discrete identifications do not affect the local construction.

More generally, consider a family parametrised by $N_c$ complex coefficients with only this continuous redundancy. On the patch $c_1\neq0$, the rescaling freedom can be fixed by setting $c_1=1$, and local coordinates on the projectivised coefficient space are given by
\begin{equation}
    m^a=\frac{c_{a+1}}{c_1}\;,\qquad a=1,\ldots,N_c-1\;.
\end{equation}
Suppose that the coefficients are sampled independently from a standard complex Gaussian distribution,
\begin{equation}
    p_A(c)=\pi^{-N_c}\exp(-c^\dagger c)\;.
\end{equation}
Writing $c=\lambda(1,m)$, with $\lambda=c_1$, the real Jacobian associated with the change of variables from $c$ to $(\lambda,m)$ is $|\lambda|^{2(N_c-1)}$. Hence, the proposal density induced on the projective coordinates $m$ is
\begin{equation}\label{eq:gaussianprojectiveproposal}
    q(m)=\pi^{-N_c}\int_{\mathbb{C}}\dd^2\lambda\,|\lambda|^{2(N_c-1)}\exp\left(-|\lambda|^2(1+\|m\|^2)\right)=\frac{(N_c-1)!}{\pi^{N_c-1}}\left(1+\|m\|^2\right)^{-N_c}\;,
\end{equation}
where $\|m\|^2=\sum_a|m^a|^2$.

It follows from Eqs.~\eqref{eq:WPmeasure} and~\eqref{eq:importance_weight_main} that the importance weights associated with this proposal are
\begin{equation}\label{eq:WPgaussianweights}
    w_{\rm WP}(m)\propto\det(G_{a\bar b}(m,\bar m))\left(1+\|m\|^2\right)^{N_c}\;.
\end{equation}
For the tetra-quadric family of interest, $N_c=21$. This provides an explicit prescription for weighting Gaussian samples of the defining polynomial coefficients according to the Weil--Petersson measure on the projectivised coefficient family.

\section{\label{app:correctionholo}Ambient-space calculation of holomorphic Yukawa couplings}

We correct a certain calculation in~\cite{Blesneag:2021wdf,Blesneag:2016yag}, found in Appendix D of~\cite{Blesneag:2021wdf}.
We wish to find an explicit value for the holomorphic Yukawa coupling on a CICY $X\subset\mathcal A$, where $\mathcal A$ is a product of projective spaces.
This is an integral over $X$, but can be lifted to an integral over $\mathcal A$ using an appropriate delta-function current~\cite{Candelas:1987se}.
For a single hypersurface, this reads locally
\begin{equation}
    \int_X\tau=-\frac{1}{2i}\int_{\mathcal A}\tau\wedge\delta^2(p)\dd p\wedge\dd\bar p\;,
\end{equation}
where $p$ is the polynomial defining $X$ in $\mathcal A$, and $\tau$ is understood to be extended from $X$ to a neighbourhood of the hypersurface.
The current identity tells us
\begin{equation}\label{eq:currentidentity}
    \delta^2(p)\dd\bar p=\frac{1}{\pi}\bar\partial\left(\frac{1}{p}\right)\;.
\end{equation}
Substituting this into the integral, we can integrate by parts to obtain an integral over the full-dimensional ambient space, which can often be evaluated analytically.
To justify this step, we must account for the total derivative produced by the integration by parts.

For the holomorphic Yukawa coupling, we can do this using the global geometry of the ambient space.
The relevant integral, before integration by parts using Eq.~\eqref{eq:currentidentity}, reads\footnote{We suppress numerical prefactors in this intermediate expression, since they do not affect the argument concerning integration by parts.}
\begin{equation}\label{eq:D6_app}
    I=\int_X\Omega\wedge\alpha\sim\int_{\mathbb C^4}\dd^4z\wedge\hat\alpha\wedge\bar\partial\left(\frac{1}{p}\right)\;,
\end{equation}
where $z_1,\ldots,z_4$ are affine coordinates on a patch $\mathbb C^4$ of $\mathcal A$, and $\hat\alpha$ is an ambient $(0,3)$-form which restricts to $\alpha$ on $X$.
Here, $\alpha$ is the wedge product of the three bundle-valued forms entering the Yukawa coupling, with their line bundle factors contracted to the trivial bundle.
We define the form $\hat\beta$ by
\begin{equation}\label{eq:D8_app}
    \bar\partial\hat\alpha=p\hat\beta\;.
\end{equation}
Note that on the threefold $X$ any $(0,3)$-form is automatically $\bar\partial$-closed, and the restriction to $X$ of the $(0,4)$-form $\bar\partial\hat\alpha$ vanishes for dimensional reasons, so this alone does not constrain $\hat\alpha$.
However, the lift $\hat\alpha$ is not unique.

Since $H^{0,3}(\mathcal A,\mathcal O_{\mathcal A})=H^{0,4}(\mathcal A,\mathcal O_{\mathcal A})=0$ for a product of projective spaces, the Koszul sequence
\begin{equation}
    0\longrightarrow\mathcal O_{\mathcal A}(-d_1,\ldots,-d_m)\xrightarrow{\,p\,}\mathcal O_{\mathcal A}\longrightarrow\mathcal O_X\longrightarrow0
\end{equation}
induces an isomorphism
\begin{equation}
    H^3(X,\mathcal O_X)\simeq H^4(\mathcal A,\mathcal O_{\mathcal A}(-d_1,\ldots,-d_m))\;.
\end{equation}
A lift $\hat\alpha$ can therefore be chosen such that $\bar\partial\hat\alpha=p\hat\beta$, with $[\hat\beta]$ the image of $[\alpha]$ under the connecting map.
For the harmonic ambient lift constructed in Appendix C and Section 3.2.3 of~\cite{Blesneag:2021wdf}, this relation is verified by direct computation, and we use that lift throughout.

Note that $\hat\beta$ represents a class in $H^{0,4}(\mathcal A,\mathcal O_{\mathcal A}(-d_1,\ldots,-d_m))$, where $d_i=n_i+1$ is the degree of $p$ in the $i$-th projective space factor $\mathbb P^{n_i}$.
For $\mathcal A$ being a four-dimensional product of projective spaces, this cohomology group is one-dimensional,
\begin{equation}
    H^{0,4}(\mathcal A,\mathcal O_{\mathcal A}(-d_1,\ldots,-d_m))\simeq\mathbb C\;.
\end{equation}
Thus, the cohomology class $[\hat\beta]$ is determined by a single complex coefficient, which is fixed by $[\alpha]$ through the connecting map.
The representative $\hat\beta$ can still be modified by a $\bar\partial$-exact form, without changing its cohomology class or the resulting Yukawa integral.

A harmonic representative for $\hat\beta$ can be constructed (see Appendix C and Section 3.2.3 of~\cite{Blesneag:2021wdf}), leading to the local expression
\begin{equation}\label{eq:D9_app}
    \hat\beta\sim\frac{\dd^4\bar z}{\kappa_1^{n_1+1}\cdots\kappa_m^{n_m+1}}\;,
\end{equation}
where $\kappa_i=1+|z_{i,1}|^2+\cdots+|z_{i,n_i}|^2$, written in an affine patch of the $\mathbb P^{n_i}$ factor, so that $\ln\kappa_i$ is the Fubini--Study K\"ahler potential.
The proportionality coefficient is fixed by the normalisation of the cohomology class~$[\alpha]$.

We now examine the total derivative that arises from integration by parts in Eq.~\eqref{eq:D6_app}.
If the calculation is performed on a single affine patch, this produces an apparent boundary contribution at infinity, where the affine coordinates approach the projective divisors excluded from the patch.
Rather than imposing a particular asymptotic behaviour on the ambient lift $\hat\alpha$, we can treat the integration by parts globally on the compact ambient space.

To do so, let $\mu$ denote the globally defined holomorphic $(4,0)$-form on $\mathcal A$ valued in its anticanonical bundle.
In a local trivialisation, $\mu$ is represented by the holomorphic volume element $\dd^4z$ appearing in Eq.~\eqref{eq:D6_app}.
The defining polynomial $p$ is a section of the anticanonical bundle, so $\mu/p$ is a globally defined meromorphic top-form on $\mathcal A$.
We interpret it as a current, with the singularity along $X$ treated using Eq.~\eqref{eq:currentidentity}.

Using the Leibniz rule for currents and Eq.~\eqref{eq:D8_app}, we obtain
\begin{equation}
    \bar\partial\left(\frac{\mu\wedge\hat\alpha}{p}\right)=\mu\wedge\hat\beta-\mu\wedge\hat\alpha\wedge\bar\partial\left(\frac{1}{p}\right)\;.
\end{equation}
Since $\mathcal A$ is compact and has no boundary, the integral of the total derivative on the left-hand side vanishes by Stokes' theorem for currents.
Consequently,
\begin{equation}
    \int_{\mathcal A}\mu\wedge\hat\alpha\wedge\bar\partial\left(\frac{1}{p}\right)=\int_{\mathcal A}\mu\wedge\hat\beta\;.
\end{equation}
This establishes the integration-by-parts step used to obtain the ambient-space expression for the holomorphic Yukawa coupling.
The possible boundary contributions encountered when working in an individual affine patch are thereby accounted for in the global formulation; they need not vanish separately on each patch.

Finally, changing $\hat\beta$ by a $\bar\partial$-exact form does not change the ambient integral, since $\mu$ is holomorphic and $\mathcal A$ is compact.
Thus, the calculation depends only on the cohomology class $[\hat\beta]$, as required.

\bibliography{bibliography}
\bibliographystyle{inspire}

\end{document}